\documentclass[]{rAMF2e}
\usepackage[T1]{fontenc}
\usepackage{newtxtext}
\usepackage[libertine, vvarbb]{newtxmath}
\usepackage{bm}
\usepackage{booktabs}
\usepackage{array}
\usepackage{multirow}
\usepackage{float}
\usepackage{xcolor}
\usepackage{booktabs}
\usepackage{placeins}
\makeatletter
\providecommand{\alttext}[1]{}

\@ifundefined{description}{%
}{}
\@ifundefined{address}{\newcommand{\address}[1]{\affil{#1}}}{}
\@ifundefined{email}{\newcommand{\email}[1]{\href{mailto:#1}{#1}}}{}
\makeatother
\usepackage{enumitem}
\usepackage{adjustbox}
\usepackage{tikz}
\usepackage{pgfplots}
\usepgfplotslibrary{groupplots}
\pgfplotsset{compat=1.16}
\usepackage[verbose,hypertexnames=false]{hyperref}
\definecolor{linkblue}{RGB}{0, 51, 102} 

\hypersetup{
    colorlinks=true,
    linkcolor=linkblue,      
    citecolor=linkblue,      
    urlcolor=linkblue,       
    filecolor=linkblue,      
    bookmarksnumbered=true,  
    pdfstartview=FitH        
}
\makeatletter
\renewenvironment{proof}[1][Proof]{%
\par\addvspace{12pt plus3pt minus3pt}%
\noindent{\bfseries #1.\hskip.5em}\ignorespaces}{%
\par\addvspace{12pt plus3pt minus3pt}}
\makeatother

\newcommand{\E}{\mathbb{E}}
\newcommand{\Prob}{\mathbb{P}}
\newcommand{\R}{\mathbb{R}}

\begin{document}
\doi{}
\issn{}  \issnp{}
\jvol{00} \jnum{00} \jyear{2026}
\def\jobtag{}
\publisher{Unpublished}
\jname{}

\markboth{F. Le Floc'h}{Arbitrage-free Bachelier SSVI and Normal SABR}

\title{Arbitrage-free Bachelier SSVI surfaces and their connection to Normal SABR}

\author{Fabien {Le Floc'h}}

\address{Independent Researcher, France\\
\email{fabien@2ipi.com}}

\maketitle

\begin{abstract}
We construct an analogue of the SSVI implied volatility parameterization for the
Bachelier (normal) model, used to quote interest-rate options. Linear normal
volatility wings imply a defective density, and we derive the Bachelier moment
formulas relating the wings to the tails of the underlying. The large-maturity
limit of the Normal Heston model yields the SSVI hyperbola in normal total
variance, whose no-arbitrage conditions differ from the Black--Scholes ones: the
butterfly bound is wider and a scale-invariant backbone is free of static
arbitrage at all maturities. A generalization with steeper wings preserves
closed-form no-arbitrage bounds. We give closed-form maps from Normal SABR
parameters and the resulting formula is simpler than Hagan's, more accurate in
several regimes, and never produces negative densities. Calibrations to EUR and
GBP swaption surfaces illustrate the approach.
\end{abstract}

\section{Introduction}
\addcontentsline{toc}{section}{Introduction}

The Bachelier model \citep{bachelier1900theorie}, in which the underlying
follows an arithmetic Brownian motion, has become a market convention for
quoting interest-rate options since rates turned negative in the 2010s.
Swaptions and caps/floors are quoted in normal (basis point) implied volatility. In other asset classes, the Bachelier model is also natural for spread options and, since the episode of negative oil futures prices in April 2020, for some energy futures options.

In the Black--Scholes world, the SVI parameterization of
\citet{gatheral2004svi} and its surface version
SSVI \citep{gatheral2014arbitrage} have become a standard for representing
implied volatility. They are parsimonious, motivated by the large-maturity limit
of the Heston model \citep{gatheral2011convergence, forde2011large}, and come with
explicit sufficient conditions for the absence of butterfly and calendar-spread
arbitrage. The extended SSVI (eSSVI) \citep{hendriks2019essvi, cohort2019robust, mingone2022essvi}
relaxes the constant-correlation assumption while keeping explicit no-arbitrage
conditions. In interest-rate markets, however, the standard smile model is
SABR \citep{hagan2002managing}, most often with Hagan's asymptotic formula. That
formula is known to produce negative densities at low strikes and long
maturities \citep{hagan2014arbitrage, lefloch2014fdm}, while exact or
arbitrage-free Normal SABR prices require numerical
integration \citep{korn2013exact, antonov2015sabr, choi2019hyperbolic, choi2023gaussian} or the solution of a PDE.
A possible workaround is to apply Black--Scholes SVI to shifted rates, but the
shift is arbitrary and the resulting smile depends on it. To the best of our
knowledge, no Bachelier analogue of SSVI with explicit no-arbitrage conditions
has been published.

Constructing such an analogue is not a matter of substituting normal for
lognormal variables in the SSVI formula. The wings of the implied volatility are
governed by the moment formula of \citet{lee2004moment} and its refinements
by \citet{benaim2009regular} in the Black--Scholes case. In the
Bachelier case, \citet{lefloch2022bachelier} showed that the normal
implied volatility cannot grow faster than $|x|/\sqrt{2T\ln|x|}$ in the strike
spread $x = K - F$, and related the existence of moments of the underlying to
the growth of the normal implied volatility. The present paper completes this
picture and builds on it to construct arbitrage-free Bachelier SSVI surfaces.

Our contributions are as follows.
\begin{enumerate}[label=(\arabic*)]
\item \emph{Wing theory.} We derive the Bachelier butterfly function
	(Proposition~\ref{prop:butterfly}) and show that normal implied volatilities
	with linear wings cannot define a probability distribution, so that an SSVI
	hyperbola taken directly in normal volatility is arbitrageable
	(Theorem~\ref{thm:dichotomy}). We then establish the hierarchy of Bachelier
	wing laws, from exponential to polynomial tails (Theorem~\ref{thm:moments}
	and Table~\ref{tab:wing_laws}), extending \citet{lefloch2022bachelier}.
	\item \emph{Bachelier SSVI.} The large-maturity limit of the Normal Heston
	model gives the SSVI hyperbola in normal total variance
	(Theorem~\ref{thm:heston_legendre}). Its butterfly condition
	$\theta\phi^2(1+|\rho|) \le 8$ is twice as wide as in the Black--Scholes
	model and has no analogue of the Lee bound (Theorem~\ref{thm:bf_nssvi}).
	Hence a scale-invariant backbone is free of static arbitrage at all
	maturities (Theorem~\ref{thm:bachelier_surface}), and the admissible corridor
	of the maturity-dependent beSSVI widens with maturity
	(Theorem~\ref{thm:nessvi}).
	\item \emph{Steeper wings.} The $q$-Bachelier SSVI~\eqref{eq:q_nssvi} has
	normal volatility wings growing like $|x|^q$, $q \in [\tfrac{1}{2}, 1)$,
	with a closed-form butterfly bound valid for all $|\rho| < 1$
	(Theorem~\ref{thm:q_nssvi}), whose proof is due to \citet{dagli2027bound}. A log-damped
	variant~\eqref{eq:log_nssvi} reproduces the $|x|/\ln|x|$ wings of Normal SABR.
	\item \emph{Normal SABR.} Closed-form maps from the Normal SABR parameters
	(Section~\ref{sec:sabr_link}) give a formula that is simpler than Hagan's,
	more accurate at large $\nu^2 T$, and never produces a negative density.
\end{enumerate}

\section{Bachelier density and the butterfly identity}
\label{sec:density}

Let $F_T = F + X_T \in \R$ be a martingale underlying ($\E[X_T] = 0$) at maturity
$T > 0$, and let $x := K - F \in \R$ denote the signed strike spread to the
forward. Denote by $\sigma_{\mathrm{N}}(T, x) > 0$ the Bachelier (normal) implied
volatility, and define the normal root-variance and normal total variance by
\begin{equation}
	s(x) := \sigma_{\mathrm{N}}(T, x)\sqrt{T}, \qquad
	v(x) := s(x)^2 = \sigma_{\mathrm{N}}^2(T, x)\,T, \qquad
	d(x) := \frac{x}{s(x)}.
\end{equation}
Throughout, unsubscripted quantities ($\theta$, $v$, $C$, $g$, \dots) refer to
the Bachelier model, and their Black--Scholes counterparts carry the
subscript BS. The undiscounted Bachelier call price at strike $K = F + x$ is
\begin{equation}
	C(x) = -x\,\Phi\bigl(-d(x)\bigr) + s(x)\,\varphi\bigl(d(x)\bigr),
	\label{eq:bachelier_call}
\end{equation}
where $\varphi(z) = (2\pi)^{-1/2}e^{-z^2/2}$ and $\Phi(z) = \int_{-\infty}^z \varphi(u)\,du$.

\begin{proposition}[Bachelier Breeden--Litzenberger derivatives and butterfly function]
\label{prop:butterfly}
Assume $x \mapsto s(x)$ is $C^2(\R)$ and strictly positive. Then the first and
second strike derivatives of $C(x)$ are
\begin{align}
	C'(x) &= -\Phi\bigl(-d(x)\bigr) + s'(x)\,\varphi\bigl(d(x)\bigr),
	\label{eq:cn_prime}\\
	p_X(x) = C''(x) &= \frac{\varphi\bigl(d(x)\bigr)}{s(x)}\,g(x)
	= \frac{g(x)}{\sqrt{2\pi v(x)}}\exp\!\left(-\frac{x^2}{2v(x)}\right),
	\label{eq:cn_dprime}
\end{align}
where the dimensionless \emph{Bachelier butterfly function} $g(x)$
takes the two equivalent forms:
\begin{align}
	g(x) &= \left(1 - \frac{x\,s'(x)}{s(x)}\right)^2 + s(x)\,s''(x)
	\label{eq:gn_s}\\
	&= \left(1 - \frac{x\,v'(x)}{2v(x)}\right)^2
	- \frac{\bigl(v'(x)\bigr)^2}{4v(x)} + \frac{v''(x)}{2}.
	\label{eq:gn_v}
\end{align}
\end{proposition}

\begin{proof}
Differentiating~\eqref{eq:bachelier_call} with respect to $x$ and using
$\varphi'(d) = -d\,\varphi(d)$ and $x - s(x)d(x) = 0$ gives
\[
	C'(x) = -\Phi(-d) + \bigl(x - s(x)d(x)\bigr)\varphi(d)d'(x) + s'(x)\varphi(d)
	= -\Phi(-d(x)) + s'(x)\varphi(d(x)).
\]
Differentiating a second time with $d'(x) = \frac{1}{s(x)}\bigl(1 - \frac{x s'(x)}{s(x)}\bigr)
= \frac{1}{s(x)}\bigl(1 - d(x)s'(x)\bigr)$ yields
\[
\begin{aligned}
	C''(x) &= \varphi(d)\Bigl[\bigl(1 - d(x)s'(x)\bigr)d'(x) + s''(x)\Bigr]\\
	&= \frac{\varphi(d(x))}{s(x)}\left[\left(1 - \frac{x\,s'(x)}{s(x)}\right)^2 + s(x)\,s''(x)\right],
\end{aligned}
\]
which is~\eqref{eq:gn_s}. Substituting $s(x) = \sqrt{v(x)}$,
$s'(x) = \frac{v'}{2\sqrt{v}}$ and
$s(x)s''(x) = \frac{v''}{2} - \frac{(v')^2}{4v}$
gives~\eqref{eq:gn_v}.
\end{proof}

Compare~\eqref{eq:gn_v} with Gatheral's Black--Scholes butterfly function \citep{gatheral2014arbitrage} in log-moneyness $k = \ln(K/F)$ and Black total
variance $w_{\mathrm{BS}}(k) = \sigma_{\mathrm{BS}}^2(T,k)\,T$:
\begin{equation}
	g_{\mathrm{BS}}(k) = \left(1 - \frac{k\,w'_{\mathrm{BS}}(k)}{2w_{\mathrm{BS}}(k)}\right)^2
	- \frac{\bigl(w'_{\mathrm{BS}}(k)\bigr)^2}{4}\left(\frac{1}{w_{\mathrm{BS}}(k)} + \frac{1}{4}\right)
	+ \frac{w''_{\mathrm{BS}}(k)}{2}.
	\label{eq:g_bs}
\end{equation}
In Black--Scholes, the term $-\frac{1}{16}(w'_{\mathrm{BS}})^2$ arises from the
difference $d_1 - d_2 = \sqrt{w_{\mathrm{BS}}}$ between the measure with numeraire
$S_T$ and the risk-neutral measure. In Bachelier, there is no such shift:
$g(x)$ has \emph{no} $-\frac{1}{16}(v')^2$ term, and in
root-variance coordinates~\eqref{eq:gn_s} the term
$-\frac{(v')^2}{4v}$ is absorbed into $s(x)s''(x)$,
leaving a single square plus a curvature term.

\section{Wing asymptotics, the convexity--sublinearity dichotomy, and Bachelier moment formulas}
\label{sec:wings}

\subsection{The convexity--sublinearity dichotomy}

Looking at~\eqref{eq:gn_s}, a tempting conclusion is to choose $s(x)$ to be a
globally convex function ($s''(x) \ge 0$ for all $x \in \R$), such as an SSVI
hyperbola in normal volatility $s(x) = \sigma_{\mathrm{N}}(x)\sqrt{T}$, since
both terms in~\eqref{eq:gn_s} are then non-negative everywhere. The following
theorem shows why this fails at the boundaries $x \to \pm\infty$.

\begin{theorem}[Convexity--sublinearity dichotomy in Bachelier smiles]
\label{thm:dichotomy}
Let $s \in C^2(\R)$ be strictly positive.
\begin{enumerate}[label=(\roman*)]
	\item \emph{Proper probability density requires sublinear normal volatility:}
	The implied cumulative distribution function is
	$F_X(x) = 1 + C'(x) = \Phi\bigl(d(x)\bigr) + s'(x)\varphi\bigl(d(x)\bigr)$.
	The no-arbitrage boundary conditions $\lim_{x\to+\infty} C(x) = 0$
	and $\lim_{x\to-\infty} P(x) = 0$ imply
	\begin{equation}
\begin{gathered}
		\lim_{|x|\to\infty} \frac{s(x)}{|x|} = 0
		\quad \Longleftrightarrow \quad
		\lim_{|x|\to\infty} \frac{v(x)}{x^2} = 0\\
		\Longleftrightarrow \quad
		\lim_{x\to\pm\infty} d(x) = \pm\infty.
\end{gathered}
		\label{eq:sublinear}
	\end{equation}
	Conversely, if~\eqref{eq:sublinear} holds and $s'$ has limits at $\pm\infty$,
	then $F_X(-\infty) = 0$, $F_X(+\infty) = 1$ and
	$\int_{-\infty}^{+\infty} p_X(x)\,dx = 1$. Sublinearity alone does
	not make the call and put prices vanish at infinity: this requires in addition
	$\limsup_{|x|\to\infty} s(x)\sqrt{2\ln|x|}/|x| \le 1$, and holds whenever
	this $\limsup$ is strictly below one \citep{lefloch2022bachelier}
	(see also Theorem~\ref{thm:moments}(c)). For example,
	$s(x) = |x|/\sqrt{\ln|x|}$ in the wings is sublinear, yet
	$C(x) \to \infty$ and $F_X$ exceeds one before converging to it.
	\item \emph{Linear normal volatility wings do not define a probability distribution:}
	If instead $\lim_{x\to\pm\infty} s'(x) = \pm\omega_\pm$ with $\omega_\pm > 0$ (as
	for a convex $s$ whose slopes do not vanish at either end, such as the SSVI
	hyperbola taken directly in normal volatility), then
	$\lim_{x\to\pm\infty} d(x) = \pm 1/\omega_\pm$ is finite, call and put prices
	diverge linearly as $|x|\to\infty$, the implied distribution function leaves
	$[0,1]$ ($F_X(-\infty) < 0$ and $F_X(+\infty) > 1$), and the density
	integrates to strictly more than unity:
	\begin{equation}
\begin{gathered}
		\int_{-\infty}^{+\infty} p_X(x)\,dx
		= h(\omega_+) + h(\omega_-) - 1 > 1,\\
		 h(u) := \Phi\!\left(\frac{1}{u}\right) + u\,\varphi\!\left(\frac{1}{u}\right).
\end{gathered}
		\label{eq:mass_loss}
	\end{equation}
	\item \emph{Necessity of wing concavity in $s(x)$:}
	Every non-constant Bachelier smile $s(x) = \sigma_{\mathrm{N}}(T,x)\sqrt{T}$
	satisfying~\eqref{eq:sublinear} and $s''(0) > 0$ \emph{must} have inflection
	points beyond which $s''(x) < 0$.
\end{enumerate}
\end{theorem}

The proof is given in Appendix~\ref{app:moments}.

\subsection{Bachelier moment and tail formulas}

In the Black--Scholes model, $S_T = F e^{X_T}$, so a polynomial moment
$\E[S_T^{1+p}] < \infty$ is an exponential moment of the log-price $X_T$, and
Roger Lee's moment formula maps $\sup\{p > 0 : \E[S_T^{1+p}] < \infty\}$ to the
linear slope $\limsup_{k\to\infty} w_{\mathrm{BS}}(k)/k \le 2$.

In the Bachelier model, $F_T = F + X_T$ is linear in $X_T$. Whenever
$d(x) = x / s(x) \to +\infty$ as $x \to +\infty$, the Bachelier call price
\eqref{eq:bachelier_call} satisfies the Mills' ratio asymptotic
\begin{equation}
\begin{gathered}
	C(x) = \frac{s(x)}{d(x)^2}\varphi\bigl(d(x)\bigr)\bigl(1 + O(d(x)^{-2})\bigr)
	\implies\\
	-\ln C(x) \sim \frac{d(x)^2}{2} = \frac{x^2}{2v(x)} = \frac{x^2}{2s(x)^2}.
\end{gathered}
	\label{eq:call_tail}
\end{equation}
Equating~\eqref{eq:call_tail} with the tail of $X_T = F_T - F$ via Fenchel--Legendre
duality and Karamata's Tauberian theorem yields the complete hierarchy of
Bachelier wing laws (Table~\ref{tab:wing_laws}):

\begin{theorem}[Bachelier Exponential and Polynomial Moment Formulas]
\label{thm:moments}
Let $F_T = F + X_T$ with $\E[|X_T|] < \infty$ and $\E[X_T] = 0$.
\begin{enumerate}[label=(\alph*)]
	\item \emph{Exponential Moment Formula:} Let
	$p_+^* := \sup\{p > 0 : \E[e^{p X_T}] < \infty\} \in [0,\infty]$ and
	$p_-^* := \sup\{p > 0 : \E[e^{-p X_T}] < \infty\} \in [0,\infty]$. Then
	\begin{equation}
		\limsup_{x\to+\infty} \frac{v(x)}{|x|} = \frac{1}{2p_+^*},
		\qquad
		\limsup_{x\to-\infty} \frac{v(x)}{|x|} = \frac{1}{2p_-^*}.
		\label{eq:exp_moment}
	\end{equation}
	In particular, $v(x) = O(|x|)$ ($s(x) = O(|x|^{1/2})$) if and
	only if $X_T$ has finite exponential moments in a neighborhood of the origin
	($p_\pm^* > 0$). Unlike Black--Scholes, where $\E[S_T] = F$ forces $p_+^* \ge 1$
	and bounds the slope of $w_{\mathrm{BS}}(k)/|k|$ by $2$, the Bachelier
	martingale condition $\E[X_T] = 0$ imposes \emph{no upper bound} on the
	asymptotic slope $\frac{1}{2p_\pm^*} \in (0,\infty)$. Under
	regular-variation conditions, \citet{baviera2025smile}
	obtain the corresponding limit, together with its link to the analyticity
	strip of the characteristic function of $X_T$; the $\limsup$
	form~\eqref{eq:exp_moment} holds without any regularity assumption
	(Appendix~\ref{app:moments}).
	\item \emph{Weibull / Stretched-Exponential Formula:} For $q \in (\tfrac{1}{2}, 1)$,
	$-\ln\Prob(\pm X_T > |x|) \sim c_\pm |x|^{2(1-q)}$ as $|x|\to\infty$ if and
	only if
	\begin{equation}
		v(x) \sim \frac{|x|^{2q}}{2c_\pm},
		\qquad
		s(x) \sim \frac{|x|^q}{\sqrt{2c_\pm}}.
		\label{eq:weibull_wing}
	\end{equation}
	More generally, if $x \mapsto -\ln\Prob(X_T > x)$ is regularly varying with
	a positive index, then $v(x) \sim x^2/(-2\ln\Prob(X_T > x))$ as
	$x \to +\infty$, and conversely (Appendix~\ref{app:moments}).
	\item \emph{Polynomial Moment Formula:} If $p_\pm^* = 0$ and the tails of $X_T$
	are regularly varying, $\Prob(\pm X_T > y) = y^{-(1+m_\pm^*)}L_\pm(y)$ with
	$L_\pm$ slowly varying and $m_\pm^* \in (0,\infty)$, so that
	$1 + m_\pm^* = \sup\{r > 1 : \E[(X_T^\pm)^r] < \infty\}$, then
	$-\ln C(x) \sim m_+^* \ln|x|$ as $x\to+\infty$ (and likewise for the put as $x\to-\infty$),
	\begin{gather}
		\frac{d(x)^2}{2} = (1 + m_\pm^*)\ln|x| - \frac{3}{2}\ln\ln|x| + o(\ln|x|),
		\nonumber\\
		\lim_{x\to\pm\infty} \frac{v(x)}{x^2 / \ln|x|} = \frac{1}{2(1 + m_\pm^*)},
		\qquad
		s(x) \sim \frac{|x|}{\sqrt{2(1 + m_\pm^*)\ln|x|}}.
		\label{eq:poly_moment}
	\end{gather}
	The boundary case $m_\pm^* \to 0$ recovers the asymptotic upper bound
	$\sigma_{\mathrm{N}}(T,x) \le |x|/\sqrt{2T\ln|x|}$ of \citet{lefloch2022bachelier},
	and~\eqref{eq:poly_moment} is consistent with the moment criterion
	$v(x) < x^2/(b\ln|x|)$, $b > 2(1+p)$, for the existence of
	$\E[|F_T|^{1+p}]$ established there.
	Moreover, for a smooth wing $s(x) \sim c_\pm |x|/\sqrt{\ln|x|}$ (with the
	corresponding asymptotics for $s'$ and $s''$),
	$\lim_{|x|\to\infty} (\ln|x|)^2 g(x) = \frac{1}{4}(1 - 2c_\pm^2) = \frac{1}{4}\,\frac{m_\pm^*}{1 + m_\pm^*} > 0$,
	so the wing is asymptotically free of butterfly arbitrage for every
	$m_\pm^* > 0$, as it must be for any distribution with a finite first moment.
\end{enumerate}
\end{theorem}

The proof is given in Appendix~\ref{app:moments}.

\begin{remark}
In the exponential, stretched-exponential and lognormal regimes of
Table~\ref{tab:wing_laws}, $\ln s(x) = O(\ln|x|)$ is negligible against
$d(x)^2/2$, so the leading-order identification $-\ln C \sim d^2/2$
is sufficient. Only in the polynomial regime, where both are of order $\ln|x|$,
does the prefactor shift the constant from $m_\pm^*$ to $1 + m_\pm^*$. As a
numerical check, for a Student-$t$ distribution with $\nu$ degrees of freedom
($1 + m^* = \nu$), the exact implied normal volatility gives
$d(x)^2/(2\ln x) = 2.93$ and $4.91$ at $x = 10^{64}$ for $\nu = 3$ and $\nu = 5$,
converging slowly (at the rate $\ln\ln x/\ln x$ predicted by~\eqref{eq:poly_moment})
to $\nu$, not to $m^* = \nu - 1$.
\end{remark}

\begin{table}[htbp]
\centering
\caption{Hierarchy of Bachelier wing laws vs tail behavior of $X_T = F_T - F$.}
\label{tab:wing_laws}
\footnotesize
\begin{adjustbox}{max width=\textwidth}
\begin{tabular}{@{}p{0.31\textwidth}lll@{}}
\toprule
\textbf{Distribution / Model Class} & \textbf{Call Tail $-\ln C(x)$} & \textbf{Root-Var $s(x)$} & \textbf{Total Var $v(x)$} \\
\midrule
Gaussian (Bachelier / Hull--White) & $x^2 / (2\theta)$ & $\sqrt{\theta} = O(1)$ & $\theta = O(1)$ \\
Exponential moments ($\E[e^{p|X_T|}] < \infty$, Normal Heston) & $p_\pm^* |x|$ & $O(|x|^{1/2})$ & $\dfrac{|x|}{2p_\pm^*} = O(|x|)$ \\
Stretched-exponential ($q \in (\tfrac{1}{2}, 1)$) & $c_\pm |x|^{2(1-q)}$ & $O(|x|^q)$ & $O(|x|^{2q})$ \\
Lognormal / Normal SABR ($\beta = 0$) & $\dfrac{1}{2\nu^2 T}(\ln|x|)^2$ & $O\!\left(\dfrac{|x|}{\ln|x|}\right)$ & $O\!\left(\dfrac{x^2}{\ln^2|x|}\right)$ \\
Polynomial moments (tail index $1+m_\pm^*$) & $m_\pm^* \ln|x|$ & $\dfrac{|x|}{\sqrt{2(1+m_\pm^*)\ln|x|}}$ & $\dfrac{x^2}{2(1+m_\pm^*)\ln|x|}$ \\
Boundary $m_\pm^* \to 0$ (finite mean only, \citealp{lefloch2022bachelier}) & $o(\ln|x|)$ & $\dfrac{|x|}{\sqrt{2\ln|x|}}$ & $\dfrac{x^2}{2\ln|x|}$ \\
Linear normal vol ($s(x) \sim \omega_\pm|x|$, \emph{defective}) & $\to -\infty$ ($C\to\infty$) & $\omega_\pm |x| = O(|x|)$ & $O(x^2)$ ($\int p_X > 1$) \\
\bottomrule
\end{tabular}
\end{adjustbox}
\end{table}

\section{Bachelier SSVI as the large-maturity limit of the Normal Heston model}
\label{sec:heston}

For the Black--Scholes model, \citet{gatheral2014arbitrage}
motivated SSVI by the large-maturity limit of the lognormal Heston model
$\frac{dS_t}{S_t} = \sqrt{V_t}\,dW_t$, whose implied total variance is of SVI form;
there, the It\^o drift $-\frac{1}{2}V_t\,dt$ of $\ln S_T$ enters the Riccati
equation.

Consider now the Normal Heston model for the forward
rate $F_t$:
\begin{equation}
	dF_t = \sqrt{V_t}\,dW_t, \qquad
	dV_t = \kappa(\bar V - V_t)\,dt + \xi\sqrt{V_t}\,dZ_t, \qquad
	d\langle W, Z\rangle_t = \rho\,dt.
	\label{eq:bachelier_heston}
\end{equation}
Because $F_t$ is already an arithmetic martingale, $X_T = F_T - F_0 = \int_0^T \sqrt{V_t}\,dW_t$
has \emph{no} $-\frac{1}{2}V_t\,dt$ drift. The cumulant generating function is
affine, $\ln\E[e^{pX_T}] = \mathcal{A}(p,T) + \mathcal{B}(p,T)V_0$, where $\mathcal{B}$ solves a Riccati
equation. As $T \to \infty$, $\mathcal{B}(p,T)$ converges to the smaller stationary root
$y^*(p)$ and $\mathcal{A}(p,T)/T \to \kappa\bar V y^*(p)$, so that
$\lim_{T\to\infty} T^{-1}\ln\E[e^{pX_T}] = \kappa\bar V y^*(p)$. With
$\theta := \bar V T$ and $\phi := \frac{\xi}{\kappa\theta}$,
we write $\Lambda(p) := \kappa\theta y^*(p)$ for this
large-maturity approximation of $\ln\E[e^{pX_T}]$:
\begin{equation}
	\frac{1}{2}\xi^2 y^2 + (\rho\xi p - \kappa)y + \frac{1}{2}p^2 = 0
	\;\;\implies\;\;
	\Lambda(p) = \frac{1 - \rho u - \sqrt{(1 - \rho u)^2 - u^2}}{\theta\phi^2},
	\label{eq:cgf_heston}
\end{equation}
where $u = \theta\phi p$ (dimensionless), so that
$\Lambda(p) = \frac{1}{2}\theta p^2 + O(p^3)$, defined on the
critical strip $p \in [-p_-^*, p_+^*]$ with $p_\pm^* = \frac{1}{\theta\phi(1\pm\rho)}$.

\begin{theorem}[Exact Legendre--Fenchel transform of Normal Heston]
\label{thm:heston_legendre}
The Legendre--Fenchel rate function $I(x) := \sup_{p} \{p x - \Lambda(p)\}$
of~\eqref{eq:cgf_heston} satisfies the exact algebraic identity
\begin{equation}
	I(x)\cdot \Bigl(1 + \rho\phi x + \sqrt{(\phi x + \rho)^2 + 1 - \rho^2}\Bigr) = \frac{x^2}{\theta}
	\qquad \forall x \in \R.
	\label{eq:legendre_identity}
\end{equation}
Equating the large-deviation call tail $-\ln C(x) \sim I(x)$ with
the Bachelier asymptotic~\eqref{eq:call_tail}, $I(x) = \frac{x^2}{2v(x)}$,
yields the Bachelier SSVI (bSSVI) slice, which is the exact
large-maturity limit of the Normal Heston smile at strikes $x = yT$, $y \ne 0$
(Proposition~\ref{prop:heston_limit} in Appendix~\ref{app:heston}):
\begin{equation}
\begin{gathered}
	v(T, x) = \sigma_{\mathrm{N}}^2(T, x)\,T
	= \frac{\theta}{2}\Bigl(1 + \rho\phi x + \sqrt{(\phi x + \rho)^2 + 1 - \rho^2}\Bigr),\\
	 \theta = \sigma_{\mathrm{N},\mathrm{ATM}}^2(T)\,T.
\end{gathered}
	\label{eq:nssvi_slice}
\end{equation}
\end{theorem}

\begin{proof}
Let $z = \phi x$, $u = \theta\phi p$ and
\[
	S(u) = \sqrt{(1-\rho u)^2 - u^2} = \sqrt{1 - 2\rho u - (1-\rho^2)u^2}.
\]
Since
$p x = u z / (\theta\phi^2)$,
\[
	I(x) = \frac{1}{\theta\phi^2}\sup_{u}\bigl\{(z + \rho)u + S(u) - 1\bigr\}.
\]
The first-order condition $z + \rho = -S'(u)$ reads $(z + \rho)S = \rho + (1-\rho^2)u$.
Setting $t = \rho + (1-\rho^2)u$, we have $S^2 = \frac{1 - t^2}{1 - \rho^2}$, so
$(z + \rho)^2(1 - t^2) = (1 - \rho^2)t^2$, which gives $t = \frac{z + \rho}{R}$ and
$S = \frac{1}{R}$ with $R = \sqrt{(z + \rho)^2 + 1 - \rho^2}$. Substituting
$u = \frac{t - \rho}{1 - \rho^2}$ and $S = \frac{1}{R}$,
\begin{align*}
	(z + \rho)u + S - 1
	&= \frac{1}{1 - \rho^2}\left(\frac{(z + \rho)^2 + 1 - \rho^2}{R} - \rho(z + \rho) - (1 - \rho^2)\right)\\
	&= \frac{R - (1 + \rho z)}{1 - \rho^2}
	= \frac{z^2}{1 + \rho z + R},
\end{align*}
since $R^2 - (1 + \rho z)^2 = (z + \rho)^2 + 1 - \rho^2 - (1 + 2\rho z + \rho^2 z^2) = (1 - \rho^2)z^2$.
Hence $I(x) = \frac{z^2}{\theta\phi^2(1 + \rho z + R)} = \frac{x^2}{\theta(1 + \rho z + R)}$,
and setting $v(x) = \frac{x^2}{2I(x)}$ yields~\eqref{eq:nssvi_slice}.
\end{proof}

\section{No-arbitrage conditions and the Bachelier SSVI surface backbone}
\label{sec:noarb}

Although the slice formula~\eqref{eq:nssvi_slice} for $v(T,x)$ shares
the algebraic form of Black--Scholes SSVI, its no-arbitrage domain and
its maturity backbone $\phi(\theta)$ are fundamentally different.

\subsection{Exact butterfly no-arbitrage domain}

Write $z = \phi x$, $R(z) = \sqrt{(z+\rho)^2 + 1 - \rho^2}$, and
$f(z) = \frac{1}{2}(1 + \rho z + R(z))$, so $v(x) = \theta f(z)$.
Substituting into~\eqref{eq:gn_v} separates the dimensionless moneyness $z$ from
the dimensionless curvature parameter $\theta\phi^2$:
\begin{equation}
\begin{gathered}
	g(x) = A(\rho, z) - \theta\phi^2\,H(\rho, z),\\
	A(\rho, z) := \left(1 - \frac{z f'(z)}{2f(z)}\right)^2,
	\qquad
	H(\rho, z) := \frac{(f'(z))^2}{4f(z)} - \frac{f''(z)}{2}.
\end{gathered}
	\label{eq:gn_decomp}
\end{equation}
Notice that $\theta$ has units of $\text{rate}^2$ and $\phi$ has units
of $\text{rate}^{-1}$, so $\theta\phi^2$ is
\emph{dimensionless}, whereas $\theta\phi$ has units of $\text{rate}$
and cannot appear in a scale-invariant condition.

\begin{figure}[htbp]
\centering
\begin{adjustbox}{max width=\textwidth}
\begin{tikzpicture}
\begin{groupplot}[
    group style={group size=2 by 1, horizontal sep=2.1cm},
    scale only axis,
    width=0.38\textwidth,
    height=4.5cm,
    grid=major,
    grid style={dashed,gray!30},
    tick label style={font=\footnotesize},
    label style={font=\small},
    title style={font=\footnotesize\bfseries, align=center},
    legend style={
        at={(0.5,-0.26)},
        anchor=north,
        font=\scriptsize,
        draw=gray!50,
        fill=white,
        /tikz/every even column/.append style={column sep=0.4em}
    }
]
\nextgroupplot[
    title={(a) Butterfly Bound $\theta\phi^2 \le \Psi^2(\rho)$\\vs Closed-Form and Black--Scholes Bounds},
    xlabel={$|\rho|$},
    ylabel={Maximal $\theta\phi^2$},
    xmin=0, xmax=1,
    ymin=0, ymax=21
]
\addplot[line width=1.1pt, blue!80!black, mark=*, mark size=1.4pt] coordinates {
    (0.00,19.7980) (0.10,17.1865) (0.20,14.9892) (0.25,14.0138)
    (0.30,13.1071) (0.40,11.4682) (0.50,10.0180) (0.60,8.7132)
    (0.70,7.5159) (0.75,6.9457) (0.80,6.3873) (0.90,5.2722)
    (0.95,4.6829) (0.99,4.1526) (1.00,4.0000)
};
\addlegendentry{Exact Bachelier bound $\Psi^2(\rho)$}

\addplot[line width=1.1pt, red!80!black, dashed] coordinates {
    (0.00,8.0000) (0.10,7.2727) (0.20,6.6667) (0.30,6.1538)
    (0.40,5.7143) (0.50,5.3333) (0.60,5.0000) (0.70,4.7059)
    (0.80,4.4444) (0.90,4.2105) (1.00,4.0000)
};
\addlegendentry{Closed-form sufficient bound $8/(1+|\rho|)$}

\addplot[line width=1.1pt, black!60, dotted] coordinates {
    (0.00,4.0000) (0.20,3.3333) (0.40,2.8571) (0.60,2.5000)
    (0.80,2.2222) (1.00,2.0000)
};
\addlegendentry{Black--Scholes bound $4/(1+|\rho|)$}

\nextgroupplot[
    title={(b) Implied CDF $F_X(x) = 1 + C'(x)$\\($\sqrt{\theta}=100\text{ bps}, \phi=150, \rho=-0.3$)},
    xlabel={$x = K - F$ (bps)},
    ylabel={$F_X(x)$},
    xmin=-800, xmax=800,
    xtick={-800,-400,0,400,800},
    ymin=-0.1, ymax=1.05,
    extra y ticks={0,1}, extra y tick style={grid style={black!50, solid}}
]
\addplot[line width=1.1pt, blue!80!black] coordinates {
    (-800,0.0015) (-700,0.0026) (-600,0.0046) (-500,0.0083) (-400,0.0152) (-300,0.0284)
    (-250,0.0395) (-200,0.0558) (-150,0.0811) (-100,0.1238) (-75,0.1580) (-50,0.2087)
    (-25,0.2878) (0,0.4102) (25,0.5693) (50,0.7167) (75,0.8181) (100,0.8802)
    (150,0.9429) (200,0.9703) (250,0.9838) (300,0.9909) (400,0.9970) (500,0.9990)
    (600,0.9996) (700,0.9999) (800,1.0000)
};
\addlegendentry{$q = 0.50$ (proper density, $\int p_X = 1$)}

\addplot[line width=1.1pt, teal!80!black, dashed] coordinates {
    (-800,0.0070) (-700,0.0079) (-600,0.0091) (-500,0.0108) (-400,0.0134) (-300,0.0181)
    (-250,0.0223) (-200,0.0291) (-150,0.0417) (-100,0.0689) (-75,0.0958) (-50,0.1420)
    (-25,0.2247) (0,0.3654) (25,0.5558) (50,0.7287) (75,0.8396) (100,0.9010)
    (150,0.9547) (200,0.9749) (250,0.9843) (300,0.9893) (400,0.9942) (500,0.9964)
    (600,0.9976) (700,0.9984) (800,0.9988)
};
\addlegendentry{$q = 0.75$ (proper density, $\int p_X = 1$)}

\addplot[line width=1.1pt, red!80!black, dashdotted] coordinates {
    (-800,-0.0760) (-700,-0.0756) (-600,-0.0749) (-500,-0.0739) (-400,-0.0720) (-300,-0.0682)
    (-250,-0.0645) (-200,-0.0581) (-150,-0.0456) (-100,-0.0173) (-75,0.0117) (-50,0.0629)
    (-25,0.1569) (0,0.3205) (25,0.5429) (50,0.7403) (75,0.8604) (100,0.9226)
    (150,0.9722) (200,0.9888) (250,0.9958) (300,0.9993) (400,1.0024) (500,1.0037)
    (600,1.0044) (700,1.0048) (800,1.0050)
};
\addlegendentry{$q = 1.00$ (defective, $\int p_X \approx 1.083$)}
\end{groupplot}
\end{tikzpicture}
\end{adjustbox}
\caption{Left: Exact Bachelier SSVI butterfly bound $\Psi^2(\rho)$
vs the closed-form sufficient bound $8/(1+|\rho|)$ and Gatheral--Jacquier's
Black--Scholes curvature bound $4/(1+|\rho|)$; both Bachelier curves meet at
$4$ as $|\rho|\to 1^-$ (in practice $|\rho| \le \frac{\sqrt{3}}{2} \approx 0.866$
under~\eqref{eq:map_q12}). Right: Implied cumulative distribution $F_X(x)$ showing
proper tail convergence ($F_X(-\infty)=0, F_X(+\infty)=1$) for $q \in [\tfrac{1}{2},1)$
versus $F_X(-\infty) = 1 - h(\omega_-) \approx -0.077$ and
$F_X(+\infty) = h(\omega_+) \approx 1.006$ for linear normal volatility wings
($q=1$, $\omega_\pm = \frac{1\pm\rho}{2}\sqrt{\theta}\,\phi$, Theorem~\ref{thm:dichotomy}).}
\label{fig:bf_and_cdf}
\alttext{Two line charts. Left: three decreasing bounds against the absolute correlation; the exact Bachelier bound falls from about 19.8 to 4, the closed-form bound from 8 to 4, and the Black-Scholes bound from 4 to 2. Right: implied distribution functions; the two proper ones rise from 0 to 1, while the linear-wing one dips below 0 on the left and exceeds 1 on the right.}
\end{figure}
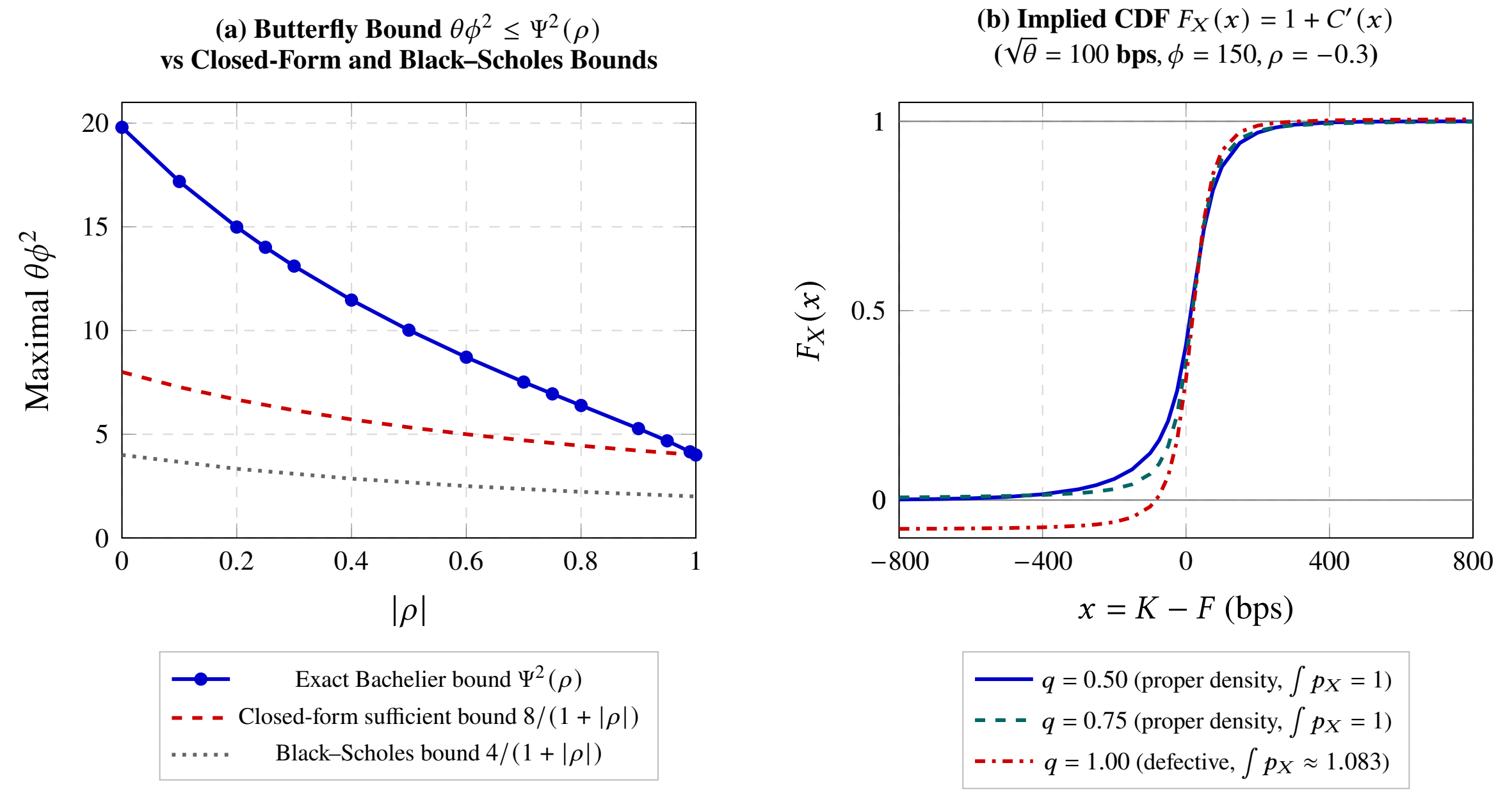

\begin{theorem}[Butterfly no-arbitrage for Bachelier SSVI]
\label{thm:bf_nssvi}
Let $\theta > 0$, $\phi > 0$ and $\rho \in (-1,1)$ in~\eqref{eq:nssvi_slice}.
\begin{enumerate}[label=(\roman*)]
	\item The slice~\eqref{eq:nssvi_slice} is free of butterfly arbitrage
	($g(x) \ge 0$ for all $x \in \R$) if and only if
	\begin{equation}
		\theta\phi^2 \le \Psi^2(\rho)
		:= \min_{z \in \R : H(\rho,z) > 0} \frac{A(\rho, z)}{H(\rho, z)}.
		\label{eq:exact_psi_bound}
	\end{equation}
	\item At $\rho = 0$, $A(0,z)/H(0,z) = \frac{2R(R+1)}{R-2}$ for $R = \sqrt{z^2+1} > 2$,
	which attains its exact global minimum at $R^* = 2 + \sqrt{6}$
	($|z^*| = \sqrt{9 + 4\sqrt{6}} \approx 4.335661$):
	\begin{equation}
\begin{gathered}
		\Psi^2(0) = 10 + 4\sqrt{6} = \bigl(\sqrt{6} + 2\bigr)^2 \approx 19.797959\\
		 \bigl(\sqrt{\theta}\,\phi \le \sqrt{6} + 2 \approx 4.449490\bigr).
\end{gathered}
		\label{eq:rho0_bound}
	\end{equation}
	\item For all $\rho \in (-1,1)$, $(1 + |\rho|)\Psi^2(\rho) \ge 8$,
	and $(1 + |\rho|)\Psi^2(\rho) \to 8$ as $|\rho| \to 1^-$;
	moreover, $(1 + |\rho|)\Psi^2(\rho)$ is strictly decreasing in $|\rho|$,
	from $10 + 4\sqrt{6} \approx 19.798$ at $\rho = 0$ to this limit
	(Figure~\ref{fig:bf_and_cdf}a).
	Consequently, the closed-form inequality
	\begin{equation}
		\theta\phi^2(1 + |\rho|) \le 8
		\quad \Longleftrightarrow \quad
		\phi \le \frac{2\sqrt{2}}{\sqrt{\theta(1 + |\rho|)}}
		\label{eq:sufficient_bf}
	\end{equation}
	is a global sufficient condition for absence of butterfly arbitrage
	across all $\rho \in (-1,1)$, and is asymptotically tight as $|\rho| \to 1$.
\end{enumerate}
\end{theorem}

\begin{proof}
At $\rho = 0$, $z^2 = R^2 - 1$, $f(z) = (R+1)/2$, $f'(z) = z/(2R)$ and
$f''(z) = 1/(2R^3)$. Then $1 - \frac{z f'}{2f} = \frac{R+1}{2R}$, so
$A(0,z) = \frac{(R+1)^2}{4R^2}$, while
$H(0,z) = \frac{R^2-1}{8R^2(R+1)} - \frac{1}{4R^3} = \frac{(R-2)(R+1)}{8R^3}$.
For $R > 2$, $\frac{A(0,z)}{H(0,z)} = \frac{2R(R+1)}{R-2} = 2(u + 5 + 6/u)$ with
$u = R - 2 > 0$, whose minimum on $(0,\infty)$ is $2(5 + 2\sqrt{6}) = 10 + 4\sqrt{6}$
at $u = \sqrt{6}$. At $z = 0$ we have $f(0) = 1$, $f'(0) = \rho$ and
$f''(0) = \frac{1-\rho^2}{2}$, so $A(\rho,0) = 1$ and
$H(\rho,0) = \frac{2\rho^2 - 1}{4} \to \frac{1}{4}$ as $|\rho| \to 1^-$, giving
$\lim_{|\rho|\to 1^-}(1+|\rho|)\frac{A(\rho,0)}{H(\rho,0)} = 2 \times 4 = 8$.
Since $\Psi^2(\rho) \le A(\rho,0)/H(\rho,0)$ whenever $2\rho^2 > 1$,
this gives $\limsup_{|\rho|\to 1^-}(1+|\rho|)\Psi^2(\rho) \le 8$.
The lower bound $(1+|\rho|)\Psi^2(\rho) \ge 8$, which is the
sufficiency of~\eqref{eq:sufficient_bf}, is proved in Appendix~\ref{app:bf8}
by reducing $g \ge 0$ to the non-negativity of an explicit
bivariate polynomial; the monotonicity is proved there by the same
elimination technique.
\end{proof}

Compare~\eqref{eq:sufficient_bf} with Gatheral--Jacquier's Black--Scholes bounds
$\theta_{\mathrm{BS}}\phi(1+|\rho|) \le 4$ and $\theta_{\mathrm{BS}}\phi^2(1+|\rho|) \le 4$:
\begin{enumerate}
	\item The linear-in-$\phi$ Roger Lee bound $\theta_{\mathrm{BS}}\phi(1+|\rho|) \le 4$
	has no Bachelier analogue.
	\item The quadratic curvature bound $\theta\phi^2(1+|\rho|) \le 8$
	is twice as wide in variance ($\sqrt{2}$ wider in $\phi$) as in
	Black--Scholes, and up to $4.95\times$ wider near $\rho = 0$.
\end{enumerate}

Figure~\ref{fig:bf_and_cdf} illustrates both the exact butterfly no-arbitrage
boundary $\Psi^2(\rho)$ compared to its closed-form
sufficient bound $8/(1+|\rho|)$ and the Black--Scholes curvature bound
$4/(1+|\rho|)$ (left panel), and the cumulative distribution function
$F_X(x) = \Phi(d(x)) + s'(x)\varphi(d(x))$ of the $q\text{-bSSVI}$ slice
\eqref{eq:q_nssvi} for $q \in \{\tfrac{1}{2}, \tfrac{3}{4}, 1\}$ (right panel):
for $q = 1$ (linear normal volatility wings, Theorem~\ref{thm:dichotomy}) the
implied distribution function leaves $[0,1]$ in both wings.

\subsection{Why the surface backbone \texorpdfstring{$\phi(\theta)$}{phi(theta\_N)} must differ in the Bachelier model}
\label{sec:backbone}

In Black--Scholes SSVI, Gatheral and Jacquier had to reconcile two incompatible
scaling laws:
\begin{align*}
	\theta_{\mathrm{BS}}\phi_{\mathrm{BS}}^2 &\le \frac{4}{1+|\rho|}
	\qquad \bigl(\text{forcing } \phi_{\mathrm{BS}} = O(\theta_{\mathrm{BS}}^{-1/2}) \text{ as } \theta_{\mathrm{BS}}\to 0\bigr),\\
	\theta_{\mathrm{BS}}\phi_{\mathrm{BS}} &\le \frac{4}{1+|\rho|}
	\qquad \bigl(\text{forcing } \phi_{\mathrm{BS}} = O(\theta_{\mathrm{BS}}^{-1}) \text{ as } \theta_{\mathrm{BS}}\to\infty\bigr).
\end{align*}
That conflict forced them to introduce the inhomogeneous power-law backbone
$\phi_{\mathrm{BS}}(\theta_{\mathrm{BS}}) = \eta\,\theta_{\mathrm{BS}}^{-\gamma}(1 + \theta_{\mathrm{BS}})^{\gamma-1}$,
which relies on $\theta_{\mathrm{BS}}$ being dimensionless.

In the Bachelier model:
\begin{enumerate}[label=(\roman*)]
	\item $\theta = \sigma_{\mathrm{N},\mathrm{ATM}}^2 T$ has
	dimensions of $\text{rate}^2$ (typically $\theta \sim 10^{-4}$
	in decimal units or $10^4$ in bps$^2$), so writing $1 + \theta$
	is dimensionally invalid;
	\item there is no $\theta\phi \le \text{const}$ bound at
	large maturities: the only butterfly bound at \emph{all} maturities
	$T \in (0,\infty)$ is $\theta\phi(\theta)^2 \le \Psi^2(\rho)$,
	which scales as $\phi(\theta) = O(\theta^{-1/2})$.
\end{enumerate}

Consequently, in the Bachelier model, a pure power-law / scale-invariant backbone
is globally arbitrage-free on the entire maturity axis $T \in (0,\infty)$:

\begin{theorem}[Arbitrage-free Bachelier SSVI surfaces]
\label{thm:bachelier_surface}
Let $T \mapsto \theta(T) = \sigma_{\mathrm{N},\mathrm{ATM}}^2(T)\,T$
be non-decreasing ($\partial_T \theta(T) \ge 0$), and define the
Bachelier SSVI surface~\eqref{eq:nssvi_slice} with correlation $\rho \in (-1,1)$
and backbone:
\begin{equation}
	\phi(\theta)
	= \frac{\eta}{\sqrt{\theta}}\left(1 + \frac{\theta}{\theta_*}\right)^{\!\gamma - \frac{1}{2}},
	\qquad \gamma \in \left[0, \tfrac{1}{2}\right],
	\label{eq:bachelier_backbone}
\end{equation}
where $\eta > 0$ is dimensionless and $\theta_* > 0$ is a reference
normal variance scale (in $\text{rate}^2$). In the scale-invariant case
$\gamma = \tfrac{1}{2}$, $\theta_*$ drops out completely and
\eqref{eq:bachelier_backbone} reduces to the 2-parameter Heston-like backbone:
\begin{equation}
	\begin{aligned}
	\phi(\theta) &= \frac{\eta}{\sqrt{\theta}}, \\
	v(T, x) &= \frac{\theta}{2}\left(
	1 + \rho\eta\frac{x}{\sqrt{\theta}} + \sqrt{\left(\eta\frac{x}{\sqrt{\theta}} + \rho\right)^2 + 1 - \rho^2}
	\right).
	\end{aligned}
	\label{eq:scale_invariant_nssvi}
\end{equation}
Then:
\begin{enumerate}[label=(\alph*)]
	\item \emph{Global calendar-spread no-arbitrage:} For every $\gamma \in [0, \tfrac{1}{2}]$
	and $\rho \in (-1,1)$, $\theta\phi(\theta)$
	is non-decreasing and satisfies Gatheral--Jacquier's calendar condition
	$0 \le \partial_{\theta}(\theta\phi(\theta))
	\le \frac{1+\sqrt{1-\rho^2}}{\rho^2}\phi(\theta)$
	for all $\theta > 0$, so $\partial_T v(T,x) \ge 0$
	for all $(T,x) \in (0,\infty)\times\R$.
	\item \emph{Global butterfly no-arbitrage:} Since
	$\sup_{\theta > 0} \theta\phi(\theta)^2 = \eta^2$,
	the entire surface is free of butterfly arbitrage at all strikes $x \in \R$
	and all maturities $T \in (0,\infty)$ if and only if
	\begin{equation}
		\eta \le \Psi(\rho),
		\qquad \text{for which } \eta\sqrt{1 + |\rho|} \le 2\sqrt{2} \text{ is globally sufficient.}
		\label{eq:eta_bound}
	\end{equation}
\end{enumerate}
\end{theorem}

\begin{proof}
For~\eqref{eq:bachelier_backbone}, $\theta\phi(\theta)
= \eta\sqrt{\theta}(1 + \theta/\theta_*)^{\gamma-1/2}$,
whose logarithmic derivative with respect to $\theta$ satisfies
\[
	\frac{\theta\partial_{\theta}(\theta\phi)}{\theta\phi}
	= \frac{1}{2} - \left(\frac{1}{2} - \gamma\right)\frac{\theta}{\theta_* + \theta}
	\in \left[\gamma, \frac{1}{2}\right] \subset [0, 1] \le \frac{1 + \sqrt{1 - \rho^2}}{\rho^2},
\]
proving~(a). Moreover, $\theta\phi(\theta)^2
= \eta^2 (1 + \theta/\theta_*)^{2\gamma - 1} \le \eta^2$ for all
$\theta > 0$ since $2\gamma - 1 \le 0$, so Theorem~\ref{thm:bf_nssvi}
gives~(b).
\end{proof}

Notice the economic interpretation of~\eqref{eq:scale_invariant_nssvi}: at
$\gamma = \tfrac{1}{2}$, the normal volatility smile
$\sigma_{\mathrm{N}}(T,x)/\sigma_{\mathrm{N},\mathrm{ATM}}(T)$ is a pure function
of the Gaussian $z$-score $d_{\mathrm{ATM}} = \frac{K - F}{\sigma_{\mathrm{N},\mathrm{ATM}}(T)\sqrt{T}}$.
For $\gamma \in [0, \tfrac{1}{2})$, the ATM normal skew
$\partial_x \sigma_{\mathrm{N}}(T,0) = \frac{1}{2}\rho\eta T^{-1/2}(1 + \theta/\theta_*)^{\gamma-1/2}$
decays faster than $T^{-1/2}$ at long maturities while remaining globally
arbitrage-free.

\begin{remark}[Short-maturity regularized Bachelier SSVI backbone]
\label{rem:reg_backbone}
In continuous-time stochastic volatility diffusions (such as Normal SABR or
Normal Heston at short horizons $T \ll 1/\kappa$), the implied normal volatility
smile $\sigma_{\mathrm{N}}(T,x)$ converges to a non-degenerate limit as $T \to 0$,
so $\phi(\theta)$ approaches a \emph{finite} positive constant
$\phi_0 \in (0,\infty)$ as $\theta \to 0$ (where
$\theta\phi^2 \sim \phi_0^2\theta \to 0$) rather than
diverging as $\theta^{-1/2}$, and only transitions to
$O(\theta^{-1/2})$ at long maturities $\theta \gg \theta_*$
where the butterfly bound $\theta\phi^2 \le \Psi^2(\rho)$
becomes active. Replacing~\eqref{eq:bachelier_backbone} by the short-time
regularized 3-parameter Bachelier backbone
\begin{equation}
\begin{gathered}
	\phi^{\mathrm{reg}}(\theta)
	= \frac{\phi_0}{\bigl(1 + \theta/\theta_*\bigr)^{\!\delta}}
	\quad (\delta \in [\tfrac{1}{2}, 1]),\\
	\phi^{\mathrm{reg}}\big|_{\delta=\frac{1}{2}}(\theta)
	= \frac{\phi_0}{\sqrt{1 + \theta/\theta_*}}
	= \frac{\eta_\infty}{\sqrt{\theta_* + \theta}},
\end{gathered}
	\label{eq:reg_bachelier_backbone}
\end{equation}
with $\eta_\infty := \phi_0\sqrt{\theta_*}$, satisfies:
\begin{enumerate}[nosep,label=(\roman*)]
	\item \emph{Finite short-time smile:} $\phi^{\mathrm{reg}}(0) = \phi_0 < \infty$ as $\theta \to 0$;
	\item \emph{Global calendar-spread no-arbitrage for all $\delta \in [0,1]$:}
	$\frac{\theta\partial_{\theta}(\theta\phi^{\mathrm{reg}})}{\theta\phi^{\mathrm{reg}}}
	= 1 - \delta\frac{\theta}{\theta_* + \theta} \in [1-\delta, 1] \subset [0,1] \le \frac{1+\sqrt{1-\rho^2}}{\rho^2}$;
	\item \emph{Global butterfly no-arbitrage for all $T \in (0,\infty)$ (at $\delta = \tfrac{1}{2}$):}
	\[
	\sup_{\theta > 0} \theta\phi^{\mathrm{reg}}(\theta)^2
	= \sup_{\theta > 0} \frac{\phi_0^2\theta_*\theta}{\theta_* + \theta}
	= \eta_\infty^2 \le \Psi^2(\rho)
	\]
	whenever $\eta_\infty = \phi_0\sqrt{\theta_*} \le \Psi(\rho)$.
\end{enumerate}
\end{remark}

\subsection{Maturity-dependent Bachelier eSSVI (\texorpdfstring{$\text{beSSVI}$}{beSSVI}) and \texorpdfstring{$q\text{-beSSVI}$}{q-beSSVI}}
\label{sec:nessvi}

For the Black--Scholes model, extended SSVI (eSSVI) \citep{cohort2019robust, mingone2022essvi}
relaxes the constant-$\rho$ and 1D-backbone assumptions of SSVI by allowing all
three slice parameters $(\theta_i^{\mathrm{BS}}, \rho_i, \phi_i)$ to vary across pillar
maturities $0 < T_1 < T_2 < \dots < T_M$. In the Bachelier model, a maturity-dependent
extension is doubly important: empirically, interest-rate swaption cubes and cap
surfaces exhibit pronounced term structure in both skew $\rho(T)$ and curvature
$\phi(T)$; theoretically, even a time-homogeneous stochastic volatility model
such as exact Normal SABR induces a maturity-dependent decay in effective skew
and curvature via finite-time heat-kernel diffusion on $\mathbb{H}^2$
(Section~\ref{sec:sabr_link}). Calendar-spread no-arbitrage across expiries is
a static constraint when the options share the same underlying, as for a
diagonal of mid-curve swaptions on a given forward swap, options of different
expiries on the same STIR futures contract, or OTC commodity spread options on a
fixed pair of delivery months (Section~\ref{sec:swaption_critique}). For
constant-tenor swaption surfaces, independent slices are usually sufficient,
and the surface results below are given for completeness. Calibrations of these
surface parameterizations to exact Normal SABR surfaces across six maturities
and six parameter regimes are reported in Appendix~\ref{app:surface}.

Define the Bachelier eSSVI ($\text{beSSVI}$) slice at pillar $T_i$
($i = 1,\dots,M$) in terms of ATM normal total variance
$\theta_i := \sigma_{\mathrm{N},\mathrm{ATM}}^2(T_i)\,T_i > 0$
(in $\text{rate}^2$), correlation $\rho_i \in (-1,1)$, and total-variance wing
scale $\psi_i := \theta_i\phi_i > 0$ (in $\text{rate}$ units, as in eSSVI):
\begin{equation}
\begin{gathered}
	v(T_i, x)
	= \frac{1}{2}\left(
	\theta_i + \rho_i\psi_i x
	+ \sqrt{\bigl(\psi_i x + \theta_i\rho_i\bigr)^2 + \theta_i^2(1 - \rho_i^2)}
	\right),\\
	 i = 1,\dots,M.
\end{gathered}
	\label{eq:nessvi_slice}
\end{equation}
Let $a_i^\pm := \frac{1 \pm \rho_i}{2}\psi_i$ denote the right and left
asymptotic total-variance slopes ($v(T_i,x) \sim a_i^\pm |x|$ as
$x \to \pm\infty$), and let
$\theta_i\phi_i^2 = \psi_i^2/\theta_i$
denote the dimensionless Bachelier curvature parameter.

\begin{theorem}[No-Arbitrage Parameterization and Interpolation of Bachelier eSSVI ($\text{beSSVI}$)]
\label{thm:nessvi}
Let $0 < T_1 < T_2 < \dots < T_M$ be pillar maturities with $\text{beSSVI}$
parameters $\{(\theta_i, \rho_i, \psi_i)\}_{i=1}^M$. Then:
\begin{enumerate}[label=(\alph*)]
	\item \emph{Slice butterfly no-arbitrage}:
	Each slice $T_i$ is free of butterfly arbitrage on $\R$ if and only if
	\begin{equation}
\begin{gathered}
		\theta_i\phi_i^2 = \frac{\psi_i^2}{\theta_i}
		\le \Psi^2(\rho_i)\\
		 \left(\text{for which } \frac{\psi_i^2}{\theta_i}(1 + |\rho_i|) \le 8 \text{ is globally sufficient}\right).
\end{gathered}
		\label{eq:nessvi_bf}
	\end{equation}
	This differs from Black--Scholes eSSVI, where the butterfly condition
	$\psi_i^{\mathrm{BS}} = \theta_i^{\mathrm{BS}}\phi_i \le \min\bigl(\frac{4}{1+|\rho_i|}, \sqrt{\frac{4\theta_i^{\mathrm{BS}}}{1+|\rho_i|}}\bigr)$
	bounds $\psi_i^{\mathrm{BS}}$ by the constant $\frac{4}{1+|\rho_i|}$ of Lee's
	moment formula \citep{lee2004moment} at all maturities, while the calendar
	condition requires $\psi_i^{\mathrm{BS}}$ to be non-decreasing (for a constant
	correlation). The admissible interval $[\psi_{i-1}^{\mathrm{BS}}, \frac{4}{1+|\rho_i|}]$
	thus narrows as maturity increases and may become empty. In Bachelier eSSVI,
	the butterfly bound $\psi_i \le \Psi(\rho_i)\sqrt{\theta_i}$ grows like
	$\sqrt{\theta_i}$, without bound as $T_i \to \infty$, so the admissible
	interval for $\psi_i$ widens with maturity.
	\item \emph{Pairwise calendar-spread no-arbitrage:}
	For any $i \ge 2$, $v(T_i, x) \ge v(T_{i-1}, x)$
	holds for all $x \in \R$ whenever
	\begin{equation}
		\theta_i \ge \theta_{i-1}, \qquad
		\psi_i - \psi_{i-1} \ge |\rho_i\psi_i - \rho_{i-1}\psi_{i-1}|
		\quad (\Longleftrightarrow a_i^\pm \ge a_{i-1}^\pm),
		\label{eq:nessvi_cal_nec}
	\end{equation}
	and the wing scale per unit variance does not increase,
	\begin{equation}
		\phi_i \le \phi_{i-1}
		\quad \Longleftrightarrow \quad
		\frac{\psi_i}{\psi_{i-1}} \le \frac{\theta_i}{\theta_{i-1}}.
		\label{eq:gamma_cal}
	\end{equation}
	Conditions~\eqref{eq:nessvi_cal_nec} alone are not sufficient: without
	\eqref{eq:gamma_cal}, slices with $a_i^\pm \ge a_{i-1}^\pm$ can still cross.
	\item \emph{Mingone-style explicit sequential box parameterization:}
	Given $(\theta_{i-1}, \rho_{i-1}, \psi_{i-1})$ at pillar $i-1$
	and $\theta_i \ge \theta_{i-1}$, any $\psi_i$ in
	the closed interval $[\psi_i^{\min}, \psi_i^{\max}]$ with
	\begin{equation}
		\begin{aligned}
		\psi_i^{\min} &:= \max\!\left(\frac{1 + \rho_{i-1}}{1 + \rho_i},\, \frac{1 - \rho_{i-1}}{1 - \rho_i}\right)\psi_{i-1}
		\qquad (\psi_1^{\min} := 0), \\
		\psi_i^{\max} &:= \min\!\left(\Psi(\rho_i)\sqrt{\theta_i},\,
		\theta_i\,\phi_{i-1}\right)
		\end{aligned}
		\label{eq:nessvi_box}
	\end{equation}
	(non-empty whenever $\psi_i^{\min} \le \psi_i^{\max}$) produces an
	arbitrage-free $\text{beSSVI}$ surface across pillars $1,\dots,i$.
	\item \emph{Convexity of the Bachelier butterfly bound under linear wing interpolation:}
	For any intermediate maturity $T \in [T_i, T_{i+1}]$ with variance weight
	$\lambda := \frac{\theta(T) - \theta_i}{\theta_{i+1} - \theta_i} \in [0,1]$,
	interpolate $(\theta(\lambda), \psi(\lambda), \rho(\lambda)\psi(\lambda))$
	linearly in $\lambda$ (equivalently, interpolate $\theta$ and the
	wing slopes $a^\pm$ linearly in $\lambda$). Then $\partial_\lambda v(\lambda,x) \ge 0$
	for all $x \in \R$, and the Bachelier butterfly functional satisfies the exact
	second-derivative identity:
	\begin{equation}
\begin{aligned}
		\frac{d^2}{d\lambda^2}\Bigl[\theta(\lambda)\phi(\lambda)^2\bigl(1 \pm \rho(\lambda)\bigr)\Bigr]
		&= \frac{2\,\theta_i^2\,\theta_{i+1}^2}{\theta(\lambda)^3}\\
		&\quad\times\bigl(\phi_i - \phi_{i+1}\bigr)\Bigl((1 \pm \rho_i)\phi_i - (1 \pm \rho_{i+1})\phi_{i+1}\Bigr).
\end{aligned}
		\label{eq:nessvi_interp_convexity}
	\end{equation}
	Consequently, whenever $\phi_i$ and the normalized wing slopes $(1\pm\rho_i)\phi_i$
	are non-increasing with maturity ($\phi_{i+1} \le \phi_i$ and
	$(1\pm\rho_{i+1})\phi_{i+1} \le (1\pm\rho_i)\phi_i$), the butterfly ratio
	$\lambda \mapsto \theta(\lambda)\phi(\lambda)^2(1 + |\rho(\lambda)|)$
	is convex on $[0,1]$ and automatically bounded by its pillar values:
	\begin{equation}
\begin{gathered}
		\theta(T)\phi(T)^2\bigl(1 + |\rho(T)|\bigr)
		\le \max_{k \in \{i, i+1\}} \theta_k\phi_k^2\bigl(1 + |\rho_k|\bigr) \le 8,\\
		 \forall\, T \in [T_i, T_{i+1}].
\end{gathered}
		\label{eq:nessvi_interp_bound}
	\end{equation}
\end{enumerate}
\end{theorem}

The proof is given in Appendix~\ref{app:calendar}.

\begin{remark}[Maturity-dependent $q$-Bachelier eSSVI ($q\text{-beSSVI}$)]
\label{rem:q_nessvi}
Combining Theorem~\ref{thm:nessvi} with Theorem~\ref{thm:q_nssvi}(ii)--(iii)
yields $q\text{-beSSVI}$ directly:
\begin{enumerate}[nosep,label=(\roman*)]
	\item \emph{Global wing exponent $q \in [\tfrac{1}{2}, 1)$ with maturity-dependent $(\theta_i, \rho_i, \phi_i)$:}
	Replacing $(\theta_i, \psi_i)$ in the calendar inequalities
	\eqref{eq:nessvi_cal_nec}--\eqref{eq:nessvi_box} by the transformed quantities
	$\tilde\theta_{q,i} := \theta_i^{1/(2q)}$ and
	$\tilde\psi_{q,i} := \tilde\theta_{q,i}\phi_i = \theta_i^{1/(2q)}\phi_i$,
	and replacing the butterfly ceiling in~\eqref{eq:nessvi_box} by
	$\phi_i \le \Psi_q(\rho_i)/\sqrt{\theta_i}$
	(sufficiently $\phi_i \le \sqrt{c(q)}\bigl(\frac{2}{1+|\rho_i|}\bigr)^q / \sqrt{\theta_i}$),
	guarantees absence of both calendar-spread and butterfly arbitrage across all
	maturities and strikes.
	\item \emph{Maturity-dependent wing exponent $q_i = q(T_i)$:}
	Because $s(T_i,x) \sim \sqrt{\theta_i}\bigl(\frac{1\pm\rho_i}{2}\phi_i |x|\bigr)^{q_i}$
	as $|x|\to\infty$, if $q_{i-1} > q_i$ for $T_{i-1} < T_i$, then $|x|^{q_{i-1}}$
	eventually dominates $|x|^{q_i}$ as $|x|\to\infty$, causing a calendar-spread
	crossing in the far wings. Thus a necessary condition for maturity-dependent
	exponents $\{q_i\}_{i=1}^M$ to avoid asymptotic wing crossings is that $q_i$
	be \emph{non-decreasing} with maturity: $q_1 \le q_2 \le \dots \le q_M$.
\end{enumerate}
\end{remark}

\section{Generalized \texorpdfstring{$q$}{q}-Bachelier SSVI and Log-Bachelier SSVI for steeper wings}
\label{sec:q_nssvi}

In some interest-rate markets (particularly those calibrated to Normal SABR or
shifted-lognormal smiles), the empirical normal volatility smile in the wings
grows faster than $|x|^{1/2}$. By Theorem~\ref{thm:dichotomy} and
Theorem~\ref{thm:moments}(b), we can control the wing growth exponent directly by
raising the SSVI kernel to the power $q \in [\tfrac{1}{2}, 1)$ in root-variance
space:

\begin{theorem}[Generalized $q$-Bachelier SSVI ($q\text{-bSSVI}$)]
\label{thm:q_nssvi}
For a wing exponent $q \in [\tfrac{1}{2}, 1)$, define the $q\text{-bSSVI}$ slice
in normal root-variance $s(T,x) = \sigma_{\mathrm{N}}(T,x)\sqrt{T}$ by
\begin{equation}
	s(T, x) = \sqrt{\theta} \left[
	\frac{1 + \rho\phi x + \sqrt{(\phi x + \rho)^2 + 1 - \rho^2}}{2}
	\right]^q,
	\qquad \theta = \sigma_{\mathrm{N},\mathrm{ATM}}^2(T)\,T.
	\label{eq:q_nssvi}
\end{equation}
Then:
\begin{enumerate}[label=(\roman*)]
	\item \emph{Proper density and wing law:} For every $q \in [\tfrac{1}{2}, 1)$,
	$s(T,x) = O(|x|^q) = o(|x|)$ as $|x|\to\infty$, so
	$\lim_{K\to\infty} C(K) = 0$ and $\int_{-\infty}^{+\infty} p_X(x)\,dx = 1$.
	At $q = \tfrac{1}{2}$,~\eqref{eq:q_nssvi} recovers~\eqref{eq:nssvi_slice}.
	\item \emph{Closed-form butterfly no-arbitrage bound:} The slice
	\eqref{eq:q_nssvi} satisfies $g(x) \ge 0$ for all $x \in \R$
	if and only if $\theta\phi^2 \le \Psi_q^2(\rho)$, where $\Psi_q^2(\rho)$ is
	the analogue of~\eqref{eq:exact_psi_bound} for~\eqref{eq:q_nssvi} (with
	$\Psi_{1/2} = \Psi$). For all $|\rho| < 1$, a closed-form sufficient
	condition, exact in the limit $|\rho|\to 1^-$ and asymptotically exact for
	every fixed $\rho$ as $q \to 1^-$, is
	\begin{equation}
		\theta\phi^2\left(\frac{1 + |\rho|}{2}\right)^{\!2q}
		\le c(q) := \frac{1}{q(1 - q)}\left(\frac{1 - q}{q}\right)^{\!4q - 2}.
		\label{eq:q_bf_bound}
	\end{equation}
	\item \emph{Exact calendar-spread equivalence:} Because $u \mapsto u^{2q}$ is
	strictly increasing on $(0,\infty)$, $\partial_T s(T,x) \ge 0$ for all
	$x \in \R$ if and only if the transformed SSVI slice
	$\tilde w_q(T,x) := \tilde\theta_q(T)\,f(\phi_T x, \rho_T)$ with effective ATM
	level $\tilde\theta_q(T) := \theta(T)^{1/(2q)}$
	satisfies the standard SSVI/eSSVI calendar-spread conditions \citep{gatheral2014arbitrage, cohort2019robust, mingone2022essvi}.
\end{enumerate}
\end{theorem}

\begin{proof}
Substituting $s(x) = \sqrt{\theta} f(z)^q$ ($z = \phi x$) into~\eqref{eq:gn_s} gives
$g(x) = A_{q,\rho}(z) - \theta\phi^2 H_{q,\rho}(z)$ with
$A_{q,\rho}(z) = \bigl(1 - q\frac{z f'(z)}{f(z)}\bigr)^2$ and
$H_{q,\rho}(z) = q f(z)^{2q-2}\bigl[(1-q)(f'(z))^2 - f(z)f''(z)\bigr]$. Since
$A_{q,\rho} \ge 0$, $g \ge 0$ everywhere if and only if
$\theta\phi^2 \le \Psi_q^2(\rho) := \min_{H_{q,\rho}(z) > 0} A_{q,\rho}(z)/H_{q,\rho}(z)$.
The sufficiency of~\eqref{eq:q_bf_bound}, that is
$\bigl(\frac{1+|\rho|}{2}\bigr)^{2q}\Psi_q^2(\rho) \ge c(q)$, and its sharpness
in the two limits are proved in Appendix~\ref{app:q_bound}, following
\citet{dagli2027bound}. Table~\ref{tab:q_bounds} compares the two sides. The
exponent $2q$ cannot be replaced by $2$ for $q > \tfrac{1}{2}$, since the
inequality would then fail, e.g.\ for $q = 0.6$ and $\rho = 0$.
Part~(i) follows from Theorem~\ref{thm:dichotomy}(i), and part~(iii) from
$s^{1/q} = \tilde w_q$.
\end{proof}

\begin{table}[htbp]
\centering
\caption{Exact butterfly bound $\Psi_q^2(\rho)$ (computed in 50-digit
precision) vs the closed-form lower bound $\bigl(\frac{2}{1+|\rho|}\bigr)^{2q}c(q)$
of~\eqref{eq:q_bf_bound}.}
\label{tab:q_bounds}
\small
\begin{adjustbox}{max width=\textwidth}
\begin{tabular}{@{}lrrrrrrr@{}}
\toprule
& \multicolumn{6}{c}{\textbf{Exact $\bigl(\frac{1+|\rho|}{2}\bigr)^{2q}\Psi_q^2(\rho)$}} & \textbf{Closed-form $c(q)$} \\
\cmidrule(lr){2-7}
$q$ & $\rho=0.00$ & $\rho=0.25$ & $\rho=0.50$ & $\rho=0.75$ & $\rho=0.90$ & $\rho=0.99$ & ($|\rho|\to 1^-$) \\
\midrule
$0.50$ & $9.8990$ & $8.7586$ & $7.5135$ & $6.0775$ & $5.0086$ & $4.1319$ & $4.0000$ \\
$0.60$ & $5.5419$ & $5.1486$ & $4.7133$ & $4.2088$ & $3.8436$ & $3.5766$ & $3.5428$ \\
$0.70$ & $2.8723$ & $2.7754$ & $2.6701$ & $2.5531$ & $2.4748$ & $2.4236$ & $2.4177$ \\
$0.75$ & $1.9495$ & $1.9110$ & $1.8701$ & $1.8260$ & $1.7976$ & $1.7798$ & $1.7778$ \\
$0.80$ & $1.2356$ & $1.2236$ & $1.2110$ & $1.1979$ & $1.1897$ & $1.1847$ & $1.1842$ \\
$0.90$ & $0.3317$ & $0.3314$ & $0.3310$ & $0.3307$ & $0.3305$ & $0.3304$ & $0.3303$ \\
\bottomrule
\end{tabular}
\end{adjustbox}
\end{table}

\begin{remark}[Log-Damped / Normal-SABR Bachelier SSVI]
\label{rem:log_nssvi}
To match the exact logarithmic wing $s(x) = O(|x|/\ln|x|)$ of Normal SABR
($\beta = 0$) or the polynomial-moment wing $s(x) = O(|x|/\sqrt{\ln|x|})$ of
Theorem~\ref{thm:moments}(c), one can alternatively damp the linear wing of the
SSVI hyperbola $f(z) := \frac{1}{2}\bigl(1 + \rho z + \sqrt{(z+\rho)^2 + 1 - \rho^2}\bigr)$
logarithmically:
\begin{equation}
\begin{aligned}
	s(T, x) &= \frac{\sqrt{\theta}\,f(\phi x)}{\bigl(1 + b\ln(1 + (\phi x)^2)\bigr)^a}\\
	&= \frac{\sqrt{\theta}\bigl(1 + \rho\phi x + \sqrt{(\phi x + \rho)^2 + 1 - \rho^2}\bigr)}{2\bigl(1 + b\ln(1 + (\phi x)^2)\bigr)^a},\\
	&\quad a \in \left[\tfrac{1}{2}, 1\right],\; b > 0.
\end{aligned}
	\label{eq:log_nssvi}
\end{equation}
For $a = \tfrac{1}{2}$, $s(T,x) \sim \frac{\sqrt{\theta}(1\pm\rho)}{2\sqrt{2b}}\frac{|\phi x|}{\sqrt{\ln|\phi x|}}$
(polynomial moments, Theorem~\ref{thm:moments}(c), with
$1 + m_\pm^* = \frac{4b}{\theta\phi^2(1\pm\rho)^2}$). The slice
therefore has a finite first moment and vanishing call (put) prices in the
right (left) wing only if $4b \ge \theta\phi^2(1\pm\rho)^2$,
the boundary case being the upper bound of \citet{lefloch2022bachelier}: for
$a = \tfrac{1}{2}$ this is an additional no-arbitrage constraint on
$b$, which tightens as $\sqrt{\theta}\,\phi$ grows;
for $a = 1$, $s(T,x) \sim \frac{\sqrt{\theta}(1\pm\rho)}{4b}\frac{|\phi x|}{\ln|\phi x|} = O(|x|/\ln|x|)$
(Normal SABR wing). Because $1 + b\ln(1+z^2) = 1 + b z^2 + O(z^4)$ has
zero first derivative at $z=0$, it leaves both the ATM level $\sqrt{\theta}$ and
the ATM skew $s'(T,0) = \rho\sqrt{\theta}\,\phi$ invariant.
\end{remark}

\section{Exact link between Normal SABR and Bachelier SSVI}
\label{sec:sabr_link}

In the Normal SABR ($\beta = 0$) stochastic volatility model,
\begin{equation}
\begin{gathered}
	dF_t = \sigma_t\,dW_t, \qquad
	d\sigma_t = \nu\sigma_t\,dZ_t,\\
	F_0 = F, \quad \sigma_0 = \alpha, \quad d\langle W, Z\rangle_t = \rho_{\mathrm{SABR}}\,dt,
\end{gathered}
	\label{eq:normal_sabr_sde}
\end{equation}
there is a remarkably clean analytical correspondence between the SABR parameters
$(\alpha, \rho_{\mathrm{SABR}}, \nu)$ and the Bachelier SSVI parameters
$(\theta, \rho, \phi)$, both for Hagan's asymptotic formula and for
the exact Normal SABR PDE solution on the hyperbolic plane.

\subsection{Exact mapping to Hagan's Normal SABR formula}

In terms of the dimensionless strike variable $z_{\mathrm{S}} := \frac{\nu}{\alpha}x = \frac{\nu}{\alpha}(K - F)$,
Hagan's (2002) normal implied volatility formula for~\eqref{eq:normal_sabr_sde} is
\begin{equation}
\begin{gathered}
	\sigma_{\mathrm{N}}^{\mathrm{Hagan}}(T, x)
	= \sigma_{\mathrm{N},\mathrm{ATM}}^{\mathrm{Hagan}}(T)\,\frac{z_{\mathrm{S}}}{\chi(z_{\mathrm{S}})},\\
	\chi(z_{\mathrm{S}}) = \ln\!\left(\frac{\sqrt{1 + 2\rho_{\mathrm{SABR}}z_{\mathrm{S}} + z_{\mathrm{S}}^2} + z_{\mathrm{S}} + \rho_{\mathrm{SABR}}}{1 + \rho_{\mathrm{SABR}}}\right),
\end{gathered}
	\label{eq:hagan_normal}
\end{equation}
with $\sigma_{\mathrm{N},\mathrm{ATM}}^{\mathrm{Hagan}}(T) = \alpha\bigl(1 + \frac{2 - 3\rho_{\mathrm{SABR}}^2}{24}\nu^2 T\bigr)$.
Expanding~\eqref{eq:hagan_normal} around $x = 0$ gives
\begin{equation}
\begin{aligned}
	\frac{\sigma_{\mathrm{N}}^{\mathrm{Hagan}}(T, x)}{\sigma_{\mathrm{N},\mathrm{ATM}}^{\mathrm{Hagan}}(T)}
	&= 1 + \frac{1}{2}\rho_{\mathrm{SABR}}\left(\frac{\nu}{\alpha}\right)x
	+ \frac{2 - 3\rho_{\mathrm{SABR}}^2}{12}\left(\frac{\nu}{\alpha}\right)^{\!2}x^2\\
	&\quad+ \frac{\rho_{\mathrm{SABR}}(6\rho_{\mathrm{SABR}}^2 - 5)}{24}\left(\frac{\nu}{\alpha}\right)^{\!3}x^3
	+ O(x^4).
\end{aligned}
	\label{eq:hagan_taylor}
\end{equation}
Meanwhile, expanding the $q\text{-bSSVI}$ slice~\eqref{eq:q_nssvi},
$\sigma_{\mathrm{N}}(T,x)/\sigma_{\mathrm{N},\mathrm{ATM}}(T) = [f(\phi x)]^q$,
around $x = 0$ gives
\begin{equation}
	\bigl[f(\phi x)\bigr]^q = 1 + q\rho\phi x + \frac{q\bigl(1 - (3 - 2q)\rho^2\bigr)}{4}\phi^2 x^2 + O(x^3),
	\label{eq:qnssvi_taylor}
\end{equation}
and expanding the Log-Damped Normal-SABR SSVI slice~\eqref{eq:log_nssvi} with
$a = 1$ gives
\begin{equation}
	\frac{f(\phi x)}{1 + b\ln\bigl(1 + (\phi x)^2\bigr)}
	= 1 + \rho\phi x + \left(\frac{1 - \rho^2}{4} - b\right)\phi^2 x^2 + O(x^3).
	\label{eq:log_nssvi_taylor}
\end{equation}

\begin{proposition}[Exact second-order parameter maps from Normal SABR to Bachelier SSVI]
\label{prop:sabr_to_nssvi}
Matching the ATM level, ATM skew and ATM curvature of~\eqref{eq:hagan_taylor}
yields the following closed-form parameter maps from $(\alpha, \rho_{\mathrm{SABR}}, \nu)$:
\begin{enumerate}[label=(\roman*)]
	\item \emph{bSSVI ($q = \tfrac{1}{2}$, Theorem~\ref{thm:heston_legendre}):}
	At $q = \tfrac{1}{2}$, the factor $1 - (3 - 2q)\rho^2 = 1 - 2\rho^2$ in
	\eqref{eq:qnssvi_taylor} causes $\rho_{\mathrm{SABR}}^2$ to cancel out of $\phi$
	completely, yielding the linear, decoupled map:
	\begin{equation}
		\sigma_{\mathrm{N},\mathrm{ATM}}(T) = \alpha\left(1 + \frac{2 - 3\rho_{\mathrm{SABR}}^2}{24}\nu^2 T\right),
		\qquad
		\rho = \frac{\sqrt{3}}{2}\,\rho_{\mathrm{SABR}},
		\qquad
		\phi = \frac{2}{\sqrt{3}}\,\frac{\nu}{\alpha}.
		\label{eq:map_q12}
	\end{equation}
	Notice that $|\rho| \le \frac{\sqrt{3}}{2} \approx 0.866 < 1$ for all
	$\rho_{\mathrm{SABR}} \in [-1,1]$, and even at third order $O(x^3)$ the cubic
	discrepancy between~\eqref{eq:nssvi_slice} under~\eqref{eq:map_q12} and
	\eqref{eq:hagan_taylor} (bSSVI minus Hagan) is only
	$-\frac{1}{24}\rho_{\mathrm{SABR}}\bigl(\frac{\nu}{\alpha}x\bigr)^3$.
	\item \emph{Generalized $q$-Bachelier SSVI ($q \in [\tfrac{1}{2}, 1)$):}
	\begin{equation}
\begin{gathered}
		\rho = \frac{\sqrt{3}\,\rho_{\mathrm{SABR}}}{\sqrt{8q + 9(1 - 2q)\rho_{\mathrm{SABR}}^2}},\\
		\phi = \frac{\sqrt{8q + 9(1 - 2q)\rho_{\mathrm{SABR}}^2}}{2\sqrt{3}\,q}\,\left(\frac{\nu}{\alpha}\right).
\end{gathered}
		\label{eq:map_q}
	\end{equation}
	In particular, at $q = \tfrac{3}{4}$, $1 - (3-2q)\rho^2 = \frac{2 - 3\rho^2}{2}$
	shares the exact zero-curvature correlation $|\rho| = \sqrt{2/3}$ of Normal SABR.
	\item \emph{Log-Damped Normal-SABR Bachelier SSVI (\eqref{eq:log_nssvi} with $a = 1$):}
	\begin{equation}
		\rho = \frac{1}{2}\,\rho_{\mathrm{SABR}},
		\qquad
		\phi = \frac{\nu}{\alpha},
		\qquad
		b = \frac{1}{12} + \frac{3}{16}\,\rho_{\mathrm{SABR}}^2 > 0,
		\label{eq:map_log}
	\end{equation}
	which matches~\eqref{eq:hagan_taylor} to $O(x^3)$ at $x = 0$ while also
	sharing Normal SABR's exact $O(|x|/\ln|x|)$ asymptotic wing growth as $|x|\to\infty$.
\end{enumerate}
\end{proposition}

Away from the money, the map~\eqref{eq:map_q12} remains close to Hagan's
formula itself. For the seven regimes of Table~\ref{tab:multiregime_stress}
($\alpha = 100\text{ bps}$), the normal volatility of bSSVI under~\eqref{eq:map_q12}
differs from~\eqref{eq:hagan_normal} by less than $0.9\text{ bps}$ for
$|x| \le 100\text{ bps}$. Over $|x| \le 300\text{ bps}$, the maximum difference
is $2$ to $4\text{ bps}$ for moderate vol-of-vol, and up to $10\text{ bps}$ for
$\nu = 80\%$, where Hagan's nearly linear wings are steeper than the
square-root wings of bSSVI. The log-damped map~\eqref{eq:map_log} reduces these
wing differences (roughly halving their root-mean-square), except for strong
negative skew, where it increases them. These differences
should not be read as errors of the map: Hagan's formula is itself an
approximation, and at large $\nu^2 T$ it deviates more from the exact smile than
the maturity-corrected bSSVI map of the next subsection
(Table~\ref{tab:multiregime_stress}).

\subsection{The exact Normal SABR model on \texorpdfstring{$\mathbb{H}^2$}{H2} vs Bachelier SSVI}

Hagan's formula~\eqref{eq:hagan_normal} is itself a short-time approximation to
the Normal SABR SDE~\eqref{eq:normal_sabr_sde}. For $\beta = 0$ the call price
is, however, known exactly. In the coordinates
$X_t = \nu(F_t - F) - \rho_{\mathrm{SABR}}\sigma_t$,
$Y_t = \sqrt{1 - \rho_{\mathrm{SABR}}^2}\,\sigma_t$, the generator
of~\eqref{eq:normal_sabr_sde} becomes $\frac{\nu^2}{2}Y^2(\partial_{XX}^2 + \partial_{YY}^2)$,
that is, $\nu^2$ times half the Laplace--Beltrami operator of the Poincar\'e
half-plane $\mathbb{H}^2$, for any $\rho_{\mathrm{SABR}} \in (-1,1)$. The
transition density is therefore McKean's heat kernel \citep{mckean1970upper}
on $\mathbb{H}^2$, a function of the hyperbolic distance only
\citep{henrylabordere2008analysis}. Inserting it in the representation
$C = (F - K)^+ + \frac12\int_0^T\!\int_0^\infty \sigma^2 p(t, K, \sigma)\,d\sigma\,dt$
and reducing the resulting triple integral, \citet{korn2013exact} obtain an
exact two-dimensional formula (their eq.~(11)). Equivalent
representations, with a different order of integration, are given by
\citet{antonov2015sabr} and, via Gaussian quadratures, by \citet{choi2023gaussian}.

We use the formula of \citet{korn2013exact} in the following form. On the strike
line $F_T = K$, the hyperbolic distance $r(\sigma)$ from the initial point
$(F, \alpha)$ satisfies
\begin{equation}
\begin{gathered}
	\cosh r(\sigma) - \cosh r_{\min} = \frac{(\sigma/\alpha - R_K)^2}{2(1 - \rho_{\mathrm{SABR}}^2)\,\sigma/\alpha},\\
	R_K = \sqrt{1 + 2\rho_{\mathrm{SABR}}z_{\mathrm{S}} + z_{\mathrm{S}}^2},
	\qquad
	r_{\min} = |\chi(z_{\mathrm{S}})|,
\end{gathered}
	\label{eq:h2_distance}
\end{equation}
so that the closest point is $\sigma = \alpha R_K$ and the points within distance
$b \ge r_{\min}$ are
$\sigma(\vartheta) = \alpha\bigl(R_K + \delta(b) + \sqrt{\delta(b)(2R_K + \delta(b))}\cos\vartheta\bigr)$,
$\vartheta \in [0, \pi]$, with $\delta(b) = (1 - \rho_{\mathrm{SABR}}^2)(\cosh b - \cosh r_{\min})$.
Writing the time integral of \citet{korn2013exact} with the complementary error
function and their integral along the strike line in the variable $\vartheta$
gives, with $\tau := \nu^2 T$,
\begin{equation}
\begin{aligned}
	C_{\mathrm{exact}}^{\mathrm{SABR}}(T, x) &= (-x)^+
	+ \frac{\alpha}{4\pi\nu}\int_{r_{\min}}^\infty
	\Bigl[e^{-b/2}\operatorname{erfc}\!\left(\frac{b - \tau/2}{\sqrt{2\tau}}\right)\\
	&\qquad+ e^{b/2}\operatorname{erfc}\!\left(\frac{b + \tau/2}{\sqrt{2\tau}}\right)\Bigr] J(b, z_{\mathrm{S}})\,db,
\end{aligned}
	\label{eq:exact_sabr_call}
\end{equation}
where $J(b, z_{\mathrm{S}}) = \int_0^\pi \sqrt{\sigma(\vartheta)/\alpha}\,d\vartheta
= \int_0^\pi \sqrt{R_K + \delta(b) + \sqrt{\delta(b)(2R_K + \delta(b))}\cos\vartheta}\,d\vartheta$.
The integrand in $\vartheta$ is smooth, and the outer integrand decays like a
Gaussian in $b$ (with variance of order $\tau$), so~\eqref{eq:exact_sabr_call}
is evaluated accurately by adaptive quadrature. The exact implied normal
volatilities reported below are obtained by inverting the Bachelier formula
on these prices \citep{lefloch2014bpvol}.

The first-order term in $T$ of the exact implied normal volatility follows
from the heat-kernel expansion of \citet{paulot2015asymptotic} (his eq.~(24),
quoted in Bachelier volatility, with $\beta = 0$, minimal volatility
$\alpha R_K$ on the strike line and squared geodesic distance
$\chi(z_{\mathrm{S}})^2/\nu^2$). It explains why Hagan's
formula~\eqref{eq:hagan_normal} deviates from the exact Normal SABR smile as
$\tau = \nu^2 T$ grows:
\begin{align}
	\sigma_{\mathrm{N}}^{\mathrm{SABR}}(T, x)
	&= \alpha\,\frac{z_{\mathrm{S}}}{\chi(z_{\mathrm{S}})}\Bigl(1 + c_T(z_{\mathrm{S}})\,\nu^2 T + O(\nu^4 T^2)\Bigr), \nonumber\\
	c_T(z) &= -\frac{\ln\!\bigl(z / [\chi(z)(1 + 2\rho_{\mathrm{SABR}}z + z^2)^{1/4}]\bigr)}{\chi(z)^2}.
	\label{eq:real_sabr_ot}
\end{align}
Whereas Hagan (2002) froze $c_T(z)$ at its ATM value $c_T(0) = \frac{2 - 3\rho_{\mathrm{SABR}}^2}{24}$
across all strikes, in the exact Normal SABR model $c_T(z)$ is strike-dependent:
\begin{enumerate}
	\item \emph{In the wings ($|z_{\mathrm{S}}| \to \infty$):}
	$c_T(z_{\mathrm{S}}) \sim -\frac{1}{2\ln|z_{\mathrm{S}}|} < 0$, which
	\emph{dampens and flattens the wings} of the exact Normal SABR smile relative
	to Hagan's formula, pulling the exact Normal SABR smile closer to the
	$q = \tfrac{1}{2}$ Bachelier SSVI curve.
	\item \emph{Near ATM ($z_{\mathrm{S}} \to 0$):}
	Expanding~\eqref{eq:real_sabr_ot} around $z_{\mathrm{S}} = 0$ gives the
	maturity-corrected dimensionless ATM skew $S_1(\tau) := \partial_{z_{\mathrm{S}}}(\sigma_{\mathrm{N}}/\sigma_{\mathrm{N},\mathrm{ATM}})|_0$
	and curvature $S_2(\tau) := \partial_{z_{\mathrm{S}}}^2(\sigma_{\mathrm{N}}/\sigma_{\mathrm{N},\mathrm{ATM}})|_0$:
	\begin{equation}
		\begin{aligned}
		S_1(\tau) &= \frac{1}{2}\rho_{\mathrm{SABR}}\bigl(1 - 2k_1\tau\bigr) + O(\tau^2), &
		k_1 &:= \frac{1 - \rho_{\mathrm{SABR}}^2}{8},\\
		S_2(\tau) &= S_2(0) - 2k_2\tau + O(\tau^2), &
		k_2 &:= \frac{13}{360} - \frac{7}{48}\rho_{\mathrm{SABR}}^2 + \frac{7}{64}\rho_{\mathrm{SABR}}^4,
		\end{aligned}
		\label{eq:s1_s2_tau}
	\end{equation}
	with $S_2(0) = \frac{2 - 3\rho_{\mathrm{SABR}}^2}{6}$.
	For the map we do not use these first-order expansions directly. We use the
	damped forms $S_1(\tau) \approx \frac{1}{2}\rho_{\mathrm{SABR}}e^{-k_1\tau}$
	and $S_2(\tau) \approx S_2(0)\,e^{-k_2\tau/S_2(0)}$ when $S_2(0) > 0$
	($S_2(\tau) \approx S_2(0) - k_2\tau$ otherwise), which keep the sign of
	$S_1$ and $S_2$ for large $\tau$ but decay at \emph{half} the exact initial
	rates of~\eqref{eq:s1_s2_tau}. In the seven regimes of
	Table~\ref{tab:multiregime_stress}, the exact initial rates give a direct-map
	RMSE that is never smaller (e.g.\ $3.50$ vs $2.48\text{ bps}$ in Regime~F),
	so the halved rates are an empirical choice that compensates for the
	higher-order terms in~$\tau$. Substituting these $S_1(\tau), S_2(\tau)$ for
	$S_1(0), S_2(0)$ gives the maturity-corrected exact Normal
	SABR $\to$ $q\text{-bSSVI}$ map:
	\begin{equation}
\begin{gathered}
		\phi_q(T) = \sqrt{\frac{2S_2(\tau)}{q} + \frac{3 - 2q}{q^2}S_1(\tau)^2}\,\left(\frac{\nu}{\alpha}\right),\\
		\rho_q(T) = \frac{S_1(\tau)(\nu/\alpha)}{q\,\phi_q(T)}.
\end{gathered}
		\label{eq:real_sabr_map}
	\end{equation}
\end{enumerate}

Table~\ref{tab:sabr_comparison} compares the exact Normal SABR smile
\eqref{eq:exact_sabr_call} against Hagan (2002) and the analytical maps
\eqref{eq:real_sabr_map} and~\eqref{eq:map_log} (with zero numerical optimization)
for $\alpha = 100\text{ bps}$, $\nu = 40\%$ and $\rho_{\mathrm{SABR}} = -30\%$ at
$T = 1\text{Y}$ ($\tau = 0.16$) and $T = 5\text{Y}$ ($\tau = 0.80$). The
closed-form $q = \tfrac{1}{2}$ Bachelier SSVI map~\eqref{eq:real_sabr_map}
approximates the exact Normal SABR PDE smile within $0.09\text{ bps}$ across
$[-100, +150]\text{ bps}$ at $1\text{Y}$ and within $0.51\text{ bps}$ across
$[-200, +200]\text{ bps}$ at $5\text{Y}$. At $5\text{Y}$ this is $3$ to $5$
times more accurate than Hagan's (2002) formula; at $1\text{Y}$ the two are
comparable, and over the wider range $[-300,+300]\text{ bps}$ Hagan's formula is
the more accurate of the two direct formulas at short maturities
(Table~\ref{tab:multiregime_stress}). In all cases the map guarantees the
absence of butterfly arbitrage ($\theta\phi^2(1+|\rho|) = 1.37 \le 8$ at $5\text{Y}$). When $(\rho,\phi)$
are fitted by least squares, the $q = \tfrac{1}{2}$ Bachelier SSVI matches the
exact Normal SABR smile with an RMSE of $0.055\text{ bps}$ at $5\text{Y}$
($0.037\text{ bps}$ for $q\text{-bSSVI}$ with $q = 0.552$).

\begin{table}[htbp]
\centering
\caption{Exact Normal SABR smile~\eqref{eq:exact_sabr_call} vs Hagan (2002)
and the closed-form analytical Bachelier SSVI maps~\eqref{eq:real_sabr_map} and
\eqref{eq:map_log} ($\alpha = 100\text{ bps}$, $\nu = 40\%$, $\rho_{\mathrm{SABR}} = -30\%$,
volatilities in bps).}
\label{tab:sabr_comparison}
\footnotesize
\setlength{\tabcolsep}{4.8pt}
\begin{adjustbox}{max width=\textwidth}
\begin{tabular}{@{}rrrrrrrrr@{}}
\toprule
& \multicolumn{4}{c}{\textbf{$T = 1\text{Y}$ ($\nu^2 T = 0.16$)}} & \multicolumn{4}{c}{\textbf{$T = 5\text{Y}$ ($\nu^2 T = 0.80$)}} \\
\cmidrule(lr){2-5}\cmidrule(lr){6-9}
$K-F$ (bps) & Exact SABR & Hagan & bSSVI ($\tfrac{1}{2}$) & Log-bSSVI & Exact SABR & Hagan & bSSVI ($\tfrac{1}{2}$) & Log-bSSVI \\
\midrule
$-200$ & $119.14$ & $119.69$ & $118.73$ & $120.03$ & $122.42$ & $125.15$ & $122.89$ & $125.27$ \\
$-150$ & $113.83$ & $114.23$ & $113.71$ & $114.36$ & $117.39$ & $119.44$ & $117.90$ & $119.35$ \\
$-100$ & $108.91$ & $109.17$ & $108.94$ & $109.20$ & $112.77$ & $114.15$ & $113.18$ & $113.96$ \\
$-50$  & $104.60$ & $104.72$ & $104.64$ & $104.72$ & $108.75$ & $109.50$ & $108.97$ & $109.29$ \\
$0$    & $101.14$ & $101.15$ & $101.14$ & $101.14$ & $105.56$ & $105.77$ & $105.56$ & $105.56$ \\
$+50$  & $98.82$ & $98.74$ & $98.79$ & $98.73$ & $103.44$ & $103.25$ & $103.28$ & $103.04$ \\
$+100$ & $97.82$ & $97.70$ & $97.78$ & $97.66$ & $102.56$ & $102.15$ & $102.32$ & $101.92$ \\
$+150$ & $98.17$ & $98.04$ & $98.09$ & $97.94$ & $102.94$ & $102.51$ & $102.64$ & $102.21$ \\
$+200$ & $99.73$ & $99.63$ & $99.46$ & $99.41$ & $104.44$ & $104.18$ & $104.02$ & $103.75$ \\
\bottomrule
\end{tabular}
\end{adjustbox}
\end{table}

\subsection{Multi-regime stress tests: high \texorpdfstring{$\nu$}{nu}, super-critical skew \texorpdfstring{$|\rho_{\mathrm{SABR}}| > \sqrt{2/3}$}{|rho\_SABR| > sqrt(2/3)}, and large \texorpdfstring{$\tau = \nu^2 T$}{tau = nu\^2 T}}
\label{sec:stress_tests}

To test the robustness of the Bachelier SSVI family beyond moderate parameters,
we benchmark Hagan (2002), $q = \tfrac{1}{2}$ Bachelier SSVI (\text{bSSVI}),
generalized $q\text{-bSSVI}$~\eqref{eq:q_nssvi}, and Log-Damped Bachelier SSVI
(\text{Log-bSSVI},~\eqref{eq:log_nssvi}) against the exact 1D McKean integral
\eqref{eq:exact_sabr_call} across six stressed regimes on the wide strike grid
$K - F \in [-300, +300]\text{ bps}$ ($\alpha = 100\text{ bps}$):
\begin{itemize}[nosep]
	\item \emph{Regime A (Short maturity, high vol-of-vol):} $T = 0.5\text{Y}$, $\nu = 80\%$, $\rho_{\mathrm{SABR}} = -30\%$ ($\tau = \nu^2 T = 0.32$);
	\item \emph{Regime B (Medium maturity, high vol-of-vol):} $T = 2.0\text{Y}$, $\nu = 80\%$, $\rho_{\mathrm{SABR}} = -30\%$ ($\tau = 1.28$);
	\item \emph{Regime C (Strong negative skew):} $T = 2.0\text{Y}$, $\nu = 50\%$, $\rho_{\mathrm{SABR}} = -75\%$ ($\tau = 0.50$);
	\item \emph{Regime D (Super-critical negative skew, $|\rho_{\mathrm{SABR}}| > \sqrt{2/3}$):} $T = 1.0\text{Y}$, $\nu = 50\%$, $\rho_{\mathrm{SABR}} = -85\%$ ($\tau = 0.25$);
	\item \emph{Regime E (Long maturity):} $T = 10.0\text{Y}$, $\nu = 45\%$, $\rho_{\mathrm{SABR}} = -35\%$ ($\tau = 2.025$);
	\item \emph{Regime F (Extreme $\tau = \nu^2 T$):} $T = 5.0\text{Y}$, $\nu = 80\%$, $\rho_{\mathrm{SABR}} = -40\%$ ($\tau = 3.20$).
\end{itemize}

\begin{figure}[htbp]
\centering
\adjustbox{max width=\textwidth}{\pgfplotslegendfromname{sabr_smiles_legend}}\par\vspace{0.5em}
\begin{adjustbox}{max width=\textwidth}
\begin{tikzpicture}
\begin{groupplot}[
    group style={group size=2 by 2, horizontal sep=2.0cm, vertical sep=2.3cm},
    scale only axis,
    width=0.38\textwidth,
    height=4.2cm,
    grid=major,
    grid style={dashed,gray!30},
    tick label style={font=\footnotesize},
    label style={font=\small},
    title style={font=\footnotesize\bfseries, align=center},
    xlabel={$x = K - F$ (bps)},
    ylabel={$\sigma_{\mathrm{N}}(T,x)$ (bps)},
    xmin=-300, xmax=300,
    xtick={-300,-150,0,150,300}
]
\nextgroupplot[
    title={(a) Baseline Regime\\($T=1\text{Y}, \nu=40\%, \rho_{\mathrm{SABR}}=-30\%, \tau=0.16$)},
    ymin=95, ymax=135,
    legend columns=4,
    legend style={
        font=\footnotesize,
        draw=gray!50,
        fill=white,
        /tikz/every even column/.append style={column sep=0.7em}
    },
    legend to name=sabr_smiles_legend
]
\addplot[only marks, mark=*, mark size=1.7pt, black] coordinates {
    (-300,130.43) (-250,124.71) (-200,119.14) (-150,113.83) (-100,108.91)
    (-50,104.60) (0,101.14) (50,98.82) (100,97.82) (150,98.17)
    (200,99.73) (250,102.25) (300,105.48)
};
\addlegendentry{Exact Normal SABR}
\addplot[line width=1.1pt, red!80!black, dashed] coordinates {
    (-300,131.26) (-250,125.40) (-200,119.69) (-150,114.23) (-100,109.17)
    (-50,104.72) (0,101.15) (50,98.74) (100,97.70) (150,98.04)
    (200,99.63) (250,102.21) (300,105.52)
};
\addlegendentry{Direct Hagan (2002)}
\addplot[line width=1.1pt, orange!85!black, dotted] coordinates {
    (-300,128.93) (-250,123.83) (-200,118.73) (-150,113.71) (-100,108.94)
    (-50,104.64) (0,101.14) (50,98.79) (100,97.78) (150,98.09)
    (200,99.46) (250,101.60) (300,104.22)
};
\addlegendentry{Analyt.\ $\text{bSSVI}(q=\tfrac{1}{2})$}
\addplot[line width=1.1pt, blue!80!black] coordinates {
    (-300,129.99) (-250,124.70) (-200,119.41) (-150,114.19) (-100,109.22)
    (-50,104.75) (0,101.14) (50,98.78) (100,97.88) (150,98.38)
    (200,99.98) (250,102.35) (300,105.20)
};
\addlegendentry{Calib.\ $\text{bSSVI}(q=\tfrac{1}{2})$}

\nextgroupplot[
    title={(b) High Vol-of-Vol Regime\\($T=2\text{Y}, \nu=80\%, \rho_{\mathrm{SABR}}=-30\%, \tau=1.28$)},
    ymin=100, ymax=185
]
\addplot[only marks, mark=*, mark size=1.7pt, black] coordinates {
    (-300,168.14) (-250,157.16) (-200,146.16) (-150,135.29) (-100,124.88)
    (-50,115.60) (0,108.72) (50,105.91) (100,107.79) (150,113.18)
    (200,120.54) (250,128.91) (300,137.75)
};
\addplot[line width=1.1pt, red!80!black, dashed] coordinates {
    (-300,180.31) (-250,167.50) (-200,154.60) (-150,141.74) (-100,129.25)
    (-50,117.89) (0,109.23) (50,105.49) (100,107.58) (150,113.94)
    (200,122.58) (250,132.30) (300,142.49)
};
\addplot[line width=1.1pt, orange!85!black, dotted] coordinates {
    (-300,165.27) (-250,155.89) (-200,146.12) (-150,136.02) (-100,125.83)
    (-50,116.20) (0,108.72) (50,105.58) (100,107.30) (150,112.09)
    (200,118.24) (250,124.86) (300,131.55)
};
\addplot[line width=1.1pt, blue!80!black] coordinates {
    (-300,166.69) (-250,157.04) (-200,146.98) (-150,136.56) (-100,126.03)
    (-50,116.15) (0,108.72) (50,106.23) (100,108.93) (150,114.63)
    (200,121.52) (250,128.75) (300,135.97)
};

\nextgroupplot[
    title={(c) Super-Critical Skew ($|\rho_{\mathrm{SABR}}| > \sqrt{2/3}$)\\($T=1\text{Y}, \nu=50\%, \rho_{\mathrm{SABR}}=-85\%, \tau=0.25$)},
    ymin=60, ymax=165
]
\addplot[only marks, mark=*, mark size=1.7pt, black] coordinates {
    (-300,157.79) (-250,148.77) (-200,139.53) (-150,130.02) (-100,120.24)
    (-50,110.18) (0,99.85) (50,89.41) (100,79.35) (150,70.90)
    (200,65.93) (250,64.88) (300,66.43)
};
\addplot[line width=1.1pt, red!80!black, dashed] coordinates {
    (-300,158.50) (-250,149.39) (-200,140.04) (-150,130.43) (-100,120.53)
    (-50,110.32) (0,99.83) (50,89.18) (100,78.87) (150,70.14)
    (200,64.94) (250,63.77) (300,65.28)
};
\addplot[line width=1.1pt, orange!85!black, dotted] coordinates {
    (-300,154.90) (-250,146.87) (-200,138.43) (-150,129.54) (-100,120.14)
    (-50,110.22) (0,99.85) (50,89.38) (100,79.78) (150,72.69)
    (200,68.98) (250,67.90) (300,68.36)
};
\addplot[line width=1.1pt, blue!80!black] coordinates {
    (-300,156.70) (-250,148.47) (-200,139.81) (-150,130.67) (-100,120.97)
    (-50,110.69) (0,99.85) (50,88.77) (100,78.44) (150,70.70)
    (200,66.65) (250,65.45) (300,65.85)
};

\nextgroupplot[
    title={(d) Extreme $\tau = \nu^2 T$ Regime\\($T=5\text{Y}, \nu=80\%, \rho_{\mathrm{SABR}}=-40\%, \tau=3.20$)},
    ymin=108, ymax=210
]
\addplot[only marks, mark=*, mark size=1.7pt, black] coordinates {
    (-300,176.04) (-250,165.60) (-200,155.15) (-150,144.81) (-100,134.83)
    (-50,125.74) (0,118.53) (50,114.70) (100,115.20) (150,119.28)
    (200,125.53) (250,132.93) (300,140.92)
};
\addplot[line width=1.1pt, red!80!black, dashed] coordinates {
    (-300,204.41) (-250,189.88) (-200,175.15) (-150,160.33) (-100,145.68)
    (-50,131.83) (0,120.27) (50,113.55) (100,113.55) (150,119.05)
    (200,127.62) (250,137.65) (300,148.33)
};
\addplot[line width=1.1pt, orange!85!black, dotted] coordinates {
    (-300,178.45) (-250,168.60) (-200,158.36) (-150,147.79) (-100,137.10)
    (-50,126.90) (0,118.53) (50,114.01) (100,114.23) (150,117.91)
    (200,123.34) (250,129.51) (300,135.92)
};
\addplot[line width=1.1pt, blue!80!black] coordinates {
    (-300,175.23) (-250,165.67) (-200,155.76) (-150,145.59) (-100,135.43)
    (-50,125.94) (0,118.53) (50,115.10) (100,116.22) (150,120.48)
    (200,126.31) (250,132.78) (300,139.43)
};
\end{groupplot}
\end{tikzpicture}
\end{adjustbox}
\caption{Implied normal volatility smiles $\sigma_{\mathrm{N}}(T,x)$ (bps): Exact
Normal SABR~\eqref{eq:exact_sabr_call} (black dots) vs Direct (uncalibrated)
Hagan (2002) (red dashed), Analytical $\text{bSSVI}(q=\tfrac{1}{2})$~\eqref{eq:real_sabr_map}
(orange dotted), and Calibrated $\text{bSSVI}(q=\tfrac{1}{2})$ (blue solid). Because
all calibrated models (Calibrated Hagan, Calibrated $\text{bSSVI}$, $q\text{-bSSVI}$,
and \text{Log-bSSVI}) lie within $\sim 1\text{ bp}$ of the black dots at this
vertical scale, they are not shown; their errors are given in
Table~\ref{tab:multiregime_stress}.}
\label{fig:sabr_smiles}
\alttext{Four panels of normal volatility smiles against strike offset from minus to plus 300 basis points. The analytical and calibrated Bachelier SSVI curves follow the exact SABR points closely, while the uncalibrated Hagan curve rises above them in the left wing in the high vol-of-vol and long-maturity panels.}
\end{figure}
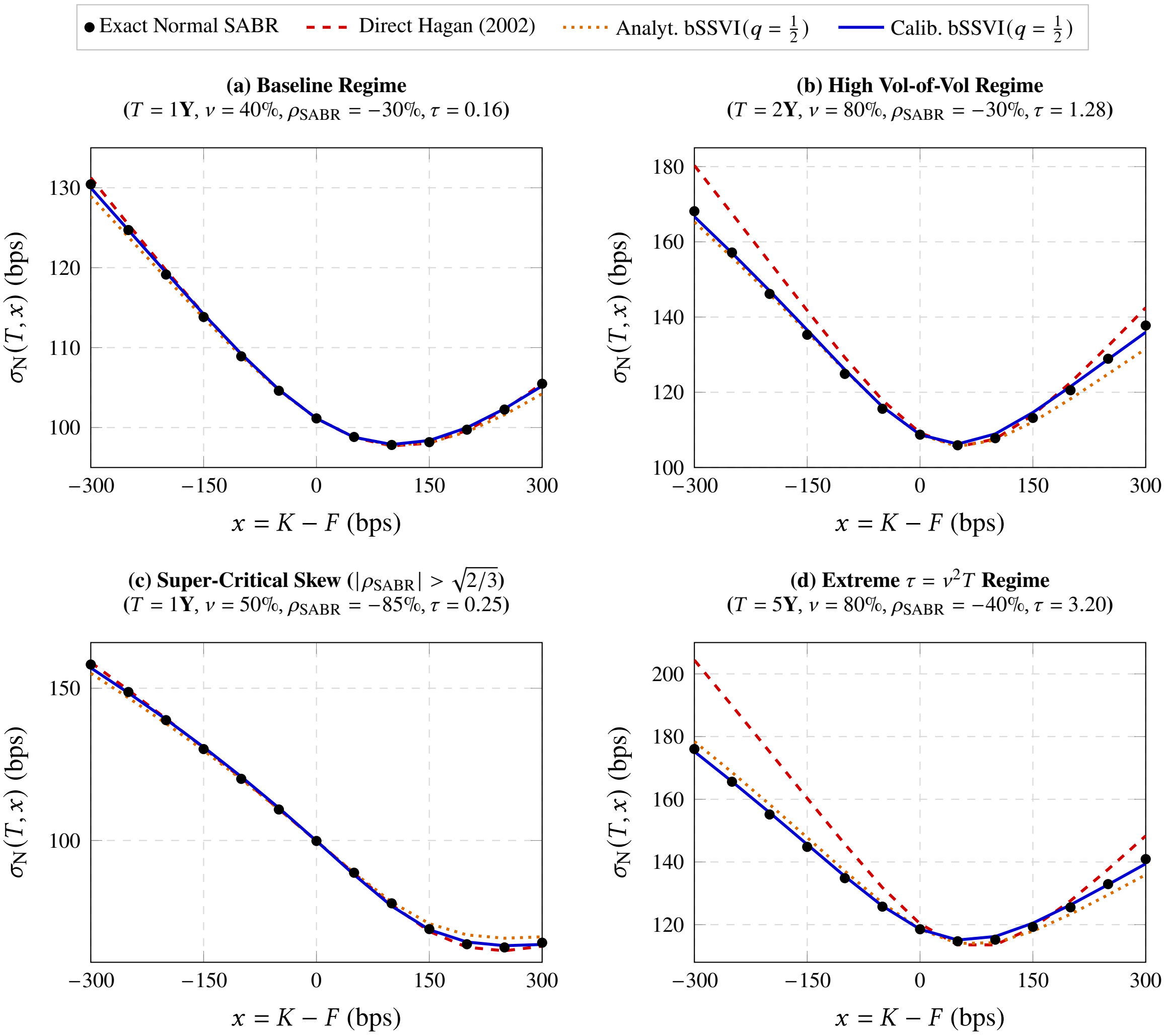

Table~\ref{tab:multiregime_stress} reports the root-mean-square error (RMSE) and
maximum absolute error (MaxErr, in bps of normal volatility across
$[-300, +300]\text{ bps}$) for both direct/uncalibrated evaluations at the
true SDE parameters $(\alpha,\nu,\rho_{\mathrm{SABR}})$ and fair
least-squares calibrated parameterizations (where each model's shape parameters
are fitted to the exact Normal SABR smile with ATM volatility pinned to
$\sigma_{\mathrm{N},\mathrm{ATM}}^{\mathrm{SABR}}(T)$: $(\rho_{\mathrm{H}}, \phi_{\mathrm{H}} = \nu_{\mathrm{H}}/\alpha_{\mathrm{H}})$
for Calibrated Hagan 2002, $(\rho,\phi)$ for Calibrated $\text{bSSVI}(q=\tfrac{1}{2})$,
$(\rho,\phi,q)$ for Calibrated $q\text{-bSSVI}$, and $(\rho,\phi,b)$ for
Calibrated \text{Log-bSSVI}). Figure~\ref{fig:sabr_smiles} compares the smiles
of the direct/analytical and calibrated models across four regimes.

\begin{table}[htbp]
\centering
\caption{Multi-regime stress-test errors (RMSE / MaxErr in bps across
$K - F \in [-300, +300]\text{ bps}$) relative to the exact Normal SABR PDE
solution~\eqref{eq:exact_sabr_call} ($\alpha = 100\text{ bps}$), comparing
uncalibrated/analytical formulas against least-squares calibrated parameterizations
(including 2-parameter Calibrated Hagan 2002 with effective parameters
$\rho_{\mathrm{H}}^*, \phi_{\mathrm{H}}^* = \nu_{\mathrm{H}}^*/\alpha_{\mathrm{H}}^*$).}
\label{tab:multiregime_stress}
\scriptsize
\setlength{\tabcolsep}{3.0pt}
\begin{adjustbox}{max width=\textwidth}
\begin{tabular}{@{}llcccccc@{}}
\toprule
& & \multicolumn{2}{c}{\textbf{Direct / Analytical}} & \multicolumn{4}{c}{\textbf{Calibrated to Exact SABR (ATM pinned)}} \\
\cmidrule(lr){3-4}\cmidrule(lr){5-8}
Regime & $(\nu, \rho_{\mathrm{SABR}}, T, \tau)$ & \textbf{Hagan} & \textbf{$\text{bSSVI}(\tfrac{1}{2})$} & \textbf{Hagan (2p)} & \textbf{$\text{bSSVI}(\tfrac{1}{2})$} & \textbf{$q\text{-bSSVI}$ ($q^*$)} & \textbf{Log-bSSVI} \\
\midrule
\textbf{Baseline} & $(40\%, -30\%, 1\text{Y}, 0.16)$ & $0.36 / 0.83$ & $0.57 / 1.50$ & $0.01 / 0.01$ & $0.22 / 0.51$ & $0.14 / 0.39$ $(0.59)$ & $0.09 / 0.26$ \\
\textbf{Regime A} & $(80\%, -30\%, 0.5\text{Y}, 0.32)$ & $1.42 / 3.14$ & $3.38 / 7.90$ & $0.03 / 0.06$ & $1.19 / 2.42$ & $0.60 / 1.43$ $(0.65)$ & $0.61 / 1.62$ \\
\textbf{Regime B} & $(80\%, -30\%, 2\text{Y}, 1.28)$ & $5.55 / 12.16$ & $2.18 / 6.20$ & $0.13 / 0.28$ & $0.96 / 2.02$ & $0.51 / 1.25$ $(0.63)$ & $0.63 / 1.64$ \\
\textbf{Regime C} & $(50\%, -75\%, 2\text{Y}, 0.50)$ & $1.46 / 2.09$ & $0.69 / 2.09$ & $0.06 / 0.13$ & $0.46 / 1.00$ & $0.42 / 1.03$ $(0.53)$ & $0.55 / 1.21$ \\
\textbf{Regime D} & $(50\%, -85\%, 1\text{Y}, 0.25)$ & $0.65 / 1.14$ & $1.69 / 3.20$ & $0.04 / 0.08$ & $0.59 / 1.23$ & $0.49 / 1.22$ $(0.53)$ & $0.94 / 2.09$ \\
\textbf{Regime E} & $(45\%, -35\%, 10\text{Y}, 2.03)$ & $4.96 / 11.29$ & $1.13 / 1.79$ & $0.10 / 0.22$ & $0.18 / 0.42$ & $0.16 / 0.45$ $(0.54)$ & $0.14 / 0.41$ \\
\textbf{Regime F} & $(80\%, -40\%, 5\text{Y}, 3.20)$ & $12.80 / 28.37$ & $2.48 / 5.00$ & $0.32 / 0.69$ & $0.71 / 1.69$ & $0.57 / 1.40$ $(0.57)$ & $0.67 / 1.76$ \\
\bottomrule
\end{tabular}
\end{adjustbox}
\end{table}

When every model is recalibrated slice by slice, Hagan's two-parameter formula
fits the exact Normal SABR smile best (RMSE $0.01$--$0.32\text{ bps}$, against
$0.18$--$1.19\text{ bps}$ for $\text{bSSVI}(\tfrac{1}{2})$), which is expected
since its kernel $z/\chi(z)$ is the leading-order term of the exact solution.
The case for Bachelier SSVI therefore does not rest on slice accuracy alone, but
on accuracy combined with guaranteed absence of butterfly and calendar-spread
arbitrage across the whole surface. Four further observations emerge from this
comparison.

\emph{Hagan's formula at large $\nu^2 T$.} Hagan's kernel $z/\chi(z)$ is the
leading geodesic term of the exact solution on $\mathbb{H}^2$, but its
uncalibrated form degrades as $\tau = \nu^2 T$ grows (RMSE of $5.55$ and
$12.80\text{ bps}$ in Regimes~B and~F), because the finite-maturity heat-kernel
correction~\eqref{eq:s1_s2_tau} lowers the effective vol-of-vol and correlation.
Calibrated Hagan absorbs this effect only through slice-dependent parameters
(the effective $\nu/\alpha$ falls by about a fifth between $T \to 0$ and
$5\text{Y}$ in Regime~F), which gives up time-homogeneous SABR parameters and
offers no surface-wide calendar-spread condition.

\emph{Steeper wings.} For very large vol-of-vol at short and medium maturities
(Regimes~A and~B), the exact smile keeps wings steeper than $|x|^{1/2}$ over the
strike range considered. Letting $q$ be free ($q^* \approx 0.63$--$0.65$), or
using the log-damped form, halves the calibration error of
$\text{bSSVI}(\tfrac{1}{2})$ (Table~\ref{tab:multiregime_stress}) while
keeping closed-form no-arbitrage conditions (Theorem~\ref{thm:q_nssvi}).

\emph{Strong negative skew.} When $|\rho_{\mathrm{SABR}}| > \sqrt{2/3}$, the
ATM curvature of the Normal SABR smile, proportional to $2 - 3\rho_{\mathrm{SABR}}^2$,
is negative (Figure~\ref{fig:sabr_smiles}c). Under~\eqref{eq:map_q12} this
corresponds to $|\rho| > 1/\sqrt{2}$, for which bSSVI also has a locally
concave normal volatility, $s''(0) = \frac{1}{4}\sqrt{\theta}\,\phi^2(1 - 2\rho^2) < 0$,
while the total variance stays convex at the money,
$v''(0) = \frac{1}{2}\theta\phi^2(1 - \rho^2) > 0$,
and $g(0) = 1 + \frac{1}{4}\theta\phi^2(1 - 2\rho^2) > 0$
inside the butterfly bound. Hagan's ATM factor
$1 + \frac{2 - 3\rho_{\mathrm{SABR}}^2}{24}\nu^2 T$, on the other hand, then
decreases with $T$, and $\partial_T\bigl[(\sigma_{\mathrm{N}}^{\mathrm{Hagan}})^2T\bigr] < 0$
at all strikes, a calendar-spread arbitrage, as soon as
$\nu^2 T > 8/(3\rho_{\mathrm{SABR}}^2 - 2)$.

\begin{figure}[htbp]
\centering
\begin{adjustbox}{max width=\textwidth}
\begin{tikzpicture}
\begin{groupplot}[
    group style={group size=2 by 2, horizontal sep=1.7cm, vertical sep=3.6cm},
    scale only axis,
    width=0.36\textwidth,
    height=3.9cm,
    grid=major,
    grid style={dashed,gray!30},
    tick label style={font=\footnotesize},
    label style={font=\small},
    title style={font=\footnotesize\bfseries, align=center},
    legend style={
        at={(0.5,-0.28)},
        anchor=north,
        font=\scriptsize,
        draw=gray!50,
        fill=white
    }
]
\nextgroupplot[
    title={(a) Normal SABR Density in Regime F\\($T=5\text{Y}, \nu=80\%, \rho_{\mathrm{SABR}}=-40\%, \tau=3.20$)},
    xlabel={$x = K - F$ (bps)},
    ylabel={$p_X(x)$ (per $100\text{ bps}$)},
    xmin=-300, xmax=300,
    xtick={-300,-150,0,150,300},
    ymin=0, ymax=0.45,
    legend columns=2
]
\addplot[only marks, mark=*, mark size=1.7pt, black] coordinates {
    (-300,0.0295) (-250,0.0397) (-200,0.0551) (-150,0.0798) (-100,0.1204)
    (-50,0.1860) (0,0.2724) (50,0.3148) (100,0.2517) (150,0.1601)
    (200,0.0975) (250,0.0614) (300,0.0406)
};
\addlegendentry{Exact Normal SABR}
\addplot[line width=1.1pt, red!80!black, dashed] coordinates {
    (-300,0.0166) (-250,0.0237) (-200,0.0358) (-150,0.0578) (-100,0.1005)
    (-50,0.1846) (0,0.3223) (50,0.4107) (100,0.3140) (150,0.1751)
    (200,0.0928) (250,0.0519) (300,0.0313)
};
\addlegendentry{Hagan (2002)}
\addplot[line width=1.1pt, blue!80!black] coordinates {
    (-300,0.0253) (-250,0.0327) (-200,0.0451) (-150,0.0677) (-100,0.1111)
    (-50,0.1917) (0,0.2970) (50,0.3212) (100,0.2324) (150,0.1417)
    (200,0.0872) (250,0.0574) (300,0.0403)
};
\addlegendentry{$\text{bSSVI}(q=\tfrac{1}{2})$}
\addplot[line width=1.1pt, teal!80!black, dashdotted] coordinates {
    (-300,0.0257) (-250,0.0349) (-200,0.0503) (-150,0.0770) (-100,0.1242)
    (-50,0.2011) (0,0.2868) (50,0.3038) (100,0.2322) (150,0.1492)
    (200,0.0933) (250,0.0605) (300,0.0413)
};
\addlegendentry{$q\text{-bSSVI}$ ($q=0.57$)}

\nextgroupplot[
    title={(b) Hagan (2014) Benchmark Density\\($\beta=0.25, \rho_{\mathrm{SABR}}=-10\%, \nu=100\%, T=1\text{Y}$)},
    xlabel={Strike $K$ (bps)},
    ylabel={Density $p(K)$ (per $100\text{ bps}$)},
    xmin=0, xmax=200,
    xtick={0,50,100,150,200},
    ymin=-0.45, ymax=1.65,
    legend columns=1
]
\addplot[line width=0.8pt, gray!70, dotted, forget plot] coordinates {(0,0) (200,0)};
\addplot[line width=1.1pt, blue!80!black] coordinates {
    (2,0.0580) (3,0.0597) (5,0.0632) (10,0.0732) (15,0.0850) (20,0.0991)
    (35,0.1609) (50,0.2754) (65,0.5045) (80,0.9576) (95,1.4802) (100,1.5117)
    (110,1.2660) (125,0.7114) (140,0.3836) (160,0.1872) (180,0.1012) (200,0.0582)
};
\addlegendentry{$\text{bSSVI}(q=\tfrac{1}{2})$ ($p(K) > 0$ globally)}
\addplot[line width=1.1pt, red!80!black, dashed] coordinates {
    (2,-0.3315) (3,-0.2742) (5,-0.1738) (10,-0.0511) (15,0.0061) (20,0.0433)
    (35,0.1343) (50,0.2627) (65,0.4996) (80,0.9206) (95,1.3854) (100,1.4449)
    (110,1.3146) (125,0.8029) (140,0.4154) (160,0.1771) (180,0.0846) (200,0.0449)
};
\addlegendentry{Hagan (2002) ($p(K) < 0$ for $K < 14\text{ bps}$)}

\nextgroupplot[
    title={(c) Low-Rate $10\text{Y}$ Swaption Density\\($F=100\text{ bps}, \beta=0.50, \rho_{\mathrm{SABR}}=-30\%, \nu=50\%$)},
    xlabel={Strike $K$ (bps)},
    ylabel={Density $p(K)$ (per $100\text{ bps}$)},
    xmin=10, xmax=250,
    xtick={10,50,100,150,200,250},
    ymin=-1.6, ymax=0.6,
    legend columns=1
]
\addplot[line width=0.8pt, gray!70, dotted, forget plot] coordinates {(10,0) (250,0)};
\addplot[line width=1.1pt, blue!80!black] coordinates {
    (10,0.3063) (15,0.3275) (20,0.3490) (30,0.3915) (40,0.4299) (50,0.4595)
    (60,0.4759) (75,0.4703) (90,0.4320) (100,0.3947) (115,0.3329) (130,0.2740)
    (150,0.2091) (175,0.1512) (200,0.1127) (225,0.0869) (250,0.0690)
};
\addlegendentry{$\text{bSSVI}(q=\tfrac{1}{2})$ ($p(K) > 0$ globally)}
\addplot[line width=1.1pt, red!80!black, dashed] coordinates {
    (10,-1.4506) (15,-0.9564) (20,-0.6688) (30,-0.3402) (40,-0.1501) (50,-0.0195)
    (60,0.0802) (75,0.1953) (90,0.2781) (100,0.3148) (115,0.3405) (130,0.3330)
    (150,0.2878) (175,0.2131) (200,0.1488) (225,0.1028) (250,0.0719)
};
\addlegendentry{Hagan (2002) ($p(K) < 0$ for $K < 52\text{ bps}$)}

\nextgroupplot[
    title={(d) Butterfly Function of Hagan's Normal Kernel\\($\rho_{\mathrm{H}}=0$, $z = \phi_{\mathrm{H}} x$, right wing)},
    xmode=log,
    xlabel={$z = \phi_{\mathrm{H}}\,x$},
    ylabel={$g$},
    xmin=2, xmax=1000,
    ymin=-0.08, ymax=0.12,
    ytick={-0.05,0,0.05,0.1},
    scaled y ticks=false,
    yticklabel style={/pgf/number format/fixed},
    legend columns=2
]
\addplot[line width=0.8pt, gray!70, forget plot] coordinates {(2,0) (1000,0)};
\addplot[line width=1.1pt, blue!80!black, solid] coordinates {
    (2.154,0.3978) (2.61,0.2816) (3.162,0.1987) (3.831,0.1408) (4.642,0.1010) (5.623,0.0738)
    (6.813,0.0551) (8.254,0.0423) (10,0.0335) (12.12,0.0273) (14.68,0.0229) (17.78,0.0197)
    (21.54,0.0175) (26.1,0.0157) (31.62,0.0144) (38.31,0.0134) (46.42,0.0126) (56.23,0.0120)
    (68.13,0.0114) (82.54,0.0109) (100,0.0105) (121.2,0.0101) (146.8,0.0098) (177.8,0.0095)
    (215.4,0.0092) (261,0.0089) (316.2,0.0086) (383.1,0.0084) (464.2,0.0081) (562.3,0.0079)
    (681.3,0.0077) (825.4,0.0074) (1000,0.0072)
};
\addlegendentry{$\theta\phi_{\mathrm{H}}^2 = 6$}
\addplot[line width=1.1pt, black, densely dotted] coordinates {
    (2.154,0.4101) (2.61,0.2735) (3.162,0.1785) (3.831,0.1142) (4.642,0.0717) (5.623,0.0441)
    (6.813,0.0264) (8.254,0.0152) (10,0.0084) (12.12,0.0042) (14.68,0.0019) (17.78,0.0006)
    (21.54,0.0001) (26.1,0.0000) (31.62,0.0002) (38.31,0.0005) (46.42,0.0008) (56.23,0.0012)
    (68.13,0.0016) (82.54,0.0019) (100,0.0023) (121.2,0.0026) (146.8,0.0028) (177.8,0.0031)
    (215.4,0.0033) (261,0.0034) (316.2,0.0036) (383.1,0.0037) (464.2,0.0038) (562.3,0.0038)
    (681.3,0.0039) (825.4,0.0039) (1000,0.0039)
};
\addlegendentry{$\theta\phi_{\mathrm{H}}^2 = 7.96$ (threshold)}
\addplot[line width=1.1pt, orange!85!black, dashdotted] coordinates {
    (2.154,0.4227) (2.61,0.2651) (3.162,0.1575) (3.831,0.0867) (4.642,0.0414) (5.623,0.0134)
    (6.813,-0.0034) (8.254,-0.0128) (10,-0.0177) (12.12,-0.0196) (14.68,-0.0199) (17.78,-0.0192)
    (21.54,-0.0179) (26.1,-0.0163) (31.62,-0.0146) (38.31,-0.0130) (46.42,-0.0114) (56.23,-0.0099)
    (68.13,-0.0086) (82.54,-0.0074) (100,-0.0062) (121.2,-0.0052) (146.8,-0.0044) (177.8,-0.0036)
    (215.4,-0.0029) (261,-0.0022) (316.2,-0.0017) (383.1,-0.0012) (464.2,-0.0008) (562.3,-0.0004)
    (681.3,-0.0000) (825.4,0.0003) (1000,0.0005)
};
\addlegendentry{$\theta\phi_{\mathrm{H}}^2 = 10$}
\addplot[line width=1.1pt, red!80!black, dashed] coordinates {
    (2.154,0.4476) (2.61,0.2486) (3.162,0.1164) (3.831,0.0325) (4.642,-0.0183) (5.623,-0.0471)
    (6.813,-0.0619) (8.254,-0.0679) (10,-0.0688) (12.12,-0.0666) (14.68,-0.0627) (17.78,-0.0581)
    (21.54,-0.0532) (26.1,-0.0483) (31.62,-0.0437) (38.31,-0.0394) (46.42,-0.0355) (56.23,-0.0318)
    (68.13,-0.0286) (82.54,-0.0256) (100,-0.0230) (121.2,-0.0206) (146.8,-0.0185) (177.8,-0.0166)
    (215.4,-0.0149) (261,-0.0133) (316.2,-0.0120) (383.1,-0.0107) (464.2,-0.0096) (562.3,-0.0086)
    (681.3,-0.0077) (825.4,-0.0069) (1000,-0.0062)
};
\addlegendentry{$\theta\phi_{\mathrm{H}}^2 = 14$}
\end{groupplot}
\end{tikzpicture}
\end{adjustbox}
\caption{Implied probability densities and butterfly functions: (a)~Normal SABR
($\beta=0$) density in Regime~F ($\tau=3.20$); (b)~the classic \citet{hagan2014arbitrage} CEV SABR
benchmark ($\beta=0.25, \nu=100\%, T=1\text{Y}$), where Hagan (2002)'s density
turns negative below $K \approx 14\text{ bps}$ while $\text{bSSVI}(q=\tfrac{1}{2})$
matches the positive body and stays strictly positive down to $K\to 0$; (c)~a
low-rate $10\text{Y}$ swaption ($F=100\text{ bps}, \beta=0.50, \nu=50\%, \rho_{\mathrm{SABR}}=-30\%$),
where Hagan (2002)'s density plunges to $-1.45$ at $K = 10\text{ bps}$ and is negative below $K \approx 52\text{ bps}$;
(d)~the butterfly function $g = (1 - zK'/K)^2 + \theta\phi_{\mathrm{H}}^2 KK''$ of
the Hagan normal-SABR kernel $K = z/\chi(z)$ at $\rho_{\mathrm{H}} = 0$ (symmetric), which
first touches zero at $z \approx 25$ for $\theta\phi_{\mathrm{H}}^2 = 7.96$ and is negative on
$z \in (6.5, 690)$ for $\theta\phi_{\mathrm{H}}^2 = 10$.}
\label{fig:sabr_density_and_bf}
\alttext{Four panels. Top left: implied densities, with Hagan peaking above the exact SABR density and the Bachelier SSVI densities close to it. Top right and bottom left: Hagan densities turn negative at low strikes while the Bachelier SSVI densities stay positive. Bottom right: butterfly functions on a logarithmic axis, dipping below zero for the two largest parameter values.}
\end{figure}
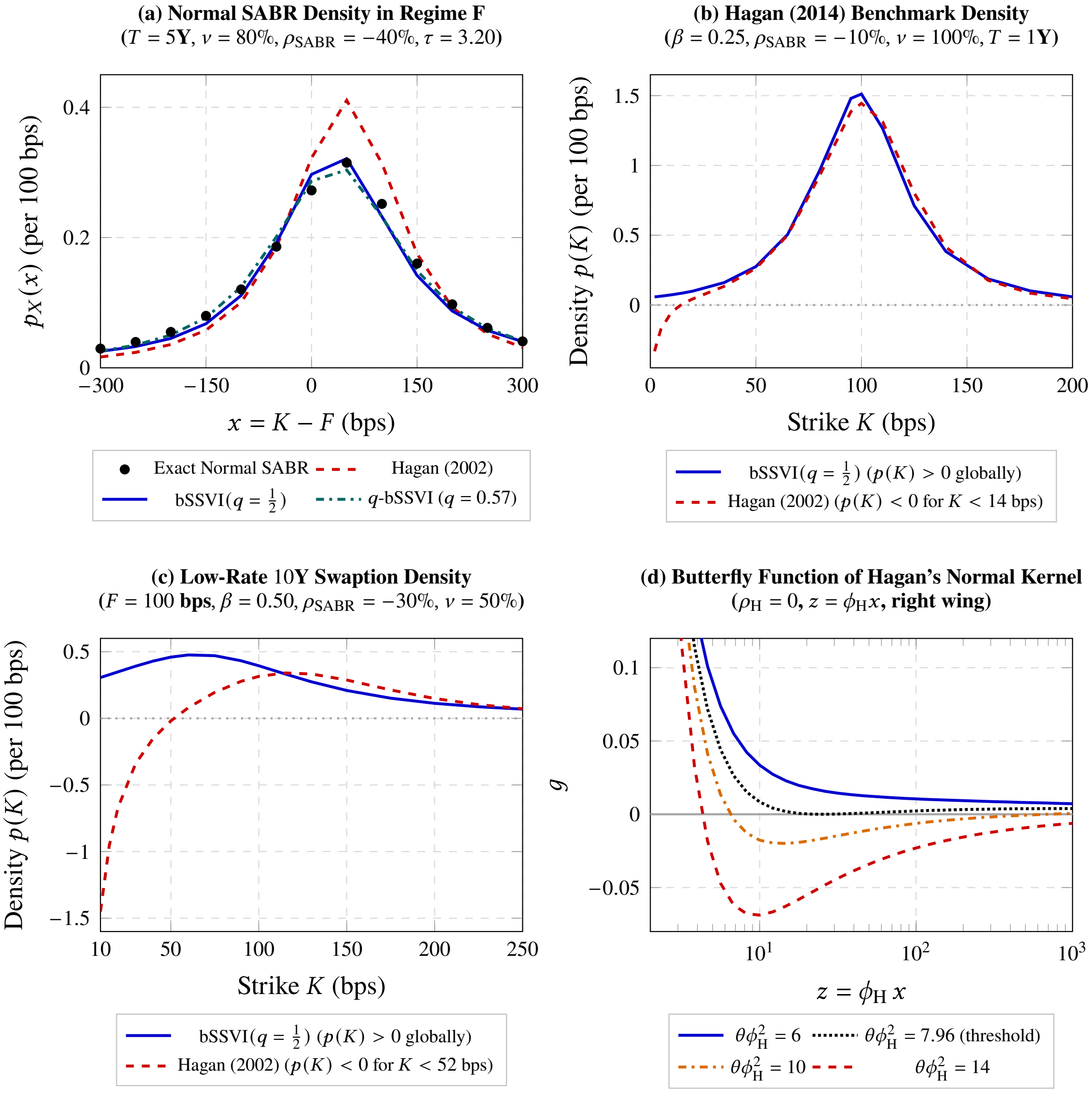

\emph{Long maturities and densities.} As $\tau$ grows (Regimes~E and~F), the
negative wing correction $c_T(z_{\mathrm{S}}) \sim -1/(2\ln|z_{\mathrm{S}}|)$
in~\eqref{eq:real_sabr_ot} flattens the exact wings toward the
$q = \tfrac{1}{2}$ hyperbola, where the direct map is several times more
accurate than Hagan's formula. Conversely, applying~\eqref{eq:gn_s} to Hagan's
normal kernel shows that it violates butterfly positivity in the wings once
$\theta\phi_{\mathrm{H}}^2$ exceeds a threshold between $6.0$
and $7.96$, depending on $\rho_{\mathrm{H}}$
(Figure~\ref{fig:sabr_density_and_bf}d). For CEV SABR at low strikes, the
negative density of Hagan's formula is the well-known motivation
of \citet{hagan2014arbitrage} and \citet{lefloch2014fdm}. Figure~\ref{fig:sabr_density_and_bf}(b,c)
shows the benchmark of these references and a $10\text{Y}$ low-rate swaption,
where Hagan's density is negative below about half the forward, whereas
$\text{bSSVI}(\tfrac{1}{2})$ calibrated to the liquid strikes matches the body
of the distribution and remains positive at all strikes.

\section{Empirical calibration to EUR and GBP market swaption surfaces}
\label{sec:market_swaptions}

To test $\text{beSSVI}$ and $q\text{-beSSVI}$ against Normal SABR on real market
interest-rate volatility quotes, we calibrate to the London close EUR and GBP
swaption cubes of 11~March~2020 (during the COVID-19 market stress),
focusing on the benchmark $10\text{Y}$ underlying swap tenor across all $27$ quoted
option expiries from $1\text{W}$ ($T = 0.019\text{Y}$) to $50\text{Y}$
($T = 50.033\text{Y}$) and $17$ relative strikes $x = K - F \in [-400, +400]\text{ bps}$
in $50\text{ bps}$ steps ($425$ valid normal volatility quotes for EUR~$10\text{Y}$
and $459$ for GBP~$10\text{Y}$).

These are end-of-day vendor quotes rather than traded prices. Away from the
money, and especially for short expiries where $\pm 400\text{ bps}$ corresponds
to more than ten standard deviations, the vendor generates the quotes from a
SABR formula; this explains the exact Normal SABR fits of some slices (RMSE
$0.00\text{ bps}$) and must be kept in mind when comparing against Normal SABR.
The quotes also carry some staleness: the EUR $1\text{W}$ and $1\text{M}$ ATM
volatilities are identical ($77.81\text{ bps}$) while their wings differ. A
single date is used here to illustrate the parameterizations; assessing the
stability of the calibrated parameters over time is left for further work.

Notice that on 11~March~2020, the EUR~$10\text{Y}$ forward swap rate was
negative at nearly every expiry ($F = -0.26\%$ at $1\text{W}$, $-0.20\%$
at $1\text{Y}$, and $-0.70\%$ at $50\text{Y}$), so unshifted Black implied
volatilities are undefined across the surface and Bachelier ($\text{bpvol}$) is
the native market quotation convention. On both surfaces, the market ATM normal
total variance $\theta_i = \sigma_{\mathrm{N},\mathrm{ATM}}^2(T_i)\,T_i$
is strictly increasing across all $27$ expiries (no slice needs flooring). We compare four calibration approaches:
\begin{enumerate}[nosep]
	\item \emph{Slice-by-Slice Normal SABR ($\beta = 0$, Hagan 2002):}
	$(\rho_{\mathrm{SABR},i}, \nu_i)$ calibrated independently at each expiry
	with ATM volatility pinned to $\sigma_{\mathrm{N},\mathrm{ATM}}(T_i)$ (the
	reported $\nu_i$ is the effective vol-of-vol $\nu\,\sigma_{\mathrm{N},\mathrm{ATM}}/\alpha$
	of the zeroth-order form $\sigma_{\mathrm{N},\mathrm{ATM}}\,z/\chi(z)$,
	$z = \nu x/\sigma_{\mathrm{N},\mathrm{ATM}}$, i.e.\ the $O(\nu^2T)$ term is
	absorbed into the ATM level);
	\item \emph{Independent Butterfly-Free $\text{bSSVI}$ ($q = \tfrac{1}{2}$, Theorem~\ref{thm:bf_nssvi}):}
	$(\rho_i, \phi_i)$ calibrated independently at each expiry subject only to
	the slice butterfly bound $\theta_i\phi_i^2 \le \Psi^2(\rho_i)$
	(both unweighted across $\pm 400\text{ bps}$ and Bachelier-vega-weighted
	$w_k = \varphi(d_k)$ around the money);
	\item \emph{Sequential Cross-Expiry Constrained $\text{beSSVI}$ ($q = \tfrac{1}{2}$, Theorem~\ref{thm:nessvi}):}
	$(\rho_i, \phi_i)$ calibrated sequentially from $1\text{W}$ to $50\text{Y}$
	enforcing cross-expiry total-variance monotonicity $\psi_i \ge \psi_i^{\min}$
	in addition to the butterfly bound (the wing-scale cap $\phi_i \le \phi_{i-1}$
	of~\eqref{eq:gamma_cal} is \emph{not} imposed; the fitted slices were instead
	checked ex post and show no calendar crossing, neither on the quoted range
	nor in the wings up to $|x| = 10^5\text{ bps}$, while imposing the cap
	raises the surface RMSE from $3.56$ to $3.96\text{ bps}$ on EUR and from
	$2.18$ to $2.35\text{ bps}$ on GBP);
	\item \emph{Butterfly-Free $q\text{-bSSVI}$ / $q\text{-beSSVI}$ (Theorem~\ref{thm:q_nssvi} and Remark~\ref{rem:q_nessvi}):}
	both independent per-slice $q\text{-bSSVI}$ ($q_i \in [\tfrac{1}{2}, 0.92]$)
	and sequential $q\text{-beSSVI}$ with the global exponent minimizing the
	surface RMSE ($q^* = 0.697$ for EUR~$10\text{Y}$, $q^* = 0.684$
	for GBP~$10\text{Y}$).
\end{enumerate}

\begin{figure}[!htbp]
\centering
\adjustbox{max width=\textwidth}{\pgfplotslegendfromname{mkt_swaption_legend}}\par\vspace{0.5em}
\begin{adjustbox}{max width=\textwidth}
\begin{tikzpicture}
\begin{groupplot}[
    group style={group size=3 by 2, horizontal sep=1.25cm, vertical sep=2.2cm},
    scale only axis,
    width=0.238\textwidth,
    height=3.6cm,
    grid=major,
    grid style={dashed,gray!30},
    tick label style={font=\scriptsize},
    label style={font=\footnotesize},
    title style={font=\scriptsize\bfseries, align=center},
    xlabel={$x = K - F$ (bps)},
    xmin=-400, xmax=400,
    xtick={-400,-200,0,200,400}
]
\nextgroupplot[
    title={(a) EUR 3M$\times$10Y\\($F=-0.25\%, \sigma_{\mathrm{N},\mathrm{ATM}}=65.3\text{ bp}$)},
    ylabel={$\sigma_{\mathrm{N}}(T,x)$ (bps)},
    ymin=60, ymax=215,
    legend columns=5,
    legend style={
        font=\scriptsize,
        draw=gray!50,
        fill=white,
        /tikz/every even column/.append style={column sep=0.3em}
    },
    legend to name=mkt_swaption_legend
]
\addplot[only marks, mark=o, mark size=1.5pt, black] coordinates {
    (-350,180.65) (-300,166.27) (-250,150.28) (-200,133.16) (-150,115.03)
    (-100,96.04) (-50,77.10) (0,65.26) (50,75.11) (100,94.18) (150,114.03)
    (200,133.48) (250,152.38) (300,170.79) (350,188.77) (400,206.37)
};
\addlegendentry{Market Quotes}
\addplot[line width=1.0pt, red!80!black, dashed] coordinates {
    (-350,184.59) (-300,167.43) (-250,149.82) (-200,131.67) (-150,112.95)
    (-100,93.76) (-50,75.22) (0,65.26) (50,76.60) (100,95.67) (150,115.18)
    (200,134.15) (250,152.52) (300,170.34) (350,187.68) (400,204.62)
};
\addlegendentry{Normal SABR}
\addplot[line width=1.0pt, teal!80!black] coordinates {
    (-350,183.79) (-300,167.11) (-250,149.82) (-200,131.86) (-150,113.16)
    (-100,93.87) (-50,75.22) (0,65.26) (50,76.41) (100,95.71) (150,115.51)
    (200,134.65) (250,153.02) (300,170.69) (350,187.75) (400,204.27)
};
\addlegendentry{Ind.\ $q\text{-bSSVI}$}
\addplot[line width=1.0pt, blue!80!black, dashdotted] coordinates {
    (-350,155.09) (-300,144.79) (-250,133.72) (-200,121.70) (-150,108.46)
    (-100,93.65) (-50,77.25) (0,65.26) (50,75.30) (100,90.93) (150,105.20)
    (200,118.00) (250,129.64) (300,140.36) (350,150.33) (400,159.71)
};
\addlegendentry{Ind.\ $\text{bSSVI}(\tfrac{1}{2})$}
\addplot[line width=0.9pt, orange!85!black, densely dotted] coordinates {
    (-350,175.10) (-300,163.09) (-250,150.13) (-200,135.98) (-150,120.25)
    (-100,102.33) (-50,81.51) (0,65.26) (50,84.12) (100,105.90) (150,124.52)
    (200,140.84) (250,155.51) (300,168.94) (350,181.39) (400,193.05)
};
\addlegendentry{Seq.\ $\text{beSSVI}(\tfrac{1}{2})$ (unw.)}

\nextgroupplot[
    title={(b) EUR 2Y$\times$10Y\\($F=-0.14\%, \sigma_{\mathrm{N},\mathrm{ATM}}=57.6\text{ bp}$)},
    ymin=55, ymax=101
]
\addplot[only marks, mark=o, mark size=1.5pt, black] coordinates {
    (-350,86.69) (-300,81.17) (-250,75.70) (-200,70.37) (-150,65.38)
    (-100,61.11) (-50,58.23) (0,57.56) (50,59.40) (100,63.18) (150,68.06)
    (200,73.47) (250,79.13) (300,84.87) (350,90.61) (400,96.33)
};
\addplot[line width=1.0pt, red!80!black, dashed] coordinates {
    (-350,86.69) (-300,81.17) (-250,75.70) (-200,70.37) (-150,65.38)
    (-100,61.11) (-50,58.23) (0,57.56) (50,59.40) (100,63.18) (150,68.06)
    (200,73.47) (250,79.13) (300,84.87) (350,90.61) (400,96.33)
};
\addplot[line width=1.0pt, teal!80!black] coordinates {
    (-350,86.53) (-300,81.12) (-250,75.73) (-200,70.45) (-150,65.50)
    (-100,61.23) (-50,58.31) (0,57.56) (50,59.32) (100,63.06) (150,67.96)
    (200,73.43) (250,79.14) (300,84.91) (350,90.67) (400,96.38)
};
\addplot[line width=1.0pt, blue!80!black, dashdotted] coordinates {
    (-350,85.30) (-300,80.82) (-250,76.17) (-200,71.38) (-150,66.56)
    (-100,62.00) (-50,58.51) (0,57.56) (50,59.92) (100,64.38) (150,69.57)
    (200,74.87) (250,80.03) (300,85.01) (350,89.78) (400,94.35)
};
\addplot[line width=0.9pt, orange!85!black, densely dotted] coordinates {
    (-350,87.69) (-300,82.92) (-250,77.94) (-200,72.77) (-150,67.51)
    (-100,62.45) (-50,58.50) (0,57.56) (50,60.63) (100,65.97) (150,71.92)
    (200,77.85) (250,83.56) (300,89.01) (350,94.20) (400,99.17)
};

\nextgroupplot[
    title={(c) EUR 10Y$\times$10Y\\($F=+0.02\%, \sigma_{\mathrm{N},\mathrm{ATM}}=57.4\text{ bp}$)},
    ymin=55, ymax=77
]
\addplot[only marks, mark=o, mark size=1.5pt, black] coordinates {
    (-350,62.57) (-300,61.62) (-250,60.26) (-200,58.87) (-150,57.72)
    (-100,57.01) (-50,56.88) (0,57.39) (50,58.52) (100,60.17) (150,62.23)
    (200,64.56) (250,67.09) (300,69.73) (350,72.45) (400,75.20)
};
\addplot[line width=1.0pt, red!80!black, dashed] coordinates {
    (-350,63.53) (-300,61.54) (-250,59.78) (-200,58.33) (-150,57.29)
    (-100,56.74) (-50,56.77) (0,57.39) (50,58.57) (100,60.22) (150,62.24)
    (200,64.53) (250,67.02) (300,69.65) (350,72.36) (400,75.14)
};
\addplot[line width=1.0pt, teal!80!black] coordinates {
    (-350,63.37) (-300,61.50) (-250,59.83) (-200,58.43) (-150,57.40)
    (-100,56.84) (-50,56.82) (0,57.39) (50,58.53) (100,60.16) (150,62.18)
    (200,64.49) (250,67.01) (300,69.67) (350,72.42) (400,75.22)
};
\addplot[line width=1.0pt, blue!80!black, dashdotted] coordinates {
    (-350,63.36) (-300,61.59) (-250,59.94) (-200,58.51) (-150,57.41)
    (-100,56.78) (-50,56.75) (0,57.39) (50,58.65) (100,60.41) (150,62.52)
    (200,64.83) (250,67.27) (300,69.75) (350,72.25) (400,74.73)
};

\nextgroupplot[
    title={(d) GBP 3M$\times$10Y\\($F=+0.54\%, \sigma_{\mathrm{N},\mathrm{ATM}}=67.6\text{ bp}$)},
    ylabel={$\sigma_{\mathrm{N}}(T,x)$ (bps)},
    ymin=64, ymax=136
]
\addplot[only marks, mark=o, mark size=1.5pt, black] coordinates {
    (-400,96.62) (-350,95.56) (-300,92.45) (-250,88.21) (-200,83.26)
    (-150,77.95) (-100,72.78) (-50,68.75) (0,67.58) (50,70.64) (100,77.19)
    (150,85.62) (200,94.89) (250,104.49) (300,114.22) (350,123.97) (400,133.69)
};
\addplot[line width=1.0pt, red!80!black, dashed] coordinates {
    (-400,105.72) (-350,98.82) (-300,91.92) (-250,85.10) (-200,78.52)
    (-150,72.51) (-100,67.81) (-50,65.75) (0,67.58) (50,72.91) (100,80.17)
    (150,88.23) (200,96.54) (250,104.88) (300,113.15) (350,121.31) (400,129.34)
};
\addplot[line width=1.0pt, teal!80!black] coordinates {
    (-400,103.99) (-350,97.90) (-300,91.71) (-250,85.50) (-200,79.37)
    (-150,73.61) (-100,68.85) (-50,66.32) (0,67.58) (50,72.71) (100,80.12)
    (150,88.42) (200,96.95) (250,105.42) (300,113.73) (350,121.84) (400,129.75)
};
\addplot[line width=1.0pt, blue!80!black, dashdotted] coordinates {
    (-400,102.67) (-350,97.53) (-300,92.17) (-250,86.59) (-200,80.82)
    (-150,75.01) (-100,69.66) (-50,66.24) (0,67.58) (50,73.91) (100,82.17)
    (150,90.60) (200,98.68) (250,106.32) (300,113.54) (350,120.39) (400,126.90)
};

\nextgroupplot[
    title={(e) GBP 2Y$\times$10Y\\($F=+0.57\%, \sigma_{\mathrm{N},\mathrm{ATM}}=60.2\text{ bp}$)},
    ymin=58, ymax=103
]
\addplot[only marks, mark=o, mark size=1.5pt, black] coordinates {
    (-400,82.80) (-350,81.27) (-300,77.75) (-250,73.48) (-200,69.04)
    (-150,64.85) (-100,61.49) (-50,59.71) (0,60.22) (50,63.01) (100,67.37)
    (150,72.58) (200,78.18) (250,83.91) (300,89.66) (350,95.36) (400,100.98)
};
\addplot[line width=1.0pt, red!80!black, dashed] coordinates {
    (-400,86.49) (-350,81.55) (-300,76.67) (-250,71.92) (-200,67.46)
    (-150,63.54) (-100,60.61) (-50,59.34) (0,60.22) (50,63.14) (100,67.46)
    (150,72.56) (200,78.04) (250,83.68) (300,89.37) (350,95.05) (400,100.70)
};
\addplot[line width=1.0pt, teal!80!black] coordinates {
    (-400,85.69) (-350,81.19) (-300,76.68) (-250,72.23) (-200,67.97)
    (-150,64.12) (-100,61.11) (-50,59.60) (0,60.22) (50,63.02) (100,67.38)
    (150,72.58) (200,78.16) (250,83.86) (300,89.58) (350,95.23) (400,100.79)
};
\addplot[line width=1.0pt, blue!80!black, dashdotted] coordinates {
    (-400,84.81) (-350,80.94) (-300,76.96) (-250,72.88) (-200,68.78)
    (-150,64.84) (-100,61.46) (-50,59.54) (0,60.22) (50,63.60) (100,68.48)
    (150,73.87) (200,79.29) (250,84.57) (300,89.65) (350,94.53) (400,99.22)
};

\nextgroupplot[
    title={(f) GBP 10Y$\times$10Y\\($F=+0.56\%, \sigma_{\mathrm{N},\mathrm{ATM}}=57.2\text{ bp}$)},
    ymin=53, ymax=79
]
\addplot[only marks, mark=o, mark size=1.5pt, black] coordinates {
    (-400,58.86) (-350,58.00) (-300,56.91) (-250,55.86) (-200,55.07)
    (-150,54.72) (-100,54.94) (-50,55.76) (0,57.16) (50,59.04) (100,61.29)
    (150,63.80) (200,66.47) (250,69.25) (300,72.08) (350,74.94) (400,77.80)
};
\addplot[line width=1.0pt, red!80!black, dashed] coordinates {
    (-400,59.69) (-350,58.00) (-300,56.55) (-250,55.42) (-200,54.69)
    (-150,54.46) (-100,54.80) (-50,55.71) (0,57.16) (50,59.05) (100,61.28)
    (150,63.75) (200,66.40) (250,69.16) (300,71.99) (350,74.87) (400,77.77)
};
\addplot[line width=1.0pt, teal!80!black] coordinates {
    (-400,59.33) (-350,57.88) (-300,56.62) (-250,55.61) (-200,54.95)
    (-150,54.72) (-100,54.99) (-50,55.81) (0,57.16) (50,58.98) (100,61.18)
    (150,63.66) (200,66.34) (250,69.15) (300,72.04) (350,74.98) (400,77.94)
};
\addplot[line width=1.0pt, blue!80!black, dashdotted] coordinates {
    (-400,59.43) (-350,58.01) (-300,56.72) (-250,55.64) (-200,54.87)
    (-150,54.55) (-100,54.79) (-50,55.67) (0,57.16) (50,59.15) (100,61.49)
    (150,64.04) (200,66.69) (250,69.39) (300,72.09) (350,74.77) (400,77.40)
};
\end{groupplot}
\end{tikzpicture}
\end{adjustbox}
\caption{Market swaption smiles (11~March~2020) vs calibrated Normal SABR (red
dashed), independent $q\text{-bSSVI}$ (teal solid), independent $\text{bSSVI}(q=\tfrac{1}{2})$
(blue dash-dotted, vega-weighted in panel~a and unweighted in panels~b--f), and
unweighted sequential $\text{beSSVI}(q=\tfrac{1}{2})$ (orange dotted in panels~a
and~b).}
\label{fig:market_swaption_smiles}
\alttext{Six panels of market normal volatility smiles for EUR and GBP swaptions. For EUR at three months the quotes rise steeply to about 200 basis points in the wings; Normal SABR and the free-exponent model follow them, while the square-root model falls short. For GBP at three months all models sit 6 to 9 basis points above the lowest left-wing quotes. At two and ten years all models lie close to the quotes.}
\end{figure}
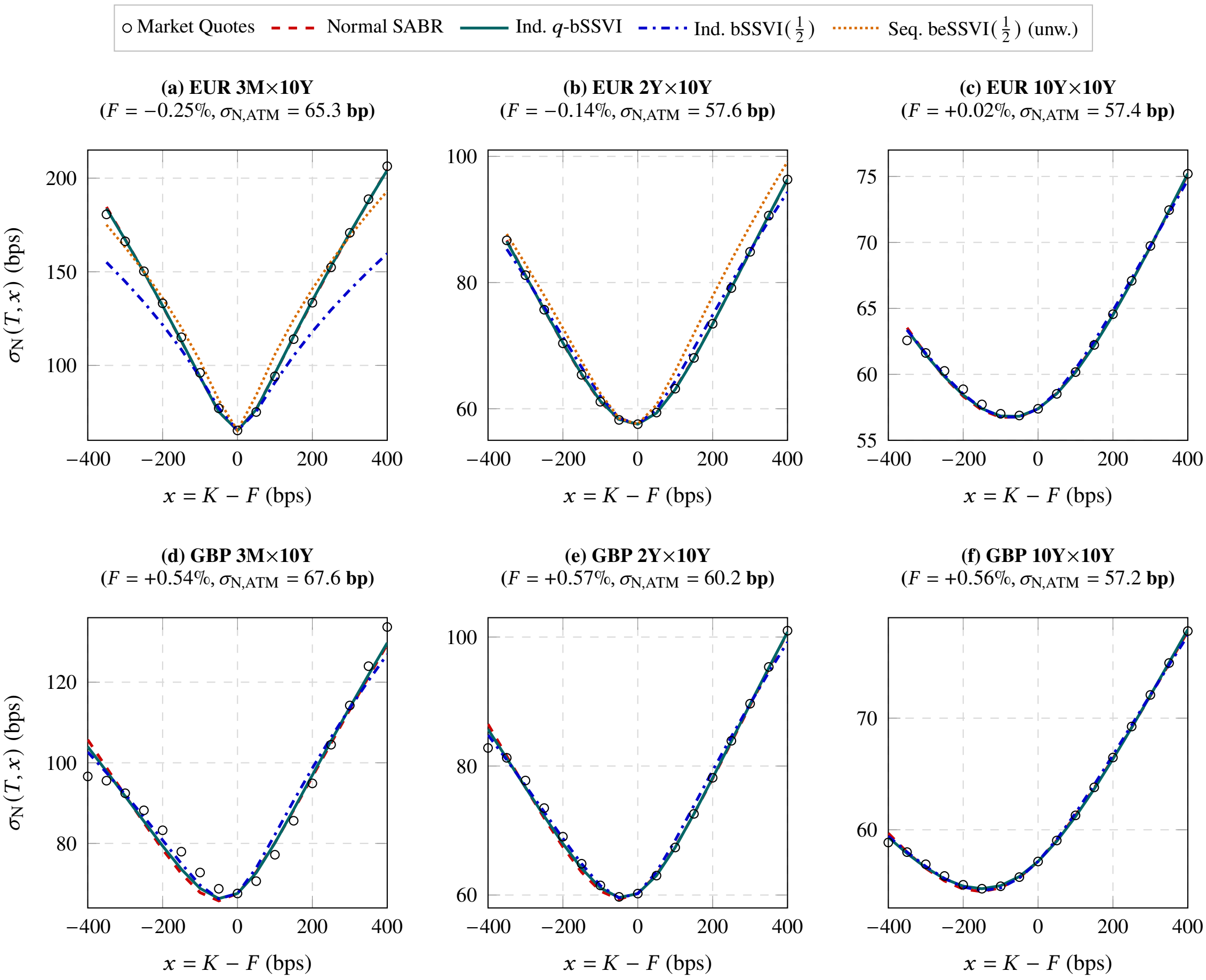

\ref{tab:market_rmse} reports the slice RMSEs across $12$ representative
expiries and the overall $27$-expiry surface RMSE. Figure~\ref{fig:market_swaption_smiles} displays the market quotes
and fitted smiles at $3\text{M}$, $2\text{Y}$, and $10\text{Y}$ for both EUR~$10\text{Y}$
and GBP~$10\text{Y}$, and Figure~\ref{fig:market_swaption_calarb} compares the
total variance slices $v(T_i,x)$ at $9\text{M}, 1\text{Y}, 18\text{M}$,
and $2\text{Y}$.

\begin{table}[htbp]
\centering
\caption{Normal volatility RMSE (bps) of the calibrations to the EUR and GBP
$10\text{Y}$ swaption surfaces of 11~March~2020 ($27$ expiries,
$K - F \in [-400, +400]\text{ bps}$): Normal SABR ($\beta = 0$), independent
butterfly-free $\text{bSSVI}(\tfrac{1}{2})$ and $q\text{-bSSVI}$, and sequential
$\text{beSSVI}(\tfrac{1}{2})$ and $q\text{-beSSVI}(q^*)$. Superscript
${}^{\dagger}$ marks Normal SABR slices whose total variance falls below that of
the previous expiry in the wings. Bold: below the Normal SABR RMSE of the same
row.}
\label{tab:market_rmse}
\footnotesize
\setlength{\tabcolsep}{3pt}
\begin{adjustbox}{max width=\textwidth}
\begin{tabular}{@{}lrrrrrrrrrr@{}}
\toprule
& \multicolumn{5}{c}{\textbf{EUR $10\text{Y}$}} & \multicolumn{5}{c}{\textbf{GBP $10\text{Y}$}} \\
\cmidrule(lr){2-6}\cmidrule(lr){7-11}
Expiry & SABR & $\text{bSSVI}$ & $q$-bSSVI & $\text{beSSVI}$ & $q$-beSSVI & SABR & $\text{bSSVI}$ & $q$-bSSVI & $\text{beSSVI}$ & $q$-beSSVI \\
\midrule
$1\text{W}$ & $1.89$ & $7.31$ & $\mathbf{1.89}$ & $7.31$ & $1.97$ & $4.78$ & $\mathbf{4.44}$ & $\mathbf{3.97}$ & $\mathbf{4.44}$ & $\mathbf{3.99}$ \\
$1\text{M}$ & $1.91$ & $7.47$ & $\mathbf{1.91}$ & $7.47$ & $1.99$ & $4.78$ & $\mathbf{4.44}$ & $\mathbf{3.98}$ & $\mathbf{4.44}$ & $\mathbf{4.00}$ \\
$3\text{M}$ & $1.64$ & $6.90$ & $\mathbf{1.53}$ & $6.90$ & $1.65$ & $3.76$ & $\mathbf{3.52}$ & $\mathbf{3.14}$ & $\mathbf{3.52}$ & $\mathbf{3.14}$ \\
$6\text{M}$ & $1.43$ & $5.50$ & $\mathbf{1.31}$ & $5.50$ & $\mathbf{1.37}$ & $0.00$ & $1.73$ & $0.34$ & $1.73$ & $0.36$ \\
$1\text{Y}$ & $1.64^{\dagger}$ & $3.00$ & $\mathbf{1.40}$ & $3.31$ & $2.83$ & $1.34$ & $\mathbf{1.07}$ & $\mathbf{0.89}$ & $\mathbf{1.07}$ & $\mathbf{1.05}$ \\
$2\text{Y}$ & $0.00^{\dagger}$ & $1.03$ & $\mathbf{0.08}$ & $2.76$ & $3.77$ & $1.16$ & $\mathbf{0.91}$ & $\mathbf{0.80}$ & $\mathbf{0.91}$ & $\mathbf{0.94}$ \\
$5\text{Y}$ & $0.51$ & $\mathbf{0.46}$ & $\mathbf{0.43}$ & $\mathbf{0.46}$ & $1.02$ & $0.47^{\dagger}$ & $\mathbf{0.37}$ & $\mathbf{0.33}$ & $0.68$ & $1.08$ \\
$10\text{Y}$ & $0.33$ & $\mathbf{0.31}$ & $\mathbf{0.27}$ & $\mathbf{0.31}$ & $\mathbf{0.28}$ & $0.28$ & $\mathbf{0.23}$ & $\mathbf{0.16}$ & $\mathbf{0.23}$ & $\mathbf{0.19}$ \\
$15\text{Y}$ & $0.32$ & $\mathbf{0.31}$ & $\mathbf{0.26}$ & $\mathbf{0.31}$ & $\mathbf{0.27}$ & $1.51^{\dagger}$ & $1.55$ & $\mathbf{1.18}$ & $1.82$ & $1.82$ \\
$20\text{Y}$ & $0.22$ & $0.25$ & $\mathbf{0.18}$ & $0.25$ & $\mathbf{0.19}$ & $1.60$ & $1.65$ & $\mathbf{1.26}$ & $1.68$ & $1.63$ \\
$30\text{Y}$ & $0.44$ & $0.46$ & $\mathbf{0.39}$ & $0.46$ & $\mathbf{0.39}$ & $1.85$ & $1.89$ & $\mathbf{1.50}$ & $1.89$ & $\mathbf{1.65}$ \\
$50\text{Y}$ & $1.42$ & $1.45$ & $\mathbf{1.30}$ & $1.45$ & $\mathbf{1.35}$ & $2.16$ & $2.22$ & $\mathbf{1.80}$ & $2.22$ & $\mathbf{1.96}$ \\
\midrule
\emph{All 27} & $1.06$ & $3.52$ & $\mathbf{0.99}$ & $3.56$ & $1.43$ & $2.27$ & $\mathbf{2.17}$ & $\mathbf{1.86}$ & $\mathbf{2.18}$ & $\mathbf{1.95}$ \\
\bottomrule
\end{tabular}
\end{adjustbox}
\end{table}

\subsection{Short-dated over-curvature and cross-expiry crossings}
\label{sec:swaption_critique}

Panels~(a) and~(b) of Figure~\ref{fig:market_swaption_smiles} illustrate two
features of swaption calibration that do not arise for options on a single
equity or FX underlying.

\emph{Over-curvature of the unweighted $q = \tfrac{1}{2}$ fit at short expiries.}
On EUR $3\text{M}\times 10\text{Y}$, the unweighted $\text{bSSVI}(\tfrac{1}{2})$
fit is too much V-shaped. The quoted grid spans about
$-11$ to $+12$ standard deviations ($\sqrt{\theta_{3\text{M}}} \approx 33\text{ bps}$),
and these far quotes come from the vendor's SABR extrapolation, with wings close
to linear in $|x|$. Square-root wings can reach them only by inflating $\phi$,
which multiplies the ATM curvature
$\sigma''_{\mathrm{N}}(0) = \frac{1}{4}\sigma_{\mathrm{N},\mathrm{ATM}}\phi^2(1 - 2\rho^2)$
by about four. Two remedies are shown in Figure~\ref{fig:market_swaption_smiles}(a).
Freeing the exponent ($q^* \approx 0.72$) roughly halves $\phi$ and fits the
whole range slightly better than Normal SABR. Keeping $q = \tfrac{1}{2}$ but
weighting the quotes by their Bachelier vega $\varphi(d_k)$, so that untradable
far quotes carry no weight, restores an accurate fit over the traded strikes.

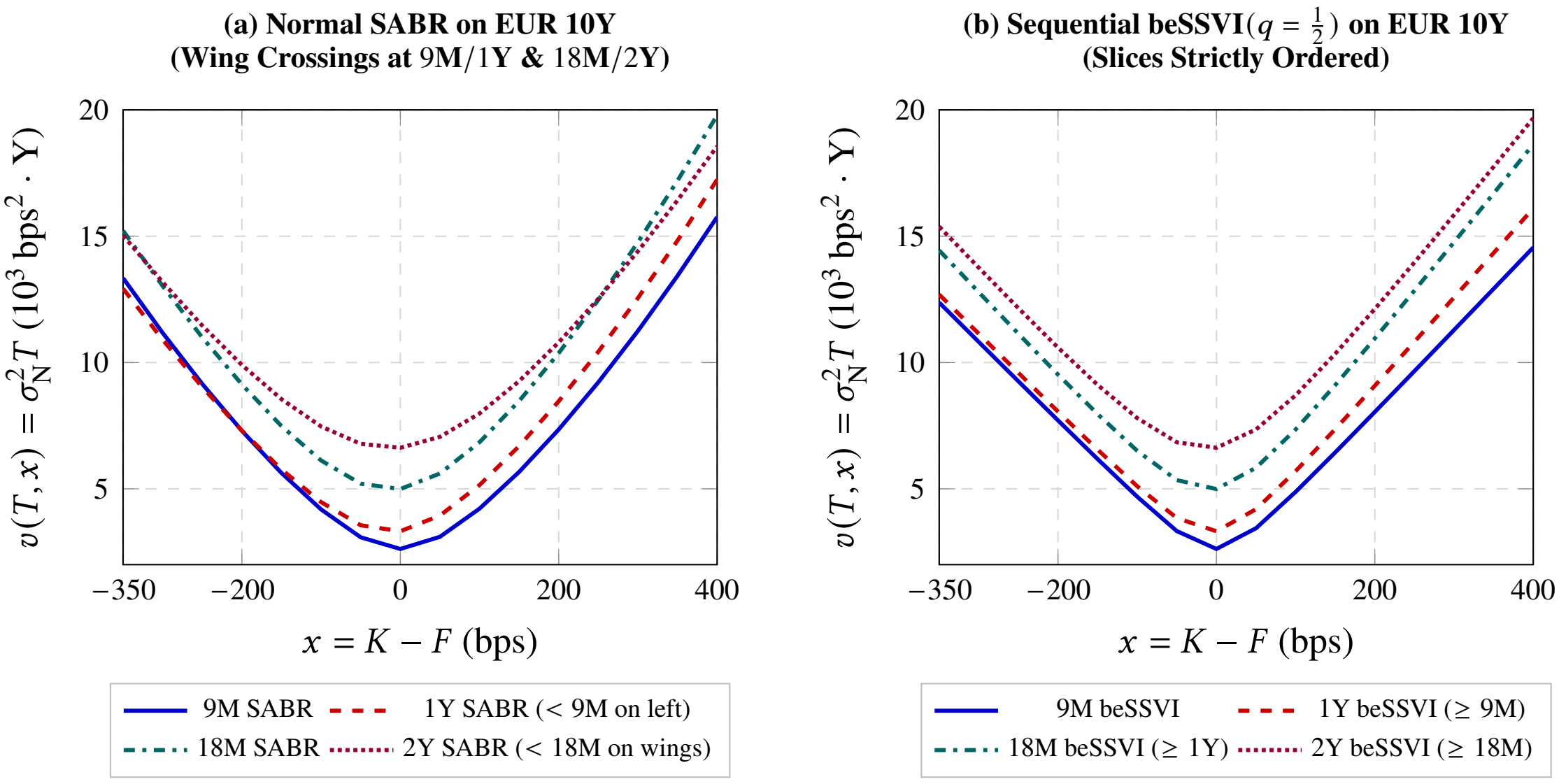
\begin{figure}[!htbp]
\centering
\begin{adjustbox}{max width=\textwidth}
\begin{tikzpicture}
\begin{groupplot}[
    group style={group size=2 by 1, horizontal sep=2.1cm},
    scale only axis,
    width=0.36\textwidth,
    height=4.3cm,
    grid=major,
    grid style={dashed,gray!30},
    tick label style={font=\footnotesize},
    label style={font=\small},
    title style={font=\footnotesize\bfseries, align=center},
    xlabel={$x = K - F$ (bps)},
    ylabel={$v(T,x) = \sigma_{\mathrm{N}}^2 T$ ($10^3\,\text{bps}^2\cdot\text{Y}$)},
    xmin=-350, xmax=400,
    xtick={-350,-200,0,200,400},
    ymin=2, ymax=20,
    legend style={
        at={(0.5,-0.26)},
        anchor=north,
        font=\scriptsize,
        draw=gray!50,
        fill=white,
        legend columns=2
    }
]
\nextgroupplot[
    title={(a) Normal SABR on EUR 10Y\\(Wing Crossings at $9\text{M}/1\text{Y}$ \& $18\text{M}/2\text{Y}$)}
]
\addplot[line width=1.1pt, blue!80!black] coordinates {
    (-350,13.343) (-300,11.172) (-250,9.152) (-200,7.296) (-150,5.626)
    (-100,4.185) (-50,3.082) (0,2.620) (50,3.100) (100,4.216) (150,5.669)
    (200,7.350) (250,9.218) (300,11.250) (350,13.434) (400,15.760)
};
\addlegendentry{$9\text{M}$ SABR}
\addplot[line width=1.1pt, red!80!black, dashed] coordinates {
    (-350,12.923) (-300,10.902) (-250,9.023) (-200,7.303) (-150,5.768)
    (-100,4.475) (-50,3.559) (0,3.322) (50,3.942) (100,5.149) (150,6.692)
    (200,8.467) (250,10.428) (300,12.553) (350,14.826) (400,17.240)
};
\addlegendentry{$1\text{Y}$ SABR ($< 9\text{M}$ on left)}
\addplot[line width=1.1pt, teal!80!black, dashdotted] coordinates {
    (-350,15.218) (-300,13.028) (-250,10.991) (-200,9.131) (-150,7.483)
    (-100,6.122) (-50,5.204) (0,4.991) (50,5.606) (100,6.845) (150,8.476)
    (200,10.373) (250,12.479) (300,14.761) (350,17.200) (400,19.785)
};
\addlegendentry{$18\text{M}$ SABR}
\addplot[line width=1.1pt, purple!80!black, densely dotted] coordinates {
    (-350,15.031) (-300,13.178) (-250,11.460) (-200,9.903) (-150,8.549)
    (-100,7.469) (-50,6.782) (0,6.626) (50,7.057) (100,7.982) (150,9.263)
    (200,10.797) (250,12.522) (300,14.405) (350,16.422) (400,18.559)
};
\addlegendentry{$2\text{Y}$ SABR ($< 18\text{M}$ on wings)}

\nextgroupplot[
    title={(b) Sequential $\text{beSSVI}(q=\tfrac{1}{2})$ on EUR 10Y\\(Slices Strictly Ordered)}
]
\addplot[line width=1.1pt, blue!80!black] coordinates {
    (-350,12.374) (-300,10.813) (-250,9.257) (-200,7.709) (-150,6.178)
    (-100,4.688) (-50,3.328) (0,2.620) (50,3.441) (100,4.880) (150,6.442)
    (200,8.044) (250,9.661) (300,11.288) (350,12.919) (400,14.553)
};
\addlegendentry{$9\text{M}$ $\text{beSSVI}$}
\addplot[line width=1.1pt, red!80!black, dashed] coordinates {
    (-350,12.692) (-300,11.138) (-250,9.592) (-200,8.059) (-150,6.551)
    (-100,5.104) (-50,3.844) (0,3.322) (50,4.195) (100,5.700) (150,7.364)
    (200,9.081) (250,10.823) (300,12.576) (350,14.337) (400,16.103)
};
\addlegendentry{$1\text{Y}$ $\text{beSSVI}$ ($\ge 9\text{M}$)}
\addplot[line width=1.1pt, teal!80!black, dashdotted] coordinates {
    (-350,14.439) (-300,12.781) (-250,11.139) (-200,9.524) (-150,7.959)
    (-100,6.505) (-50,5.346) (0,4.991) (50,5.835) (100,7.351) (150,9.106)
    (200,10.955) (250,12.848) (300,14.765) (350,16.695) (400,18.635)
};
\addlegendentry{$18\text{M}$ $\text{beSSVI}$ ($\ge 1\text{Y}$)}
\addplot[line width=1.1pt, purple!80!black, densely dotted] coordinates {
    (-350,15.380) (-300,13.752) (-250,12.150) (-200,10.592) (-150,9.114)
    (-100,7.799) (-50,6.844) (0,6.626) (50,7.351) (100,8.703) (150,10.346)
    (200,12.121) (250,13.963) (300,15.844) (350,17.748) (400,19.668)
};
\addlegendentry{$2\text{Y}$ $\text{beSSVI}$ ($\ge 18\text{M}$)}
\end{groupplot}
\end{tikzpicture}
\end{adjustbox}
\caption{Left: Normal total variance slices $v(T,x) = \sigma_{\mathrm{N}}^2(T,x)T$
of slice-by-slice Normal SABR on EUR~$10\text{Y}$ at $9\text{M}, 1\text{Y}, 18\text{M}$,
and $2\text{Y}$, exhibiting wing calendar-spread arbitrage where $1\text{Y}$
falls below $9\text{M}$ for $x \le -203\text{ bps}$ and $2\text{Y}$ falls below
$18\text{M}$ on both wings ($x \le -323\text{ bps}$ and $x \ge +256\text{ bps}$)
due to the rapid drop in SABR vol-of-vol ($\nu_{9\text{M}} = 90.9\% \to \nu_{1\text{Y}} = 74.6\% \to \nu_{2\text{Y}} = 42.5\%$).
Right: Sequential $\text{beSSVI}(q=\tfrac{1}{2})$, whose lower bound
$\psi_i \ge \psi_i^{\min}$~\eqref{eq:nessvi_box} automatically repairs
the slice crossings.}
\label{fig:market_swaption_calarb}
\alttext{Two panels of total normal variance against strike offset for four expiries. Left: Normal SABR slices cross, the one-year below the nine-month on the left and the two-year below the eighteen-month in both wings. Right: beSSVI slices are ordered by maturity everywhere.}
\end{figure}

\emph{Calendar crossings across constant-tenor swaptions.} Slice-by-slice
Normal SABR produces total variance crossings between neighboring expiries in
the wings (Figure~\ref{fig:market_swaption_calarb}a). Unlike options on a
single asset, however, the swaptions $T_1\times 10\text{Y}$ and
$T_2\times 10\text{Y}$ are written on different forward swaps, under different
annuity numeraires. Butterfly positivity within a given expiry and tenor is a
static no-arbitrage condition, since the butterfly settles on a single forward
swap, but a crossing between two expiries at a fixed tenor is not a tradable
static calendar arbitrage. On 11~March~2020, short-dated forward swaps
genuinely carried a much higher vol-of-vol than those starting in two years.
Imposing the sequential beSSVI constraint across these different underlyings
therefore distorts the fit (EUR $2\text{Y}$ slice,
Figure~\ref{fig:market_swaption_smiles}b), whereas independent
$q\text{-bSSVI}$ slices, which enforce butterfly no-arbitrage only, fit the
surface more closely than Normal SABR on both currencies
(Table~\ref{tab:market_rmse}). For interest-rate derivatives,
independent slice-by-slice calibration with butterfly no-arbitrage is thus the
most useful approach in practice. The sequential construction, whose
no-arbitrage results we give for completeness, becomes relevant when options of
different expiries share the same underlying, so that calendar-spread
no-arbitrage is a genuine static constraint. Examples are diagonals of
mid-curve swaptions, whose expiries vary while the forward swap and its annuity
stay fixed; options on short-term interest rate (STIR) futures, where standard,
serial and mid-curve options of different expiries are written on the same
futures contract; and OTC commodity spread options on a fixed pair of delivery
months, which are naturally quoted in normal volatility since the spread can be
negative.

\FloatBarrier
\section{Concluding remarks}
\label{sec:conclusion}

Taking the SSVI hyperbola in normal total variance, rather than in normal
volatility, gives a Bachelier parameterization with the properties that made
SSVI useful in the Black--Scholes model. It is the large-maturity limit of the
Normal Heston model, its wings are consistent with the Bachelier moment
formulas, and its no-arbitrage conditions are explicit. They are also simpler
than in the Black--Scholes model: the butterfly condition
$\theta\phi^2(1+|\rho|) \le 8$ is twice as wide, there is no analogue of the
Lee bound, and the scale-invariant backbone $\phi(\theta) = \eta/\sqrt{\theta}$
is free of static arbitrage at all maturities. The $q$-bSSVI keeps
closed-form bounds while allowing the steeper wings seen in interest-rate
markets. The maps from Normal SABR give a formula that is close to Hagan's at
short maturities, more accurate at large $\nu^2T$, and never produces a negative
density.

In practice, for constant-tenor swaptions we recommend calibrating each expiry
independently under the butterfly condition, with a free exponent $q$ or with
vega weights when the quoted strikes extend far beyond the traded range.
Crossings in total variance between such expiries are not static arbitrages,
and imposing calendar constraints across them degrades the fit. The surface
parameterizations of Section~\ref{sec:noarb} are intended for options of
several expiries on a single underlying, such as mid-curve swaption diagonals,
options on STIR futures and commodity spread options.

One question remains open. The halved decay rates in the
maturity-corrected Normal SABR map are an empirical choice
(Appendix~\ref{app:numerical}), and a second-order
heat-kernel expansion may justify or replace them. 

\section*{Acknowledgments}
The author is grateful to Alp Y\"ucel Da\u{g}l{\i}, who proved the closed-form
butterfly bound~\eqref{eq:q_bf_bound} for all $|\rho| < 1$ and its sharpness in
the limits $|\rho| \to 1^-$ and $q \to 1^-$. In the first version of this paper,
the bound for $q > \tfrac{1}{2}$ and $|\rho| < 1$ was supported by numerical
evidence only. The proof is reproduced in Appendix~\ref{app:q_bound}.

No funding was obtained for this work. The author reports there are no
competing interests to declare.

\emph{Declaration of generative AI use.} The author used Claude Opus
(Anthropic), a generative AI assistant, in the preparation of this article: for
writing the Julia code used in the numerical verifications and calibrations,
for checking the proofs, and for drafting and editing parts of the text. The
note of \citet{dagli2027bound}, on which Appendix~\ref{app:q_bound} is based,
states that it was prepared with the support of AI systems (Claude, ChatGPT and
Gemini). All
results, code and text were reviewed by the author, who takes full
responsibility for the content of this article.

\section*{ORCID}
\noindent Fabien Le Floc'h - \href{https://orcid.org/0000-0002-1142-8470}{https://orcid.org/0000-0002-1142-8470}

\appendix
\makeatletter
\renewcommand\thesection{\Alph{section}}
\renewcommand\thesubsection{\thesection.\arabic{subsection}}
\def\app@prefix@section{\appendixname\ }
\def\@seccntformat#1{{\upshape{\csname app@prefix@#1\endcsname\csname the#1\endcsname.}}\hskip .5em}
\makeatother

\section{Proofs of the wing laws}
\label{app:moments}

\begin{proof}[Proof of Theorem~\ref{thm:dichotomy}]
Write $C(x) = s(x)\,\varpi(d(x))$ with
$\varpi(d) := \varphi(d) - d\,\Phi(-d) > 0$, which is decreasing in $d$. If
$s(x)/x \not\to 0$ as $x \to +\infty$, there is a sequence $x_n \to \infty$
with $d(x_n) \le M$, so that $C(x_n) \ge (x_n/M)\varpi(M) \to \infty$;
hence $C(+\infty) = 0$ forces $s(x)/x \to 0$, and the put wing is
symmetric. This proves the first part of~(i). If moreover $s'$ has a limit,
that limit equals $\lim s(x)/x = 0$, so $F_X(\pm\infty) = \Phi(\pm\infty)$.
For the example, $s = x/\sqrt{\ell}$ with $\ell = \ln x$ gives $d^2 = \ell$ and,
by~\eqref{eq:call_tail} below, $C(x) \sim x^{1/2}\ell^{-3/2}/\sqrt{2\pi} \to \infty$.
Integrating $p_X(x) = C''(x)$ on $[a,b]$ gives
$\int_a^b p_X(x)\,dx = F_X(b) - F_X(a)$ with
$F_X(x) = \Phi(d(x)) + s'(x)\varphi(d(x))$. If $s'(x) \to \pm\omega_\pm$, then
$F_X(+\infty) = h(\omega_+)$ and $F_X(-\infty) = 1 - h(\omega_-)$, where
$h(u) = \Phi(1/u) + u\varphi(1/u)$ has derivative $h'(u) = \varphi(1/u) > 0$
on $(0,\infty)$ and $\lim_{u\to 0^+} h(u) = 1$, so $h(u) > 1$ for every $u > 0$.
Thus, when $s'$ has limits at $\pm\infty$, $F_X(+\infty) = 1$ and
$F_X(-\infty) = 0$ if and only if $s'(\pm\infty) = \lim_{x\to\pm\infty} s(x)/x = 0$,
which completes~(i) and gives~(ii). Finally, if $s''(x) \ge 0$ for all $x \in \R$ and $s''(0) > 0$,
then $s'(x)$ is non-decreasing and non-constant, so $\lim_{x\to+\infty} s'(x) > 0$
or $\lim_{x\to-\infty} s'(x) < 0$, violating~\eqref{eq:sublinear}; hence $s''(x)$
must change sign in the wings, proving~(iii).
\end{proof}

Throughout, $\bar F(y) := \Prob(X_T > y)$ and, for $x > 0$,
$C(x) = \E[(X_T - x)^+] = \int_x^\infty \bar F(y)\,dy$. We assume
$C(x) > 0$ for all $x$ (otherwise $X_T$ is bounded above, $p_+^* = \infty$,
and the normal implied volatility vanishes beyond the support). We use the
Mills' ratio bounds, valid for $d > 0$,
\begin{equation}
\begin{gathered}
	\varphi(d)\Bigl(\frac{1}{d} - \frac{1}{d^3}\Bigr) \le \Phi(-d)
	\le \varphi(d)\Bigl(\frac{1}{d} - \frac{1}{d^3} + \frac{3}{d^5}\Bigr),
	\quad\text{so}\\
	\frac{s\,\varphi(d)}{d^2}\Bigl(1 - \frac{3}{d^2}\Bigr) \le C \le \frac{s\,\varphi(d)}{d^2}.
\end{gathered}
	\label{eq:mills_bounds}
\end{equation}
Since $C(x) \to 0$, the first part of the proof of
Theorem~\ref{thm:dichotomy} gives $d(x) \to \infty$. With $s = x/d \le x$ for
$d \ge 1$, \eqref{eq:mills_bounds} yields $d^2/2 \le -\ln C + \ln x$
and then
\begin{equation}
	\frac{d(x)^2}{2}\bigl(1 + o(1)\bigr) = -\ln C(x) + O(\ln x),
	\qquad x \to +\infty.
	\label{eq:d2_logc}
\end{equation}

\begin{lemma}
\label{lem:pstar}
$p_+^* = \liminf_{x\to+\infty} \bigl(-\ln C(x)\bigr)/x$, with the
convention $p_+^* \in [0,\infty]$.
\end{lemma}

\begin{proof}
If $\E[e^{pX_T}] = M < \infty$ for some $p > 0$, Markov's inequality gives
$\bar F(y) \le Me^{-py}$, hence $C(x) \le (M/p)e^{-px}$ and the
$\liminf$ is at least $p$. Conversely, if the $\liminf$ exceeds $p' > 0$, then
$C(x) \le e^{-p'x}$ for large $x$; since $\bar F$ is
non-increasing, $\bar F(x+1) \le \int_x^{x+1}\bar F \le C(x) \le e^{-p'x}$,
so $\E[e^{pX_T}] < \infty$ for every $p < p'$, and $p_+^* \ge p'$.
\end{proof}

\begin{proof}[Proof of Theorem~\ref{thm:moments}(a)]
Dividing~\eqref{eq:d2_logc} by $x$ and using Lemma~\ref{lem:pstar}, we obtain
$\liminf_{x\to\infty} d(x)^2/(2x) = p_+^*$.
Since
$v(x)/x = x/d(x)^2$, this is $\limsup_{x\to\infty} v(x)/x = 1/(2p_+^*)$.
The left wing follows from the put and $p_-^*$.
\end{proof}

\begin{lemma}
\label{lem:rv_tail}
Let $\alpha > 0$. Then $h := -\ln\bar F$ is regularly varying with index
$\alpha$ if and only if $H := -\ln C$ is, and in that case
$H(x) \sim h(x)$ as $x \to \infty$.
\end{lemma}

\begin{proof}
Assume $h$ regularly varying with index $\alpha > 0$, so that
$\ln x = o(h(x))$ \citep{bingham1987regular}. For $\varepsilon > 0$,
$C(x) \ge \int_x^{(1+\varepsilon)x}\bar F \ge \varepsilon x\,\bar F((1+\varepsilon)x)$,
so $H(x) \le h((1+\varepsilon)x) - \ln(\varepsilon x) \sim (1+\varepsilon)^\alpha h(x)$.
For the reverse inequality, Potter's bounds give, for $0 < \delta < \alpha$ and
$y \ge x \ge x_\delta$, $h(y) \ge (1-\delta)h(x)(y/x)^{\alpha-\delta}$, so
\[
	C(x) \le x\int_1^\infty e^{-(1-\delta)h(x)t^{\alpha-\delta}}\,dt
	\le x\,e^{-(1-\delta)h(x)}\int_1^\infty e^{-(1-\delta)(t^{\alpha-\delta}-1)}\,dt
\]
once $h(x) \ge 1$, whence $H(x) \ge (1-\delta)h(x) - \ln x - O(1)$. Letting
$\varepsilon, \delta \to 0$ gives $H \sim h$. Conversely, assume $H$ regularly
varying with index $\alpha > 0$. Since $\bar F$ is non-increasing,
$\varepsilon x\,\bar F(x) \ge C(x) - C((1+\varepsilon)x)$
and $\varepsilon x\,\bar F(x) \le C((1-\varepsilon)x)$. As
$H((1+\varepsilon)x) - H(x) \sim ((1+\varepsilon)^\alpha - 1)H(x) \to \infty$,
the ratio $C((1+\varepsilon)x)/C(x)$ tends to zero, and
$(1-\varepsilon)^\alpha H(x)(1+o(1)) \le h(x) \le H(x) + \ln(\varepsilon x) + o(1)$.
Letting $\varepsilon \to 0$ gives $h \sim H$.
\end{proof}

\begin{proof}[Proof of Theorem~\ref{thm:moments}(b)]
If $h(x) = -\ln\bar F(x) \sim c_+ x^{2(1-q)}$, then $h$ is regularly varying with
index $2(1-q) > 0$, and Lemma~\ref{lem:rv_tail} gives $-\ln C \sim h$.
Since $\ln x = o(h(x))$, \eqref{eq:d2_logc} gives $d(x)^2 \sim 2c_+x^{2(1-q)}$,
that is $v(x) = x^2/d(x)^2 \sim x^{2q}/(2c_+)$. Conversely, if
$v(x) \sim x^{2q}/(2c_+)$, then $d(x)^2 \sim 2c_+x^{2(1-q)}$,
\eqref{eq:d2_logc} gives $-\ln C(x) \sim c_+x^{2(1-q)}$, which is
regularly varying, and the converse part of Lemma~\ref{lem:rv_tail} gives
$-\ln\bar F(x) \sim c_+x^{2(1-q)}$. The same argument with a general regularly
varying $h$ of positive index gives $v(x) \sim x^2/(2h(x))$. The
left wing follows from the put.
\end{proof}

\begin{proof}[Proof of Theorem~\ref{thm:moments}(c)]
For $x > 0$, $C(x) = \E[(X_T - x)^+] = \int_x^\infty \Prob(X_T > y)\,dy$.
By Karamata's theorem, $C(x) \sim x^{-m_+^*}L_+(x)/m_+^*$, so
$-\ln C(x) = m_+^*\ln x + o(\ln x)$. The Mills' ratio
expansion~\eqref{eq:call_tail} is exact up to the prefactor,
\[
	-\ln C(x) = \frac{d(x)^2}{2} + 2\ln d(x) - \ln s(x) + \tfrac{1}{2}\ln(2\pi) + O\bigl(d(x)^{-2}\bigr),
\]
and in the polynomial regime the prefactor is \emph{not} negligible: with
$s(x) = x/d(x)$ and $d(x)^2 = O(\ln x)$, we have $-\ln s(x) = -\ln x + \ln d(x)$
and $\ln d(x) = \frac{1}{2}\ln\ln x + O(1)$. Hence
\[
	m_+^*\ln x + o(\ln x) = \frac{d(x)^2}{2} - \ln x + \frac{3}{2}\ln\ln x + O(1),
\]
which gives~\eqref{eq:poly_moment} with $v(x) = x^2/d(x)^2$; the
left wing follows by put--call parity. For the butterfly limit, $s = c\,x/\sqrt{\ell}$
with $\ell = \ln x$ gives $1 - x s'/s = \frac{1}{2\ell}$ and
$s s'' = -\frac{c^2}{2\ell^2} + O(\ell^{-3})$, so~\eqref{eq:gn_s} yields
$\ell^2 g \to \frac{1}{4} - \frac{c^2}{2}$, and $c^2 = \frac{1}{2(1+m_+^*)}$.
\end{proof}

\section{Large-maturity limit of the Normal Heston smile}
\label{app:heston}

\begin{proposition}
\label{prop:heston_limit}
In the Normal Heston model~\eqref{eq:bachelier_heston} with $V_0, \bar V, \kappa, \xi > 0$
and $|\rho| < 1$, let $\bar\phi := \xi/(\kappa\bar V)$. For every $y \ne 0$,
\[
	\lim_{T\to\infty} \sigma_{\mathrm{N}}^2(T, yT)
	= \frac{\bar V}{2}\Bigl(1 + \rho\bar\phi y + \sqrt{(\bar\phi y + \rho)^2 + 1 - \rho^2}\Bigr).
\]
Equivalently, with $\theta = \bar V T$ and $\phi = \xi/(\kappa\theta)$,
the ratio of $v(T, x)$ to the slice~\eqref{eq:nssvi_slice} tends to
one along $x = yT$.
\end{proposition}

\begin{proof}
\emph{Step 1 (limiting cumulant generating function).} Let $u = \xi p/\kappa$.
The Riccati coefficient $B(p,T)$ converges as $T \to \infty$ to the smaller
stationary root $y^*(p)$ when $(1 - \rho u)^2 \ge u^2$ and $1 - \rho u > 0$,
that is for $p \in [-p_-, p_+]$ with $p_\pm = \kappa/(\xi(1 \pm \rho))$, and
$\E[e^{pX_T}]$ explodes in finite time otherwise, as in the lognormal
case \citep{forde2011large}. Hence
$\Lambda(p) := \lim_{T\to\infty} T^{-1}\ln\E[e^{pX_T}] = \kappa\bar V y^*(p)
= \frac{\kappa^2\bar V}{\xi^2}\bigl(1 - \rho u - \sqrt{(1-\rho u)^2 - u^2}\bigr)$
on $[-p_-, p_+]$ and $+\infty$ outside. $\Lambda$ is differentiable in the
interior, and $|\Lambda'(p)| \to \infty$ at $\pm p_\pm$ because of the square
root, so $\Lambda$ is essentially smooth.

\emph{Step 2 (large deviations).} By the G\"artner--Ellis
theorem \citep[Thm.~2.3.6]{dembo1998large}, $X_T/T$ satisfies a large deviation
principle with good rate function $\Lambda^*(y) = \sup_p\{py - \Lambda(p)\}$.
The computation in the proof of Theorem~\ref{thm:heston_legendre}, with
$(\theta, \phi, x)$ replaced by $(\bar V, \bar\phi, y)$, gives
$\Lambda^*(y) = y^2/\bigl(\bar V(1 + \rho\bar\phi y + \sqrt{(\bar\phi y+\rho)^2 + 1 - \rho^2})\bigr)$,
which is continuous, and increasing on $(0,\infty)$.

\emph{Step 3 (call prices).} Let $y > 0$. Since $z^+ \le e^{pz}/(ep)$ for all
$z$ and $p > 0$, $C(yT) \le \E[e^{pX_T}]e^{-pyT}/(ep)$, so
$\limsup T^{-1}\ln C(yT) \le -(py - \Lambda(p))$ for every $p \in (0, p_+)$;
as $\Lambda'(0) = 0 < y$, the supremum defining $\Lambda^*(y)$ is attained at
$p > 0$, and $\limsup T^{-1}\ln C(yT) \le -\Lambda^*(y)$. Conversely, for
$\delta > 0$, $C(yT) \ge \delta T\,\Prob(X_T > (y+\delta)T)$, and the large
deviation lower bound gives $\liminf T^{-1}\ln C(yT) \ge -\Lambda^*(y+\delta)$.
Letting $\delta \to 0$, $\lim T^{-1}\ln C(yT) = -\Lambda^*(y)$.

\emph{Step 4 (inversion).} Let $s_T = \sigma_{\mathrm{N}}(T,yT)\sqrt{T}$ and
$d_T = yT/s_T$. Since $C(yT) \to 0$, the argument of Theorem~\ref{thm:dichotomy}
gives $d_T \to \infty$, and~\eqref{eq:mills_bounds} with $s_T \le yT$ yields
$d_T^2/2\,(1+o(1)) = -\ln C(yT) + O(\ln T)$. Dividing by $T$,
$y^2/(2\sigma_{\mathrm{N}}^2(T,yT)) = d_T^2/(2T) \to \Lambda^*(y)$, which is the
claim. The case $y < 0$ follows from the put.
\end{proof}

In particular, the Normal Heston backbone is $\phi = \xi/(\kappa\theta)$,
so that $\theta\phi^2 = \xi^2/(\kappa^2\theta) \to 0$ at
large maturities, well inside the butterfly domain of Theorem~\ref{thm:bf_nssvi}.

\section{Proof of the closed-form butterfly bound}
\label{app:bf8}

We prove that $g = A(\rho,z) - \kappa H(\rho,z) \ge 0$ for all
$z \in \R$ when $\kappa = 8/(1+|\rho|)$; for $\kappa < 8/(1+|\rho|)$ this then
holds a fortiori, since $g \ge A \ge 0$ where $H \le 0$, and
$g$ is decreasing in $\kappa$ where $H > 0$.

\emph{Reduction.} Since $f(z;\rho) = f(-z;-\rho)$, $A$ and $H$ are invariant
under $(z,\rho) \mapsto (-z,-\rho)$, and we may assume $\rho \in [0,1)$. Let
$c^2 = 1 - \rho^2$ and parameterize $z + \rho = \frac{1}{2}(u - c^2/u)$,
$u \in (0,\infty)$, which is a bijection onto $\R$. Then
$R(z) = \frac{1}{2}(u + c^2/u)$ and $f(z) = (1+\rho)(u + 1 - \rho)^2/(4u)$,
and a direct computation gives
\begin{equation}
	A(\rho,z) - \frac{8}{1+\rho}H(\rho,z) = \frac{(u + 1 - \rho)\,P(u,\rho)}{4\,(u^2 + 1 - \rho^2)^3},
	\label{eq:bf8_reduction}
\end{equation}
where
\begin{align*}
	P(u,\rho) ={}& u^5 + (\rho - 5)u^4 + (28 - 22\rho - 2\rho^2)u^3
	+ (28 + 2\rho - 28\rho^2 - 2\rho^3)u^2 \\
	&+ (\rho^4 - 10\rho^3 + 4\rho^2 + 10\rho - 5)u + (1-\rho)^2(1+\rho)^3.
\end{align*}
The prefactor in~\eqref{eq:bf8_reduction} is positive, so it suffices to show
$P(u,\rho) \ge 0$ on $(0,\infty)\times[0,1)$.

\emph{Positivity of $P$.} We have $P(0,\rho) = (1-\rho)^2(1+\rho)^3 > 0$, and
$P$ is monic of degree five in $u$. Its discriminant with respect to $u$ is
\[
	-131072\,(1-\rho)^4(1+\rho)^3\,D_8(\rho),
\]
where $D_8(\rho) = 1728\rho^8 + 20822\rho^7 + 87667\rho^6 + 94742\rho^5 - 327711\rho^4
- 545418\rho^3 + 948834\rho^2 - 109296\rho - 171396$ has exactly two roots in
$[0,1)$, $\rho_1 \approx 0.962600$ and $\rho_2 \approx 0.963139$ (Sturm sequence).
On each of $[0,\rho_1)$, $(\rho_1,\rho_2)$ and $(\rho_2,1)$, the number of
positive roots of $P(\cdot,\rho)$ is constant: roots depend continuously on
$\rho$, cannot cross $u = 0$ because $P(0,\rho) > 0$, cannot escape to infinity
because $P$ is monic, and real roots can only appear or disappear through a
double root, where the discriminant vanishes. Exact Sturm counts at the
rational points $\rho = 0$, $0.4813$, $0.96287$ and $0.98157$ give no positive
root, so $P(\cdot,\rho) > 0$ on $(0,\infty)$ for every $\rho \in [0,1)$ other
than $\rho_1, \rho_2$, and $P(\cdot,\rho_{1,2}) \ge 0$ by continuity. This
proves the lower bound in Theorem~\ref{thm:bf_nssvi}(iii). At $\rho = 1$,
$P(u,1) = u^3(u-2)^2$ vanishes at $u = 2$, i.e.\ $z = 0$, in agreement with the
tightness of the bound as $|\rho| \to 1$.

\emph{Monotonicity of $(1+|\rho|)\Psi^2(\rho)$.} By the symmetry above,
$\Psi^2$ is even in $\rho$, and we take $\rho \in [0,1)$. In the same
parameterization,
\[
	A = \frac{(u+1-\rho)^2(u+1+\rho)^2}{4(u^2+1-\rho^2)^2},
	\qquad
	H = \frac{u(1+\rho)(u+1-\rho)\,Q(u,\rho)}{4(u^2+1-\rho^2)^3},
\]
with $Q(u,\rho) = (u+\rho)^3 - 3u^2 - 3u + 1 - \rho - \rho^2$. Thus $H > 0$ if
and only if $Q > 0$, and
\[
\begin{gathered}
	(1+\rho)\Psi^2(\rho) = \min_{u > 0,\ Q(u,\rho) > 0} G(u,\rho),\\
	G(u,\rho) := \frac{(1+\rho)A}{H} = \frac{(u+1-\rho)(u+1+\rho)^2(u^2+1-\rho^2)}{u\,Q(u,\rho)}.
\end{gathered}
\]
The cubic $Q(\cdot,\rho)$ has discriminant $432(1-\rho)^3(1+\rho) > 0$ and
$Q(0,\rho) = (1-\rho)^2(1+\rho) > 0$, so its three roots are real, simple and
non-zero for all $\rho \in [0,1)$, and their signs do not depend on $\rho$; at
$\rho = 0$ they are $-1$ and $2 \mp \sqrt{3}$. Hence
$\{u > 0 : Q > 0\} = (0, u_1(\rho)) \cup (u_2(\rho), \infty)$, the left and
right wings. On each interval $G > 0$, and $G \to +\infty$ at both ends, since
the numerator of $G$ is positive on $u > 0$ while $uQ \to 0^+$ at $u = 0, u_1,
u_2$, and $G \sim u$ as $u \to \infty$. Let $M_-(\rho)$ and $M_+(\rho)$ be the
minima of $G(\cdot,\rho)$ over the left and right intervals, so that
$(1+\rho)\Psi^2(\rho) = \min(M_-(\rho), M_+(\rho))$, and $M_-(0) = M_+(0)$
because $f(\cdot\,;0)$ is even. Differentiating,
\[
	\partial_u G = \frac{(u+1+\rho)\,P_7(u,\rho)}{(uQ)^2},
	\qquad
	\partial_\rho G = -\frac{2u(u+1+\rho)\,P_6(u,\rho)}{(uQ)^2},
\]
where
\begin{align*}
	P_7 ={}& u^7 - (7-5\rho)u^6 - 3(1-\rho)(5+3\rho)u^5 - (1-\rho)(1+\rho)(7+5\rho)u^4 \\
	&+ (1-\rho)^2(1+\rho)(7-5\rho)u^3 + 3(1-\rho)^2(1+\rho)^2(5-3\rho)u^2 \\
	& + (1-\rho)^3(1+\rho)^2(7+5\rho)u
	- (1-\rho)^4(1+\rho)^3,\\
	P_6 ={}& u^6 + 4(1+\rho)u^5 + (5 - 2\rho + 5\rho^2)u^4 + 4(1-\rho)^2u^3 \\
	&+ (1-\rho)^2(1+\rho)(3-5\rho)u^2 - 4\rho(1-\rho)^2(1+\rho)^2u - (1-\rho)^4(1+\rho)^2.
\end{align*}
The critical points of $G(\cdot,\rho)$ on $u > 0$ are the positive roots of the
monic polynomial $P_7(\cdot,\rho)$. Their number in each of $(0,u_1)$,
$(u_1,u_2)$ and $(u_2,\infty)$ does not depend on $\rho \in [0,1)$, by the
argument used for $P$: $P_7(0,\rho) = -(1-\rho)^4(1+\rho)^3 \neq 0$; the
resultant $\operatorname{Res}_u(P_7,Q) = -442368\,\rho^2(1-\rho)^{10}(1+\rho)^5$
vanishes on $[0,1)$ only at $\rho = 0$, where the common root is $u = -1$
(since $P_7(u,0) = (u-1)(u+1)^2(u^4 - 8u^3 - 6u^2 - 8u + 1)$ and
$Q(u,0) = (u+1)(u^2-4u+1)$); and the discriminant of $P_7$ with respect to $u$
is $c\,\rho^2(1-\rho)^{16}(1+\rho)^{10}E_8(\rho)$, $c > 0$, with
$E_8(\rho) = 3125\rho^8 - 8506\rho^6 + 8185\rho^4 - 3308\rho^2 + 500$. Apart
from the double root $u = -1$ at $\rho = 0$, the discriminant vanishes on
$[0,1)$ only at the unique root $\rho_0 \approx 0.957485$ of $E_8$ there
(Sturm sequence), where the first subresultant gives the double root of $P_7$
as $u \approx -0.129041 < 0$. All positive roots of $P_7(\cdot,\rho)$ are
therefore simple, and exact real-root isolation at $\rho = \frac{1}{2}$ gives
exactly one root in each of the three intervals. Consequently $G(\cdot,\rho)$
has a unique critical point $u_\pm(\rho)$ in each wing, which is its minimizer
there, and $u_\pm$ is $C^1$ by the implicit function theorem. Since
$\partial_u G(u_\pm(\rho),\rho) = 0$,
\[
	M_\pm'(\rho) = \partial_\rho G\bigl(u_\pm(\rho),\rho\bigr)
	= -\frac{2u_\pm(u_\pm+1+\rho)\,P_6(u_\pm,\rho)}{(u_\pm Q)^2}.
\]
The resultant
$\operatorname{Res}_u(P_7,P_6) = 2^{26}\rho^4(1-\rho)^{14}(1+\rho)^8S_6(\rho)$,
with $S_6(\rho) = 27\rho^6 - 108\rho^5 - 76\rho^4 + 288\rho^3 + 64\rho^2
- 256\rho - 128$ free of roots in $[0,1]$ (Sturm sequence), vanishes on
$[0,1)$ only at $\rho = 0$, where the common root is again $u = -1$ since
$P_6(u,0) = (u+1)^2(u^2+1)(u^2+2u-1)$. Hence $P_6(u_\pm(\rho),\rho) \neq 0$
for all $\rho \in [0,1)$, and its sign is that at $\rho = \frac{1}{2}$, where
$u_- \approx 0.068451$, $u_+ \approx 6.235676$, $P_6(u_-,\frac{1}{2}) < 0$
and $P_6(u_+,\frac{1}{2}) > 0$. So $M_+$ is strictly decreasing and $M_-$ is
strictly increasing on $[0,1)$, and for $\rho > 0$,
$M_+(\rho) < M_+(0) = M_-(0) < M_-(\rho)$. Therefore
$(1+\rho)\Psi^2(\rho) = M_+(\rho)$ is strictly decreasing on $[0,1)$, from
$10 + 4\sqrt{6}$ at $\rho = 0$ to its limit $8$, and for $\rho > 0$ the
butterfly bound binds in the right wing $u > u_2(\rho)$.

\begin{remark}
The Bachelier butterfly function is the small-variance limit of the
Black--Scholes one: substituting $w_{\mathrm{BS}} = \theta_{\mathrm{BS}} f(\phi k)$
in~\eqref{eq:g_bs} gives $g_{\mathrm{BS}} = A - \theta_{\mathrm{BS}}\phi^2 H - \frac{1}{16}\theta_{\mathrm{BS}}^2\phi^2(f')^2$,
which tends to $g$ as $\theta_{\mathrm{BS}} \to 0$ with $\theta_{\mathrm{BS}}\phi^2$ fixed.
The sufficient condition of \citet[Thm.~4.2]{gatheral2014arbitrage}
therefore yields directly the weaker bound $\theta\phi^2(1+|\rho|) \le 4$;
the proof above doubles it, and Theorem~\ref{thm:bf_nssvi}(iii) shows that $8$
cannot be improved uniformly in $\rho$.
\end{remark}

\section{Proof of the closed-form \texorpdfstring{$q$}{q}-bSSVI butterfly bound}
\label{app:q_bound}

This appendix proves the sufficiency of~\eqref{eq:q_bf_bound} and its sharpness.
Both proofs are due to \citet{dagli2027bound}. The polynomial reduction of
Appendix~\ref{app:bf8} does not apply directly here, because $f^{2q}$ is not
rational in $u$ for non-integer $2q$. The idea is instead to compare
$A_{q,\rho}$ and $H_{q,\rho}$ with the same power of
$R(z) = \sqrt{(z+\rho)^2 + 1 - \rho^2} = \sqrt{1 + 2\rho z + z^2} > 0$.

\begin{proposition}
\label{prop:q_bound}
Let $q \in (0,1)$, $|\rho| < 1$ and $m := \frac{1+|\rho|}{2}$. Then, for every
$z \in \R$,
\begin{equation}
	m^{2q} A_{q,\rho}(z) > c(q)\,H_{q,\rho}(z).
	\label{eq:q_bound_pointwise}
\end{equation}
Hence, if $\theta\phi^2 m^{2q} \le c(q)$, then $g(x) > 0$ for every $x \in \R$.
Moreover, $m^{2q}\Psi_q^2(\rho) \to c(q)$ as $|\rho| \to 1^-$ for fixed $q$, and
$m^{2q}\Psi_q^2(\rho)/c(q) \to 1$ as $q \to 1^-$ for fixed $\rho$.
\end{proposition}

\begin{proof}
We write $A$ and $H$ for $A_{q,\rho}$ and $H_{q,\rho}$. Differentiating
$f = \frac{1}{2}(1 + \rho z + R)$ with $R' = (z+\rho)/R$ gives
\begin{equation}
	f' = \frac{1}{2}\left(\rho + \frac{z+\rho}{R}\right),
	\qquad
	f'' = \frac{1-\rho^2}{2R^3} > 0.
	\label{eq:q_bound_fprime}
\end{equation}
Also $f > 0$, because $R > |z+\rho|$ implies
$2f > 1 + \rho z + |z+\rho| \ge 0$.

\emph{Step 1: expression of $A$ in terms of $R$.} Since $R^2 - 1 = z^2 + 2\rho z$,
\[
	2f(R-1) = R^2 - 1 + \rho z(R-1) = z(z + \rho + \rho R) = 2zRf'.
\]
Hence $zf'/f = 1 - 1/R$ and $A = R^{-2}\bigl((1-q)R + q\bigr)^2$.

\emph{Step 2: lower bound for $A$.} By the weighted arithmetic--geometric mean
inequality,
\[
\begin{aligned}
	(1-q)R + q &= q\,\frac{(1-q)R}{q} + (1-q)\,\frac{q}{1-q}\\
	&\ge \left(\frac{(1-q)R}{q}\right)^{\!q}\left(\frac{q}{1-q}\right)^{\!1-q}
	= \left(\frac{1-q}{q}\right)^{\!2q-1}R^q,
\end{aligned}
\]
with equality if and only if $R = \bigl(\frac{q}{1-q}\bigr)^2$. With Step~1 and
the definition of $c(q)$ in~\eqref{eq:q_bf_bound},
\begin{equation}
	A \ge \left(\frac{1-q}{q}\right)^{\!4q-2}R^{2q-2} = q(1-q)\,c(q)\,R^{2q-2} > 0.
	\label{eq:q_bound_A}
\end{equation}

\emph{Step 3: two bounds for $f'$.} Since $|z+\rho| < R$,
\eqref{eq:q_bound_fprime} gives $|f'| \le m$. Moreover $R|f'| \le f$, because
\[
	2(f - Rf') = (1-\rho)(R + 1 - z) > 0,
	\qquad
	2(f + Rf') = (1+\rho)(R + 1 + z) > 0.
\]
Here $R + 1 > |z|$, which is clear for $z = 0$ and follows from
$R^2 = 1 + 2\rho z + z^2 > (|z| - 1)^2$ for $z \ne 0$.

\emph{Step 4: upper bound for $H$.} By Step~3,
$(f')^2 = |f'|^{2q}|f'|^{2-2q} \le m^{2q}(f/R)^{2-2q}$. Since $ff'' > 0$,
\begin{equation}
	H < q(1-q)f^{2q-2}(f')^2 \le q(1-q)\,m^{2q}R^{2q-2}.
	\label{eq:q_bound_H}
\end{equation}
Multiplying~\eqref{eq:q_bound_H} by $c(q)$ and using~\eqref{eq:q_bound_A}
gives~\eqref{eq:q_bound_pointwise}.

\emph{Positivity of $g$.} Let $\theta\phi^2 m^{2q} \le c(q)$. Where $H \le 0$,
$g = A - \theta\phi^2 H \ge A > 0$. Where $H > 0$,
\eqref{eq:q_bound_pointwise} gives
$\theta\phi^2 H \le c(q)\,m^{-2q}H < A$, so $g > 0$.

\emph{Sharpness.} By~\eqref{eq:q_bound_pointwise}, $m^{2q}\Psi_q^2(\rho) \ge c(q)$,
so it suffices to bound $\Psi_q^2(\rho)$ from above by the value of $A/H$ at one
point. Since $A$ and $H$ are invariant under $(z,\rho) \mapsto (-z,-\rho)$, we
may assume $\rho \ge 0$.

For fixed $q$ and $\rho \to 1^-$, take $z = u - 1$ with
$u = \bigl(\frac{q}{1-q}\bigr)^2$. Then $R \to u$, $f \to u$, $f' \to 1$ and
$f'' \to 0$, so that
\[
	\frac{A}{H} \to \frac{\bigl((1-q)u + q\bigr)^2}{q(1-q)u^{2q}} = c(q),
\]
by the equality case of Step~2, while $m^{2q} \to 1$.

For fixed $\rho$ and $q \to 1^-$, put $\varepsilon = 1 - q$ and take
$z = \varepsilon^{-2}$. Then $R \sim z$, $f \sim mz$, $f' \to m$,
$ff'' = O(z^{-2}) = O(\varepsilon^4)$ and $f^{2q-2} = f^{-2\varepsilon} \to 1$.
Hence $A \sim \varepsilon^2$, $H \sim \varepsilon m^2$ and
$m^{2q}A/H \sim \varepsilon$. Since also $c(q) \sim \varepsilon$, the ratio
$m^{2q}\Psi_q^2(\rho)/c(q)$ tends to one.
\end{proof}

\begin{remark}
For $q = \tfrac{1}{2}$, $c(q) = 4$ and~\eqref{eq:q_bf_bound} is the condition
$\theta\phi^2(1+|\rho|) \le 8$ of Theorem~\ref{thm:bf_nssvi}(iii).
Proposition~\ref{prop:q_bound} then gives an alternative proof of its
sufficiency, without the discriminant and Sturm sequences of
Appendix~\ref{app:bf8}. The monotonicity of $(1+|\rho|)\Psi^2(\rho)$ still
relies on that appendix.
\end{remark}

\section{Proof of the beSSVI no-arbitrage conditions}
\label{app:calendar}

Write the slice~\eqref{eq:nessvi_slice} as
$v(x) = \frac{1}{2}\bigl(\theta + \mu x + S\bigr)$ with $\mu = \rho\psi$ and
$S = \sqrt{\psi^2x^2 + 2\theta\mu x + \theta^2}$.

\begin{lemma}
\label{lem:calendar}
Let $(\theta_k, \psi_k, \mu_k)$, $k = 1,2$, satisfy $0 < \theta_1 \le \theta_2$,
$|\mu_k| < \psi_k$, $\psi_2 - \psi_1 \ge |\mu_2 - \mu_1|$
(condition~\eqref{eq:nessvi_cal_nec}) and $\psi_2\theta_1 \le \psi_1\theta_2$
(condition~\eqref{eq:gamma_cal}), and let $(\theta, \psi, \mu)(\lambda)$
interpolate them linearly for $\lambda \in [0,1]$. Then
$\partial_\lambda v(\lambda, x) \ge 0$ for all $x \in \R$ and $\lambda \in [0,1]$.
\end{lemma}

\begin{proof}
Write $\Delta\theta = \theta_2 - \theta_1$ and similarly $\Delta\psi$, $\Delta\mu$.
Along the path $|\mu| < \psi$, and
\[
	\partial_\theta v = \tfrac{1}{2}\Bigl(1 + \frac{\theta + \mu x}{S}\Bigr) \ge 0,
	\qquad
	\partial_\psi v = \frac{\psi x^2}{2S},
	\qquad
	\partial_\mu v = \frac{x}{2}\Bigl(1 + \frac{\theta}{S}\Bigr),
\]
the first inequality because $S^2 - (\theta + \mu x)^2 = (\psi^2 - \mu^2)x^2 \ge 0$.
Since $|\Delta\mu| \le \Delta\psi$,
$\partial_\lambda v \ge \Delta\theta\,\partial_\theta v + \Delta\psi\,(\partial_\psi v - |\partial_\mu v|)$,
and
$2(\partial_\psi v - |\partial_\mu v|) = |x|(\psi|x| - \theta - S)/S \le 0$
because $S^2 - (\psi|x| - \theta)^2 = 2\theta|x|(\psi + \mu\,\mathrm{sgn}\,x) \ge 0$.
If $\Delta\theta = 0$, then $\Delta\psi \le 0$ by~\eqref{eq:gamma_cal},
hence $\Delta\psi = \Delta\mu = 0$ and there is nothing to prove. Otherwise,
$\Delta\psi\,\theta(\lambda) - \Delta\theta\,\psi(\lambda) = \psi_2\theta_1 - \psi_1\theta_2 \le 0$
for all $\lambda$, so $\Delta\psi \le \Delta\theta\,\psi/\theta$ and
\[
	\frac{2\,\partial_\lambda v}{\Delta\theta}
	\ge 1 + \frac{\theta + \mu x}{S} + \frac{\psi|x|(\psi|x| - \theta - S)}{\theta S}
	= \frac{B(t)}{\sigma},
\]
with $t = \psi|x|/\theta \ge 0$, $r = \mathrm{sgn}(x)\,\mu/\psi \in (-1,1)$,
$\sigma = S/\theta = \sqrt{t^2 + 2rt + 1}$ and
$B(t) = \sigma(1 - t) + L(t)$, $L(t) = t^2 + (r - 1)t + 1$. For $t \le 1$,
both terms are non-negative, as $L(t) \ge (1-t)^2$. For $t > 1$, $L(t) > 0$
and $L(t)^2 - \sigma^2(t-1)^2 = (1 + r)^2t^2 \ge 0$, so $L(t) \ge \sigma(t-1)$
and $B(t) \ge 0$.
\end{proof}

Integrating in $\lambda$ gives $v(T_i, x) \ge v(T_{i-1}, x)$
in Theorem~\ref{thm:nessvi}(b), and the lemma itself is the monotonicity in~(d).
Applied to $s(T,x)^{1/q}$, which is an bSSVI slice with level
$\theta^{1/(2q)}$, it also gives the calendar-spread part of
Remark~\ref{rem:q_nessvi}.

\begin{proof}[Proof of Theorem~\ref{thm:nessvi}]
Part~(a) follows from Theorem~\ref{thm:bf_nssvi} applied to each slice $T_i$.
Since~\eqref{eq:nessvi_slice} is algebraically the eSSVI total-variance
slice \citep{hendriks2019essvi, cohort2019robust, mingone2022essvi} with
$(k, w)$ replaced by $(x, v)$, calendar conditions
transfer verbatim. The increase of the asymptotic
slopes~\eqref{eq:nessvi_cal_nec} is necessary, since
$v(T_i,x) \sim a_i^\pm|x|$. Lemma~\ref{lem:calendar} proves that~\eqref{eq:nessvi_cal_nec}
and~\eqref{eq:gamma_cal} together imply
$\partial_\lambda v(\lambda, x) \ge 0$ for all $x$ along the linear
interpolation of~(d), which gives both the sufficiency in~(b) (integrate in
$\lambda$ from $0$ to $1$) and the monotonicity in~(d). An explicit crossing
when~\eqref{eq:gamma_cal} is dropped is given at the end of this appendix.
Part~(c) restates~(b) for a single step. For part~(d),
under linear interpolation $\theta(\lambda) = (1-\lambda)\theta_i + \lambda\theta_{i+1}$,
$\psi(\lambda) = (1-\lambda)\psi_i + \lambda\psi_{i+1}$, and
$2a^\pm(\lambda) = (1\pm\rho(\lambda))\psi(\lambda) = (1-\lambda)(1\pm\rho_i)\psi_i + \lambda(1\pm\rho_{i+1})\psi_{i+1}$.
Differentiating $\frac{2\psi(\lambda)a^\pm(\lambda)}{\theta(\lambda)}$
twice with respect to $\lambda$ and substituting $\psi_k = \theta_k\phi_k$
yields~\eqref{eq:nessvi_interp_convexity}; since the pointwise maximum of two
convex functions (for $+$ and $-$) is convex,~\eqref{eq:nessvi_interp_bound}
follows immediately.
\end{proof}

Condition~\eqref{eq:gamma_cal} cannot be dropped. With $\theta_1 = \theta_2 = 1$,
$(\rho_1, \psi_1) = (-0.8, 1.7)$ and $(\rho_2, \psi_2) = (-0.9, 4.8)$,
the asymptotic slopes increase ($a^+$: $0.17 \to 0.24$; $a^-$: $1.53 \to 4.56$),
so~\eqref{eq:nessvi_cal_nec} holds, but $\phi_2 = 4.8 > \phi_1 = 1.7$ and the
slices cross: $v(T_2, 0.25) = 0.2246 < v(T_1, 0.25) = 0.6838$.

\section{Multi-maturity surface calibration}
\label{app:surface}

To test the surface parameterizations of Section~\ref{sec:nessvi}, we generate
exact Normal SABR surfaces~\eqref{eq:exact_sabr_call} with $\alpha = 100\text{ bps}$
at six pillars $T_i \in \{0.25, 0.5, 1, 2, 5, 10\}\text{Y}$ and $25$ strikes
$K - F \in [-300, +300]\text{ bps}$, in the six regimes of
Table~\ref{tab:nessvi_multiregime}. The ATM total variance $\theta_i$ is matched
at each pillar. We compare the direct Hagan formula~\eqref{eq:hagan_normal}; the
regularized backbone~\eqref{eq:reg_bachelier_backbone} with three global
parameters $(\rho, \phi_0, \theta_*)$; the analytical $\text{beSSVI}$ given
slice by slice by the map~\eqref{eq:real_sabr_map} with $q = \tfrac{1}{2}$,
without optimization; the calibrated $\text{beSSVI}$ of
Theorem~\ref{thm:nessvi}, subject to the constraints~\eqref{eq:nessvi_box};
and the calibrated $q\text{-beSSVI}$ of Remark~\ref{rem:q_nessvi} with a single
global exponent $q^*$.

The calibrated $\text{beSSVI}$ has a surface RMSE between $1.2$ and $3.1$ times
lower than the better of the global backbone and the analytical map, and a free
exponent improves the fit further at high vol-of-vol (S3, S6). The calibrated
$|\rho_i|$ and $\phi_i$ decrease with maturity, in line with the finite-maturity
damping of Section~\ref{sec:sabr_link}, and $\theta_i\phi_i^2$ stays well below
the butterfly bound $\Psi^2(\rho_i)$ at the longest pillar.

\begin{table}[!htbp]
\centering
\caption{Multi-regime 6-maturity surface benchmark ($T \in [0.25\text{Y}, 10\text{Y}]$,
$K - F \in [-300, +300]\text{ bps}$, $\alpha = 100\text{ bps}$): whole-surface
RMSE (in bps) and $\text{beSSVI}$ parameter evolution from $T_1 = 0.25\text{Y}$
to $T_6 = 10\text{Y}$ across six Normal SABR surface regimes.}
\label{tab:nessvi_multiregime}
\scriptsize
\setlength{\tabcolsep}{1.7pt}
\begin{adjustbox}{max width=\textwidth}
\begin{tabular}{@{}llcccccrrr@{}}
\toprule
& & \multicolumn{5}{c}{\textbf{Whole-Surface RMSE (bps)}} & \multicolumn{3}{c}{\textbf{$\text{beSSVI}(\tfrac{1}{2})$ ($0.25\text{Y}\to 10\text{Y}$)}} \\
\cmidrule(lr){3-7}\cmidrule(lr){8-10}
Regime & $(\nu, \rho_{\mathrm{SABR}}, \tau_{\max})$ & \textbf{Hagan} & \textbf{3p Reg.} & \textbf{Analyt.} & \textbf{$\text{beSSVI}$} & \textbf{$q\text{-beSSVI}$} & $\rho_{0.25}\to\rho_{10}$ & $\phi_{0.25}\to\phi_{10}$ & $\theta_{10}\phi_{10}^2 / \Psi^2$ \\
\midrule
\textbf{S1} & $(40\%, -30\%, 1.60)$ & $1.63$  & $0.52$ & $0.61$ & $\mathbf{0.20}$ & $\mathbf{0.13}$ $(0.580)$ & $-0.257 \to -0.216$ & $48.2 \to 41.8$  & $2.14 / 14.67$ \\
\textbf{S2} & $(60\%, -45\%, 3.60)$ & $5.06$  & $1.74$ & $1.78$ & $\mathbf{0.57}$ & $\mathbf{0.47}$ $(0.567)$ & $-0.379 \to -0.276$ & $74.4 \to 56.8$  & $4.60 / 13.54$ \\
\textbf{S3} & $(85\%, -30\%, 7.23)$ & $15.43$ & $2.46$ & $3.08$ & $\mathbf{1.08}$ & $\mathbf{0.61}$ $(0.633)$ & $-0.241 \to -0.134$ & $109.7 \to 66.4$ & $8.87 / 16.39$ \\
\textbf{S4} & $(55\%, -85\%, 3.03)$ & $3.44$  & $1.90$ & $1.74$ & $\mathbf{0.68}$ & $\mathbf{0.66}$ $(0.517)$ & $-0.760 \to -0.664$ & $65.2 \to 58.8$  & $3.50 / 7.94$  \\
\textbf{S5} & $(75\%, -75\%, 5.63)$ & $7.00$  & $3.81$ & $3.44$ & $\mathbf{1.18}$ & $\mathbf{1.16}$ $(0.518)$ & $-0.641 \to -0.461$ & $93.7 \to 71.2$  & $6.39 / 10.57$ \\
\textbf{S6} & $(80\%, \phantom{-}0\%, 6.40)$ & $14.55$ & $1.13$ & $2.45$ & $\mathbf{0.92}$ & $\mathbf{0.19}$ $(0.667)$ & $\phantom{-}0.000 \to \phantom{-}0.000$ & $102.8 \to 63.6$ & $8.11 / 19.80$ \\
\bottomrule
\end{tabular}
\end{adjustbox}
\end{table}

\section{Remaining numerical statements}
\label{app:numerical}

The following statements of the main text rest on numerical evidence only, and
are labeled as such where they appear:
\begin{itemize}[nosep]
	\item the butterfly thresholds of Hagan's normal kernel
	(Figure~\ref{fig:sabr_density_and_bf}d),
	\item the halved decay rates used in
	the maturity-corrected map~\eqref{eq:real_sabr_map}, which are an empirical
	choice calibrated on the regimes of Table~\ref{tab:multiregime_stress}.
\end{itemize}

\end{document}